\documentclass[preprint,11pt]{elsarticle}

\usepackage{amsmath,amssymb,amsthm}
\usepackage[margin=1.0in]{geometry}
\usepackage{hyperref}

\usepackage{subcaption}
\usepackage{graphicx}
\usepackage{mathtools}
\mathtoolsset{showonlyrefs}
\usepackage{booktabs}

\newtheorem{theorem}{Theorem}[section]
\newtheorem{lemma}[theorem]{Lemma}
\newtheorem{corollary}[theorem]{Corollary}
\newtheorem{definition}[theorem]{Definition}
\newtheorem{remark}[theorem]{Remark}

\newtheorem{proposition}[theorem]{Proposition}
\newtheorem{assumption}[theorem]{Assumption}

\numberwithin{equation}{section}

\begin{document}

\begin{frontmatter}

\title{Optimal Reinsurance Premium Differentiation with Endogenous Classification among Competing Insurers}

\author[inst1]{Ruimeng Hu}
\ead{rhu@ucsb.edu}

\author[inst2]{Byungdoo Kong\corref{cor1}}
\ead{bkong@ucsb.edu}

\cortext[cor1]{Corresponding author}

\affiliation[inst1]{
  organization={Department of Mathematics, Department of Statistics and Applied Probability, University of California},
  city={Santa Barbara},
  country={USA}
}

\affiliation[inst2]{
  organization={Department of Statistics and Applied Probability, University of California},
  city={Santa Barbara},
  country={USA}
}

\begin{abstract}
We study the optimal degree and structure of reinsurance premium differentiation when maintaining additional pricing classes is costly. In finite-player and mean-field Stackelberg reinsurance–investment games, the reinsurer chooses a pricing policy, consisting of a class capacity (the number of available pricing classes), a classification rule, and class-specific premium rates, anticipating insurers’ decisions under relative performance concerns and common claim shocks. We establish constant Stackelberg equilibrium existence under suitable assumptions. For each pricing policy, the follower equilibrium is unique and determined by a scalar fixed point for the average common-insurance exposure, but a change in one class's rate can shift other classes' retentions, so the reinsurer's premium problem is multidimensional, implicitly defined, and potentially nonconcave. For fixed class capacity and classification rule, treating this exposure as an independent coordinate yields a switching-hyperplane arrangement and a covering of a compact premium domain by polyhedral regions with at most quadratic objectives. Recursive facewise optimization computes all maximizing premium-rate vectors on this domain, with arithmetic complexity polynomial in the number of insurers. Under compactness and uniformity conditions, we prove convergence of optimal values and subsequential convergence of optimal pricing policies and associated equilibrium distributions to their mean-field counterparts. This approximation remains valid when class capacity, classification, and premium rates are reoptimized as the population grows, without requiring uniqueness of the mean-field optimizer. In a six-insurer example, three classes capture about 91\% of the gain from moving from a common rate to insurer-specific rates, and optimal classifications need not be nested as class capacity increases.
\end{abstract}


\end{frontmatter}

\section{Introduction} 
\label{sec:intro}

Reinsurance contracts are generally assessed and negotiated in light of cedent-specific risk exposures, loss experience, and contractual terms; see \cite{Clark1996,RAA2016}. For a reinsurer serving multiple heterogeneous insurers, allowing rates to be determined separately for each cedent is therefore a natural benchmark. Yet the ability to assess each cedent individually does not necessarily make it worthwhile to maintain a distinct reinsurance premium rate for every cedent. 

A related question arises in primary insurance, where premium differentiation is shaped not only by differences in assessed risks but also by statistical, regulatory, and practical considerations; see \cite{ASOP12}. One particularly relevant consideration is the cost of introducing and maintaining finer pricing distinctions. Related cost--benefit trade-offs have been studied in models of risk classification in primary insurance \cite{GatzertEtAl2012,ElingEtAl2024} and of insurance-market segmentation under complete information \cite{Braouezec2019}. 

Motivated by this cost-based perspective, we study how finely, and along which lines, a reinsurer should differentiate its premium rates across insurers when supporting additional pricing classes entails a recurring cost. The questions are how much value greater pricing flexibility creates, when that value is sufficient to justify its cost, and which insurers should share a premium rate.

The value of additional rate differentiation also depends on how insurers' risk-transfer decisions interact. Reinsurance rates influence how much risk individual insurers choose to retain or cede. When insurers care about their performance relative to others and face common claim shocks, their retention decisions may also be influenced by the choices of other insurers. Consequently, a rate change offered to some insurers may affect risk-transfer decisions beyond those directly facing the changed rate. These decisions jointly determine the risks transferred to the reinsurer, which bears them as a portfolio. Thus, determining how finely to differentiate reinsurance rates requires considering not only differences among cedents, but also their interconnected risk-transfer decisions and the resulting portfolio risk borne by the reinsurer.

We study these questions in a complete-information Stackelberg--Nash reinsurance--investment game with one reinsurer and heterogeneous insurers. Acting as the leader, the reinsurer selects its investment strategy and a pricing policy consisting of a class capacity $K$ (the number of available class labels), an admissible classification rule $g$ assigning insurers to classes, and a vector of class-specific reinsurance premium rates $\boldsymbol p$. Maintaining the chosen class capacity entails an assumed recurring cost $c(K)$. Insurers assigned to the same class face the same rate but may differ in their risks, ceded amounts, and total reinsurance premium payments. Given the reinsurer's pricing policy, the insurers act as followers, simultaneously choosing proportional retentions and investment strategies under relative performance concerns. Anticipating their equilibrium decisions, the reinsurer jointly optimizes class capacity, class assignments, and premium rates while accounting for the cost $c(K)$. We analyze both a finite-player game with $N$ insurers and its mean-field counterpart.

Endogenous reinsurance pricing has been studied in bilateral monopoly-pricing and Stackelberg formulations \cite{ChanGerber1985,ChenShen2019}, including a model with mean--variance criteria and irreversible reinsurance contracting \cite{LiangLuo2025}. In markets with multiple insurers, optimal insurer-specific reinsurance pricing by an ambiguity-averse reinsurer is studied in \cite{KroellJaimungalPesenti2025}. Other reinsurance games also incorporate strategic interactions among insurers, including two-insurer models \cite{GuChenLiViens2022,LiLiuChen2025}, a reinsurance--investment game with multiple competitive and cooperative insurers \cite{WangChenYang2024}, and a robust proportional reinsurance game with heterogeneous insurers \cite{ChenHuangLiu2026}. Related finite-player and mean-field models of investment and risk control for competing insurers, together with their convergence, are studied in \cite{BoWangZhou2024}. The closest benchmark for the present study is the common-rate reinsurance--investment model in \cite{HuKong2026}, which considers heterogeneous, strategically interacting insurers in both finite-player and mean-field settings. We extend this framework by allowing the reinsurer to optimize the class capacity and the classification rule alongside class-specific premium rates, subject to the cost of maintaining additional classes.

Beyond reinsurance pricing, our model is also related to the broader literature on financial and mean field games. In particular, relative performance concerns in our follower game are central to the financial games studied in \cite{EspinosaTouzi2015,LackerZariphopoulos2019,TangpiZhou2024,LiangZhang2024}. Strategic interactions through aggregate prices or production quantities arise in Bertrand and Cournot mean field games \cite{ChanSircar2015}, with a scalar fixed-point characterization of aggregate production developed in \cite{GraberSircar2023}. Convergence of finite-player Nash equilibria to their mean-field counterparts in games with interactions through the controls is studied in \cite{LauriereTangpi2022}. The reinsurer's anticipation of insurers' equilibrium responses is related to mean-field principal--agent and Stackelberg models \cite{ElieMastroliaPossamai2019,Djete2023}. A related asymmetry appears in major--minor mean field games \cite{Huang2010,CarmonaZhu2016}, which feature one influential player and many minor players but study Nash rather than Stackelberg equilibria. Unlike these models, in which the leader acts through controls or contracts, our reinsurer also chooses a classification rule that partitions the insurer type space.

Another relevant strand of literature concerns risk classification, market segmentation, and differentiated pricing. Studies of risk classification and insurance-market segmentation examine how pricing distinctions are drawn among heterogeneous risks or policyholders \cite{GatzertEtAl2012,ElingEtAl2024,Braouezec2019}, providing motivation for the class-capacity cost in our model. Related research on zone pricing and feature-based market segmentation examines differentiated pricing across groups \cite{PeetersThisse1996,AdamsWilliams2019,CuiHamilton2026}. A particularly relevant customer-class pricing model jointly determines the number and composition of pricing groups and their prices under costs of preventing parallel trade \cite{Braouezec2012}. Our setting brings interacting reinsurance demand and common claim risk into this joint classification and pricing problem. Unlike the additive segment-level revenue structure in \cite{CuiHamilton2026}, the reinsurer’s objective generally remains coupled across classes even after the classification is fixed.

Our contributions are threefold. First, we endogenize both the extent and the structure of premium differentiation in a reinsurance market with strategically interacting insurers. The reinsurer jointly chooses its class capacity $K$, classification rule $g$, and premium rates $\boldsymbol{p}$, accounting for class-capacity costs, equilibrium reinsurance demand, and portfolio risk. Despite the $K$-dimensional premium-rate vector, each fixed pricing policy $(K, g, \boldsymbol{p})$ yields a unique constant follower equilibrium in both finite-player and mean field games, with retentions characterized by a single scalar fixed point for the average common-insurance exposure. Using this structure, we establish existence of constant Stackelberg–Nash equilibria and, under compactness conditions on admissible classification rules, constant Stackelberg mean field equilibria. This scalar structure also reveals a cross-class spillover: a change in one class’s rate can alter the average common-insurance exposure and thereby affect retentions in other classes.

Second, for fixed $(K,g)$, we obtain an exact global solution of the finite-player premium problem despite cross-class coupling and possible nonconcavity. The multidimensional switching conditions do not generally admit the threshold ordering used in \cite{HuKong2026}, while direct enumeration would involve $3^N$ retention configurations. We overcome this obstacle by adding the average common-insurance exposure as an independent coordinate and constructing a switching-hyperplane arrangement. On a compact premium domain that preserves the optimal value, this construction yields a covering by polynomially many polyhedral regions for fixed $K$. Equilibrium retentions are affine and the reduced premium objective is at most quadratic on each region. Recursive facewise optimization then returns the complete set of maximizing premium-rate vectors on this domain, with arithmetic complexity $O_K(N^{2K+2})$. This contrasts with general bilevel pricing problems, which can be NP-hard \cite{LabbeMarcotteSavard1998}.

Third, we establish finite-player-to-mean-field convergence in the setting in which the reinsurer reoptimizes its class capacity, classification rule, and premium rates as the insurer population grows. Since the optimal classification rule may vary with $N$, convergence of the empirical type distributions alone does not generally ensure convergence of the induced type--class distributions. To account for this dependence on the classification rule, we formulate the convergence analysis in terms of the induced type--class distributions. We identify suitable uniform convergence and compactness assumptions, and establish uniform convergence of the follower retention responses and the reinsurer's reduced premium objectives over admissible classification rules and premium-rate vectors, implying convergence of the optimal values. Furthermore, we prove subsequential convergence of optimal finite-player pricing policies to optimal mean-field pricing policies, together with convergence of the associated empirical type--class--control distributions to those induced by the corresponding Stackelberg mean field equilibria. These results do not require uniqueness of the optimal mean-field pricing policy.

Numerical examples illustrate the value of differentiated pricing and the resulting class assignments. Optimal class assignments need not be nested as class capacity increases: increasing the capacity may require regrouping insurers rather than simply splitting an existing class. Further examples illustrate how class-capacity costs can favor less differentiated pricing and how restrictions on observable insurer characteristics affect the optimal assignment.  In a six-insurer example, three optimally designed classes capture approximately $91.3\%$ of the increase in the reinsurer's optimized objective attainable by moving from one common premium rate to a separate premium rate for each insurer, before deducting class-capacity costs.

The remainder of the paper is organized as follows. Section~\ref{sec:finite_game} formulates the finite-player Stackelberg--Nash game and the joint classification and pricing problem. Section~\ref{sec:smfg} develops the corresponding mean field game, and Section~\ref{sec:convergence} establishes finite-player-to-mean-field convergence. Section~\ref{sec:numerics} presents numerical illustrations, and Section~\ref{sec:conclusion} concludes. We collect technical proofs in the Appendix.

\section{Finite-Player Stackelberg--Nash Game}
\label{sec:finite_game}

\subsection{Model Formulation and Equilibrium Concept}
\label{subsec:finite_formulation}

We consider a market with one reinsurer and $N$ heterogeneous insurers. For each insurer $i=1,\dots,N$, collect the insurer-specific parameters that enter the model into the type vector
\begin{equation}
\label{eq:type_finite}
\zeta^{i}:=\big(x^{i},\eta^{i},a^{i},\gamma^{i},\theta^{i},v^{i,0},v^{i},\mu^{i},\sigma^{i,0},\sigma^{i}\big)\in\mathcal{Z},
\end{equation}
where the set of insurer types satisfies
\begin{equation}
\label{eq:type_space_finite}
\mathcal{Z}\subset\mathbb{R}\times(0,\infty)\times(0,\infty)\times(0,\infty)\times[0,1]\times(0,\infty)\times(0,\infty)\times\mathbb{R}\times(0,\infty)\times(0,\infty).
\end{equation}
The coordinates of $\zeta^i$ are introduced below as the corresponding insurance, preference, and financial-market characteristics enter the model.

In the common-rate model of \cite{HuKong2026}, the reinsurer offers the same reinsurance premium rate to all insurers. Here, the reinsurer instead chooses how finely to differentiate reinsurance premium rates, how to assign insurers to the resulting classes, and the reinsurance premium rate charged to each class. Thus, both the classification and the associated class-specific pricing are endogenous to the reinsurer's problem. Apart from this extension, we follow \cite{HuKong2026} in the insurance and financial-market structure, CARA preferences, relative performance criterion, and Stackelberg formulation.

Formally, the reinsurer chooses $K\in\{1,\dots,\bar K\}$, the number of available class labels, which we call the \emph{class capacity}. The parameter $\bar K\ge1$ is the maximum class capacity and is fixed independently of $N$; we assume $N\ge\bar K$. For each $K$, let $\mathcal K:=\{1,\dots,K\}$ and let $\mathcal G_K$ be a nonempty family, fixed independently of $N$, of classification rules $g:\mathcal Z\to\mathcal K$ available to the reinsurer. The family $\mathcal G_K$ specifies the classifications the reinsurer may use, including any restrictions on which insurer characteristics may enter the classification. Given $K$, the reinsurer chooses $g\in\mathcal G_K$, which assigns insurer $i$ the class label $k^i:=g(\zeta^i)$. For a given insurer population, some labels in $\mathcal K$ may be unused. Given $(K,g)$, the reinsurer chooses the premium-rate vector $\boldsymbol p_t:=(p_t^1,\dots,p_t^K)\in[0,\infty)^K$, where $p_t^k$ is the premium rate associated with class label $k$, and insurer $i$ is charged the rate $p_t^{k^i}$.

Let $T>0$ and let $(\Omega,\mathcal F,\mathbb F=(\mathcal F_t)_{0\le t\le T},\mathbb P)$ support mutually independent standard Brownian motions $W^0,W^1,\dots,W^N,B^0,B^1,\dots,B^N,B^L$. Here $W^0$ and $B^0$ represent common insurance and financial shocks, respectively, while $W^i$ and $B^i$ are insurer-specific shocks and $B^L$ is the reinsurer-specific financial shock.

For each insurer $i$, its aggregate claim process is modeled by the diffusion approximation
\begin{equation}
dC_{t}^{i}=a^{i}\,dt-v^{i,0}\,dW_{t}^{0}-v^{i}\,dW_{t}^{i},
\end{equation}
where $a^i>0$ is the expected claim rate and $v^{i,0},v^i>0$ are the common and idiosyncratic insurance-claim volatility coefficients, respectively; see, e.g., \cite{Iglehart1969,Browne1995,AsmussenTaksar1997}. Let $\eta^i>0$ denote insurer $i$'s safety loading, so its direct insurance premium rate is $(1+\eta^i)a^i$ under the expected value premium principle. Insurer $i$ chooses a proportional retention $q_t^i\in[0,1]$ and cedes the remaining proportion $1-q_t^i$ of its claim risk at the premium rate assigned to its class, so its insurance surplus is
\begin{equation}
dY_{t}^{i}=(1+\eta^{i})a^{i}\,dt-dC_{t}^{i}-(1-q_{t}^{i})\big(p_{t}^{k^{i}}\,dt-dC_{t}^{i}\big)=\big(\eta^{i}a^{i}-(1-q_{t}^{i})(p_{t}^{k^{i}}-a^{i})\big)\,dt+q_{t}^{i}v^{i,0}\,dW_{t}^{0}+q_{t}^{i}v^{i}\,dW_{t}^{i}.
\end{equation}
The reinsurer's insurance surplus is generated by the business ceded by the entire insurer population, collected at the corresponding class-specific rates:
\begin{equation}
dY_{t}^{L}=\frac{1}{N}\sum_{i=1}^{N}(1-q_{t}^{i})\big(p_{t}^{k^{i}}\,dt-dC_{t}^{i}\big)=\frac{1}{N}\sum_{i=1}^{N}(1-q_{t}^{i})\big((p_{t}^{k^{i}}-a^{i})\,dt+v^{i,0}\,dW_{t}^{0}+v^{i}\,dW_{t}^{i}\big).
\end{equation}
As in \cite{HuKong2026}, the factor $1/N$ is an equal-weight market-size normalization that keeps the reinsurer's surplus of order one as $N$ grows.

The risk-free rate is normalized to zero. The risky assets available to insurer $i$ and the reinsurer satisfy
\begin{equation}
\frac{dS_{t}^{i}}{S_{t}^{i}}=\mu^{i}\,dt+\sigma^{i,0}\,dB_{t}^{0}+\sigma^{i}\,dB_{t}^{i},\qquad\frac{dS_{t}^{L}}{S_{t}^{L}}=\mu^{L}\,dt+\sigma^{L,0}\,dB_{t}^{0}+\sigma^{L}\,dB_{t}^{L},
\end{equation}
where $\mu^i$ and $\mu^L$ are the expected excess returns and $\sigma^{i,0},\sigma^i,\sigma^{L,0},\sigma^L>0$ are the corresponding common and idiosyncratic volatility coefficients. 

Motivated by cost-based perspectives on finer insurance classification \cite{GatzertEtAl2012,ElingEtAl2024}, we assume a recurring cost of maintaining additional class capacity. Let $c(K)\ge0$ denote this per-unit-time cost in the reinsurer's normalized surplus, with $c(1)=0$ and $c(K)$ strictly increasing in $K$. This is a modeling assumption about class capacity, distinct from the cost of acquiring information about insurers' risks or assessing those risks.

Let $\pi_t^i\in\mathbb R$ and $\pi_t^L\in\mathbb R$ denote the amounts invested in the risky assets by insurer $i$ and the reinsurer, respectively.
The wealth processes then satisfy $dX_t^i=dY_t^i+\pi_t^i\,dS_t^i/S_t^i$ and $dX_t^L=dY_t^L-c(K)\,dt+\pi_t^L\,dS_t^L/S_t^L$, that is,
\begin{align}
\label{eq:dynamics_insurer}
dX_{t}^{i}=&\big(\eta^{i}a^{i}-(1-q_{t}^{i})(p_{t}^{k^{i}}-a^{i})+\pi_{t}^{i}\mu^{i}\big)\,dt+q_{t}^{i}v^{i,0}\,dW_{t}^{0}+q_{t}^{i}v^{i}\,dW_{t}^{i}+\pi_{t}^{i}\sigma^{i,0}\,dB_{t}^{0}+\pi_{t}^{i}\sigma^{i}\,dB_{t}^{i},
\\
dX_{t}^{L}=&\Big(\frac{1}{N}\sum_{i=1}^{N}(1-q_{t}^{i})(p_{t}^{k^{i}}-a^{i})+\pi_{t}^{L}\mu^{L}-c(K)\Big)\,dt+\frac{1}{N}\sum_{i=1}^{N}(1-q_{t}^{i})v^{i,0}\,dW_{t}^{0}+\frac{1}{N}\sum_{i=1}^{N}(1-q_{t}^{i})v^{i}\,dW_{t}^{i} \nonumber
\\
&+\pi_{t}^{L}\sigma^{L,0}\,dB_{t}^{0}+\pi_{t}^{L}\sigma^{L}\,dB_{t}^{L}, \label{eq:dynamics_reinsurer}
\end{align}
with initial conditions $X_0^i=x^i$ and $X_0^L=x^L$.

Let $\overline{X}_{T}^{N}:=\frac{1}{N}\sum_{j=1}^{N}X_{T}^{j}$ denote the average terminal wealth of the insurer population. Each insurer evaluates its terminal wealth relative to this population average, as in competitive portfolio and insurance games; see, e.g., \cite{EspinosaTouzi2015,LackerZariphopoulos2019,dosReisPlatonov2022,LiangZhang2024,BoWangZhou2024}. Specifically, insurer $i$ has the CARA objective
\begin{equation}
\label{eq:Ji}
J^{i}\big((q^{i},\pi^{i});(q^{-i},\pi^{-i}),(K,g,\boldsymbol{p},\pi^{L})\big)=\mathbb{E}\Big[-\exp\Big(-\frac{1}{\gamma^{i}}\big(X_{T}^{i}-\theta^{i}\overline{X}_{T}^{N}\big)\Big)\Big],
\end{equation}
where $(q^{-i},\pi^{-i})$ denotes the controls of the other insurers, $\gamma^i>0$ is insurer $i$'s risk-tolerance parameter, and $\theta^i\in[0,1]$ is its relative performance parameter. A larger $\theta^i$ places greater weight on performance relative to the insurer population, while $\theta^i=0$ corresponds to no relative performance concern. We exclude the degenerate case $N=\theta^1=1$.

The reinsurer has the CARA objective
\begin{equation}
\label{eq:JL}
J^{L}\big((K,g,\boldsymbol{p},\pi^{L});(q^{1},\pi^{1}),\dots,(q^{N},\pi^{N})\big)=\mathbb{E}\Big[-\exp\Big(-\frac{1}{\gamma^{L}}X_{T}^{L}\Big)\Big],
\end{equation}
where $\gamma^L>0$ is the reinsurer's risk-tolerance parameter.

The reinsurer acts as the Stackelberg leader, choosing $K$, $g\in\mathcal G_K$, the premium-rate control $\boldsymbol p$, and its investment control $\pi^L$. The insurers then simultaneously choose their retention-investment controls, and the reinsurer anticipates the resulting follower equilibrium when choosing its control.

For each fixed $K$ and $g\in\mathcal G_K$, as in \cite{HuKong2026}, we restrict the premium-rate, retention, and investment controls to be constant:
\begin{equation}
\label{def:constcontrol}
q_{t}^{i}\equiv q^{i}\in[0,1],\qquad\pi_{t}^{i}\equiv\pi^{i}\in\mathbb{R},\qquad\boldsymbol{p}_{t}\equiv\boldsymbol{p}\in[0,\infty)^{K},\qquad\pi_{t}^{L}\equiv\pi^{L}\in\mathbb{R},\qquad i=1,\dots,N.
\end{equation}
The constant-strategy formulation is well established in relative-performance games with CARA preferences, where explicit constant Nash and mean field equilibria can be characterized \cite{LackerZariphopoulos2019}. It also provides a natural benchmark in reinsurance, where premium rates and cession proportions may be agreed upon at treaty inception or renewal and maintained over the contract period. Static reinsurance and investment strategies have also been considered in recent work \cite{OtsukiYagishita2026}. Under the constant-coefficient CARA--Gaussian formulation, this restriction reduces the follower game to a static mean--variance problem, allowing us to focus on the strategic interactions and combinatorial structure arising from endogenous classification and class-specific pricing.

\begin{definition}[Constant Stackelberg--Nash equilibrium]
Fix $K\in\{1,\dots,\bar K\}$, $g\in\mathcal G_K$, and a constant leader control $(\boldsymbol p,\pi^L)\in[0,\infty)^K\times\mathbb R$. A follower profile $(q^1,\pi^1),\dots,(q^N,\pi^N)$ is called a \emph{constant follower Nash equilibrium (NE) response to $(K,g,\boldsymbol p,\pi^L)$} if, for each insurer $i=1,\dots,N$,
\begin{equation}
J^{i}\big((q^{i},\pi^{i});(q^{-i},\pi^{-i}),(K,g,\boldsymbol{p},\pi^{L})\big)\ge J^{i}\big((\widetilde{q}^{i},\widetilde{\pi}^{i});(q^{-i},\pi^{-i}),(K,g,\boldsymbol{p},\pi^{L})\big)
\end{equation}
for all constant controls $\widetilde q^i\in[0,1]$ and $\widetilde\pi^i\in\mathbb R$.

A profile $(K^*,g^*,\boldsymbol{p}^{*},\pi^{L,*},q^{1,*},\pi^{1,*},\dots,q^{N,*},\pi^{N,*})$ is called a \emph{constant Stackelberg--Nash equilibrium} if $(q^{1,*},\pi^{1,*}),\dots,(q^{N,*},\pi^{N,*})$ is a constant follower Nash equilibrium response to $(K^*,g^*,\boldsymbol p^*,\pi^{L,*})$ and $(K^*,g^*,\boldsymbol p^*,\pi^{L,*})$ maximizes the reinsurer's objective \eqref{eq:JL} over $K\in\{1,\dots,\bar K\}$, $g\in\mathcal G_K$, $\boldsymbol p\in[0,\infty)^K$, and $\pi^L\in\mathbb R$, given the induced follower equilibrium response.
\end{definition}

We first characterize the follower Nash equilibrium for fixed $K$, $g$, and $\boldsymbol p$, and then substitute this response into the reinsurer's objective to formulate the resulting classification and pricing problem.

\subsection{Follower Nash Equilibrium Response}
\label{subsec:finite_followers}

We characterize the constant follower Nash equilibrium response for fixed $K\in\{1,\dots,\bar K\}$, $g\in\mathcal G_K$, and $\boldsymbol p\in[0,\infty)^K$. For notational simplicity, we suppress the dependence on $K$ and $g$ throughout this subsection. Since the reinsurer's investment control $\pi^L$ does not enter the insurers' wealth dynamics \eqref{eq:dynamics_insurer} or their objective \eqref{eq:Ji}, the follower equilibrium response depends on the leader's remaining control only through $\boldsymbol p$.

The follower-side derivation follows that of the common-rate model in \cite{HuKong2026}, with the scalar premium rate $p$ replaced by the class-specific premium rate $p^{k^i}$ faced by insurer $i$. Under the constant-control formulation \eqref{def:constcontrol}, the terminal wealth vector is jointly Gaussian, so the follower game reduces to a static mean--variance game in which the retention and investment decisions separate.

\begin{proposition}[Follower NE for a fixed premium-rate vector]
\label{prop:follower_response}
For every fixed $\boldsymbol p\in[0,\infty)^K$, the followers' game admits a unique constant follower Nash equilibrium response $(\widehat{q}^{1}(\boldsymbol{p}),\widehat{\pi}^{1},\dots,\widehat{q}^{N}(\boldsymbol{p}),\widehat{\pi}^{N})$.

Define the average common-insurance and common-financial exposures associated with the equilibrium by
\begin{equation}
\label{eq:Vhat_Sigmahat_def}
\widehat{V}^{N}(\boldsymbol{p}):=\frac{1}{N}\sum_{j=1}^{N}\widehat{q}^{j}(\boldsymbol{p})v^{j,0},\qquad\widehat{\Sigma}^{N}:=\frac{1}{N}\sum_{j=1}^{N}\widehat{\pi}^{j}\sigma^{j,0},
\end{equation}
and define, for each insurer $i$,
\begin{equation}
\label{eq:retention_incentive}
I^{i}(\boldsymbol{p},V):=\frac{(p^{k^{i}}-a^{i})+\frac{1}{\gamma^{i}}\theta^{i}v^{i,0}V}{\frac{1}{\gamma^{i}}\big[(v^{i,0})^{2}+(v^{i})^{2}(1-\theta^{i}/N)\big]},\qquad\boldsymbol{p}\in[0,\infty)^{K},\quad V\in\mathbb{R}.
\end{equation}
Then, for each insurer $i=1,\dots,N$,
\begin{equation}
\label{eq:pihat}
\widehat{\pi}^{i}=\frac{\mu^{i}+\frac{1}{\gamma^{i}}\theta^{i}\sigma^{i,0}\widehat{\Sigma}^{N}}{\frac{1}{\gamma^{i}}\big[(\sigma^{i,0})^{2}+(\sigma^{i})^{2}(1-\theta^{i}/N)\big]},\qquad\widehat{\Sigma}^{N}=\frac{\frac{1}{N}\sum_{j=1}^{N}\frac{\gamma^{j}\sigma^{j,0}\mu^{j}}{(\sigma^{j,0})^{2}+(\sigma^{j})^{2}(1-\theta^{j}/N)}}{1-\frac{1}{N}\sum_{j=1}^{N}\frac{\theta^{j}(\sigma^{j,0})^{2}}{(\sigma^{j,0})^{2}+(\sigma^{j})^{2}(1-\theta^{j}/N)}},
\end{equation}
and
\begin{equation}
\label{eq:qhat_projection}
\widehat{q}^{i}(\boldsymbol{p})=\Pi_{[0,1]}\big(I^{i}(\boldsymbol{p},\widehat{V}^{N}(\boldsymbol{p}))\big),
\end{equation}
where $\Pi_{[0,1]}:\mathbb R\to[0,1]$ denotes projection onto $[0,1]$. The average common-insurance exposure $\widehat V^N(\boldsymbol p)$ is determined as the unique solution of the scalar fixed-point equation for $V$:
\begin{equation}
\label{eq:fixed_point_V}
V=\frac{1}{N}\sum_{j=1}^{N}v^{j,0}\Pi_{[0,1]}\big(I^{j}(\boldsymbol{p},V)\big).
\end{equation}
\end{proposition}

\begin{proof}
See \ref{app:2.1}.
\end{proof}

Although the reinsurer now chooses a $K$-dimensional premium-rate vector, the interaction among insurers continues to operate through the single average common-insurance exposure $\widehat V^N(\boldsymbol p)$, as in the common-rate model of \cite{HuKong2026}. Thus, for each fixed $\boldsymbol p$, the follower equilibrium reduces to the scalar fixed-point equation \eqref{eq:fixed_point_V}. Once $\widehat V^N(\boldsymbol p)$ is determined, the equilibrium retention responses follow from \eqref{eq:qhat_projection}, while the investment responses are independent of $\boldsymbol p$ and are given explicitly by \eqref{eq:pihat}.

The quantity inside the projection in \eqref{eq:qhat_projection} is insurer $i$'s \emph{equilibrium retention incentive}:
\begin{equation}
\label{eq:retention_incentive_equilibrium}
I^{i}\big(\boldsymbol{p},\widehat{V}^{N}(\boldsymbol{p})\big)=\frac{(p^{k^{i}}-a^{i})+\frac{1}{\gamma^{i}}\theta^{i}v^{i,0}\widehat{V}^{N}(\boldsymbol{p})}{\frac{1}{\gamma^{i}}\big[(v^{i,0})^{2}+(v^{i})^{2}(1-\theta^{i}/N)\big]}.
\end{equation}
A nonpositive incentive gives full cession, an incentive strictly between $0$ and $1$ gives partial retention, and an incentive at least $1$ gives full retention. The premium-loss spread $p^{k^i}-a^i$ is the direct effect of the premium rate assigned to insurer $i$'s class, while the population-dependent term $\frac{1}{\gamma^{i}}\theta^{i}v^{i,0}\widehat{V}^{N}(\boldsymbol{p})$ reflects its relative performance concern. The denominator scales these effects by the insurer's CARA risk-aversion coefficient $1/\gamma^i$ and claim volatilities. The population-dependent term decomposes across classes as
\begin{equation}
\frac{1}{\gamma^{i}}\theta^{i}v^{i,0}\widehat{V}^{N}(\boldsymbol{p})=\frac{1}{\gamma^{i}}\theta^{i}v^{i,0}\frac{1}{N}\sum_{j=1}^{N}\widehat{q}^{j}(\boldsymbol{p})v^{j,0}=\frac{1}{\gamma^{i}}\theta^{i}v^{i,0}\sum_{\ell=1}^{K}\frac{1}{N}\sum_{j\in\mathcal{I}_{\ell}^{N}}\widehat{q}^{j}(\boldsymbol{p})v^{j,0},
\end{equation}
where $\mathcal I_k^N:=\{j\in\{1,\dots,N\}:k^j=k\}$ for $k\in\mathcal K$, and the $\ell$th summand is the contribution of class $\ell$ to $\widehat V^N(\boldsymbol p)$. Insurer $i$'s incentive therefore depends on the retention decisions of the entire population, not only on those of its own class. If $\theta^i=0$, this dependence disappears and
\begin{equation}
\label{eq:qhat_theta_zero}
\widehat{q}^{i}(\boldsymbol{p})=\Pi_{[0,1]}\Big(\frac{p^{k^{i}}-a^{i}}{\frac{1}{\gamma^{i}}\big[(v^{i,0})^{2}+(v^{i})^{2}\big]}\Big),
\end{equation}
so insurer $i$ responds only to its own class rate.

We next study how the follower equilibrium retentions respond to the premium-rate vector. This response is relevant for the leader's problem because the reinsurer anticipates the induced follower equilibrium when choosing its class-specific premium rates. Since the equilibrium investment responses are independent of $\boldsymbol p$, it remains to characterize the dependence of $\widehat q^1(\boldsymbol p),\dots,\widehat q^N(\boldsymbol p)$ on $\boldsymbol p$. We write $\boldsymbol p\le\boldsymbol p'$ for the coordinatewise order on $[0,\infty)^K$.

\begin{proposition}[Premium-rate response of NE retentions]
\label{prop:premium_response}
The map $\boldsymbol p\mapsto\widehat V^N(\boldsymbol p)$ is continuous on $[0,\infty)^K$, and so is $\boldsymbol p\mapsto\widehat q^i(\boldsymbol p)$ for each insurer $i=1,\dots,N$. Moreover, if $\boldsymbol p\le\boldsymbol p'$, then $\widehat V^N(\boldsymbol p)\le\widehat V^N(\boldsymbol p')$ and $\widehat q^i(\boldsymbol p)\le\widehat q^i(\boldsymbol p')$ for all $i=1,\dots,N$.

Define the maximal average common-insurance exposure and its classwise contributions by
\begin{equation}
\label{eq:classwise_max_exposure}
\bar{V}^{N}:=\frac{1}{N}\sum_{j=1}^{N}v^{j,0},\qquad\bar{V}^{N,k}:=\frac{1}{N}\sum_{j\in\mathcal{I}_{k}^{N}}v^{j,0},\qquad k\in\mathcal{K},
\end{equation}
so that $\bar V^N=\sum_{k=1}^K\bar V^{N,k}$. For each $k\in\mathcal K$ with $\mathcal I_k^N\neq\emptyset$, define the classwise lower and upper premium-rate bounds by
\begin{equation}
\label{eq:pminmax}
\begin{aligned}
&p^{k,\min}:=\max\Big\{0,\,\min_{i\in\mathcal{I}_{k}^{N}}\Big[a^{i}-\frac{1}{\gamma^{i}}\theta^{i}v^{i,0}\big(\bar{V}^{N}-\bar{V}^{N,k}\big)\Big]\Big\},
\\
&p^{k,\max}:=\max_{i\in\mathcal{I}_{k}^{N}}\Big\{ a^{i}+\frac{1}{\gamma^{i}}\big[(v^{i,0})^{2}+(v^{i})^{2}(1-\theta^{i}/N)\big]-\frac{1}{\gamma^{i}}\theta^{i}v^{i,0}\bar{V}^{N,k}\Big\}.
\end{aligned}
\end{equation}
Then $p^{k,\min}<p^{k,\max}$ for every $k\in\mathcal K$ with $\mathcal I_k^N\neq\emptyset$. Moreover, for every such $k$ and every $\boldsymbol p\in[0,\infty)^K$, regardless of the premium rates assigned to the other classes,
\begin{equation}
\label{eq:classwise_full_retention_bound}
\widehat{q}^{i}(\boldsymbol{p})=1\quad\text{for all }i\in\mathcal{I}_{k}^{N}\quad\text{whenever}\quad p^{k}\ge p^{k,\max},
\end{equation}
and, if in addition $p^{k,\min}>0$,
\begin{equation}
\label{eq:classwise_full_cession_bound}
\widehat{q}^{i}(\boldsymbol{p})=0\quad\text{for all }i\in\mathcal{I}_{k}^{N}\quad\text{whenever}\quad0\le p^{k}\le p^{k,\min}.
\end{equation}
\end{proposition}

\begin{proof}
See \ref{app:2.2}.
\end{proof}

The monotonicity in Proposition~\ref{prop:premium_response} combines a direct and an indirect effect. For a nonempty class $k$, an increase in $p^k$ directly raises the retention incentives of insurers in class $k$; their increased retention raises $\widehat V^N(\boldsymbol p)$, which in turn strengthens the retention incentives of every insurer with $\theta^i>0$, whether inside or outside class $k$, through the population-dependent term in \eqref{eq:retention_incentive_equilibrium}. We refer to this as the \emph{cross-class spillover}. In \cite{HuKong2026} this channel operates within a population facing a single premium rate; here it also links insurers in different classes. Raising $p^k$ therefore can affect the retentions of insurers not only inside class $k$ but also outside it, so the reinsurer's choice of one class rate cannot be separated from its choice of the others.

The bounds in \eqref{eq:pminmax} are classwise; they constrain an entire class at once. The upper bound $p^{k,\max}$ uses the common-insurance exposure $\bar V^{N,k}$ generated by class $k$ itself when that class fully retains, whereas the lower bound $p^{k,\min}$ accounts for the maximal exposure that can be generated outside class $k$, namely $\bar V^N-\bar V^{N,k}$. Each bound therefore uses the least favorable configuration of the other classes, which is why the conclusions hold regardless of the rates they are charged. The bound $p^{k,\min}$ can equal zero, in which case \eqref{eq:classwise_full_cession_bound} is vacuous; by \eqref{eq:pminmax} this occurs when the retention pressure that the rest of the market can exert on some insurer in class $k$ outweighs its own expected claim rate.

The bounds in \eqref{eq:pminmax} are sufficient but not necessary, and they constrain a class as a whole rather than its individual members. In the common-rate model of \cite{HuKong2026}, by contrast, each insurer has its own pair of thresholds, giving a necessary and sufficient condition for its retention status; ordering the $2N$ thresholds partitions the premium interval into finitely many intervals on which the retention status of every insurer is fixed, and this partition is what makes the leader's premium problem explicit. Here, the thresholds for insurer $i$ cannot be determined from its own class rate $p^{k^i}$ alone, since $I^i(\boldsymbol p,\widehat V^N(\boldsymbol p))$ may also depend on rates assigned to other classes through $\widehat V^N(\boldsymbol p)$. A corresponding partition of the premium domain therefore requires a different construction.

\subsection{Leader's Optimization Problem and Constant Stackelberg--Nash Equilibrium}
\label{subsec:finite_leader}

We now solve the leader's problem after substituting the follower Nash equilibrium response characterized in Proposition~\ref{prop:follower_response}. For each $K\in\{1,\dots,\bar K\}$, the reinsurer chooses $g\in\mathcal G_K$, and, for fixed $(K,g)$, chooses $\boldsymbol p\in[0,\infty)^K$. As in the common-rate model of \cite{HuKong2026}, applying the CARA--Gaussian reduction to the reinsurer's objective separates the investment decision from the choices of $K$, $g$, and $\boldsymbol p$. Discarding the terms that do not depend on the leader's choices and dividing by $T>0$, the reinsurer's problem is equivalent to maximizing
\begin{equation}
\label{eq:leader_reduced_objective}
\mu^{L}\pi^{L}-\frac{1}{2\gamma^{L}}\big[(\sigma^{L,0})^{2}+(\sigma^{L})^{2}\big](\pi^{L})^{2}+\mathcal{J}_{K,g}^{L}(\boldsymbol{p})-c(K),
\end{equation}
where the reduced premium objective $\mathcal J_{K,g}^L$ is defined by
\begin{equation}
\label{eq:leader_premium_objective}
\mathcal{J}_{K,g}^{L}(\boldsymbol{p}):=\frac{1}{N}\sum_{i=1}^{N}\big(1-\widehat{q}^{i}(\boldsymbol{p})\big)(p^{k^{i}}-a^{i})-\frac{1}{2\gamma^{L}}\Big[\Big(\frac{1}{N}\sum_{i=1}^{N}\big(1-\widehat{q}^{i}(\boldsymbol{p})\big)v^{i,0}\Big)^{2}+\frac{1}{N^{2}}\sum_{i=1}^{N}\big(1-\widehat{q}^{i}(\boldsymbol{p})\big)^{2}(v^{i})^{2}\Big].
\end{equation}

For notational convenience, if $\mathcal I_k^N=\emptyset$, set $p^{k,\min}=p^{k,\max}=0$. The classwise premium-rate bounds in Proposition~\ref{prop:premium_response} will be used below to restrict, for fixed $K$ and $g$, the premium problem from the unbounded orthant $[0,\infty)^K$ to the compact set
\begin{equation}
\label{eq:premium_box}
\mathcal{B}_{K,g}^{N}:=\prod_{k=1}^{K}[p^{k,\min},\,p^{k,\max}]\subset[0,\infty)^{K}.
\end{equation}

\begin{proposition}[Constant Stackelberg--Nash equilibria]
\label{prop:leader_equilibrium}
The leader's optimal investment control is unique and is given by
\begin{equation}
\label{eq:pistar_finite}
\pi^{L,*}=\frac{\gamma^{L}\mu^{L}}{(\sigma^{L,0})^{2}+(\sigma^{L})^{2}}.
\end{equation}
For every fixed $K\in\{1,\dots,\bar K\}$ and $g\in\mathcal G_K$, the reduced premium objective $\mathcal J_{K,g}^L$ attains its maximum on $\mathcal B_{K,g}^N$. Moreover, there exists at least one pair $(K^*,g^*)$ satisfying
\begin{equation}
\label{eq:classification_argmax}
(K^*,g^*)\in\underset{\substack{K\in\{1,\dots,\bar K\}\\g\in\mathcal G_K}}{\arg\max}\,\Big\{\max_{\boldsymbol p\in\mathcal B_{K,g}^N}\mathcal J_{K,g}^L(\boldsymbol p)-c(K)\Big\}.
\end{equation}
For any such $(K^*,g^*)$, there exists at least one optimal premium-rate vector $\boldsymbol p^*$ satisfying
\begin{equation}
\label{eq:pstar_argmax}
\boldsymbol{p}^{*}\in\underset{\boldsymbol{p}\in\mathcal{B}_{K^*,g^*}^{N}}{\arg\max}\,\mathcal{J}_{K^*,g^*}^{L}(\boldsymbol{p}).
\end{equation}
For any such $\boldsymbol p^*$, define
\begin{equation}
q^{i,*}:=\widehat{q}^{i}(\boldsymbol{p}^{*}),\qquad\pi^{i,*}:=\widehat{\pi}^{i},\qquad i=1,\dots,N,
\end{equation}
where the follower equilibrium response is evaluated under $(K^*,g^*)$. Then $(K^*,g^*,\boldsymbol{p}^{*},\pi^{L,*},q^{1,*},\pi^{1,*}$, $\dots,q^{N,*},\pi^{N,*})$ is a constant Stackelberg--Nash equilibrium. The optimal choices of $K$, $g$, and $\boldsymbol p$ need not be unique, and therefore the constant Stackelberg--Nash equilibrium need not be unique.
\end{proposition}

\begin{proof}
See \ref{app:2.3}.
\end{proof}

For fixed $K$ and $g$, although $\boldsymbol p$ is chosen from the unbounded set $[0,\infty)^K$, an optimal premium-rate vector can always be selected from the compact set $\mathcal B_{K,g}^N$. This domain is not imposed exogenously. If $\mathcal I_k^N=\emptyset$, the coordinate $p^k$ affects neither the follower equilibrium nor \eqref{eq:leader_premium_objective}, and hence may be set equal to zero without changing the objective. Now fix a nonempty class $k\in\mathcal K$ and hold the other coordinates fixed. If $p^k<p^{k,\min}$, all insurers in class $k$ fully cede by Proposition~\ref{prop:premium_response}, and they still do at $p^{k,\min}$; raising $p^k$ to $p^{k,\min}$ therefore leaves the follower equilibrium unchanged and increases the reinsurer's premium income from class $k$. If $p^k>p^{k,\max}$, all insurers in class $k$ fully retain and contribute nothing to \eqref{eq:leader_premium_objective}; lowering $p^k$ to $p^{k,\max}$ leaves both the follower equilibrium and the objective unchanged. Applying this coordinatewise yields
\begin{equation}
\label{eq:leader_domain_reduction}
\max_{\boldsymbol{p}\in[0,\infty)^{K}}\mathcal{J}_{K,g}^{L}(\boldsymbol{p})=\max_{\boldsymbol{p}\in\mathcal{B}_{K,g}^{N}}\mathcal{J}_{K,g}^{L}(\boldsymbol{p}).
\end{equation}
Thus, $\mathcal B_{K,g}^N$ always contains an optimal premium-rate vector. This does not imply that every maximizer over $[0,\infty)^K$ must lie in $\mathcal B_{K,g}^N$. Premium coordinates corresponding to empty classes are payoff-irrelevant. For nonempty classes, premium coordinates above their upper classwise bounds may generate payoff-equivalent maximizers with the same follower equilibrium, although the resulting Stackelberg--Nash equilibrium profiles differ in their premium coordinates.

The existence of $(K^*,g^*)$ in Proposition~\ref{prop:leader_equilibrium} does not require $\mathcal G_K$ itself to be finite or compact. For fixed $N$ and $K$, a rule $g\in\mathcal G_K$ affects the finite-player game only through the induced classification of the $N$ insurers, represented by the label vector $(g(\zeta^1),\dots,g(\zeta^N))\in\mathcal K^N$. Hence $\mathcal G_K$ induces at most $K^N$ distinct label vectors on the given insurer population. For each induced label vector, the premium problem attains its maximum on the corresponding compact set $\mathcal B_{K,g}^N$, and $K$ ranges over the finite set $\{1,\dots,\bar K\}$. The outer maximization in \eqref{eq:classification_argmax} therefore also attains its maximum. Thus, the finite-player leader problem reduces to finitely many premium optimization problems for fixed $K$ and $g$. Section~\ref{subsec:finite_algorithm} gives an exact finite procedure for solving each such problem.

The preceding existence result does not require any relation among the classification families for different values of $K$. Although $K$ is generally a class capacity and some class labels may be unused, a natural additional condition allows $K$ at an optimum to be interpreted as the number of distinct pricing classes actually used by the reinsurer. We say that the collection $(\mathcal G_K)_{K=1}^{\bar K}$ is \emph{closed under coarsening} if, for every $K\in\{1,\dots,\bar K\}$, $g\in\mathcal G_K$, $1\le r\le K$, and every surjection $\phi:\{1,\dots,K\}\to\{1,\dots,r\}$, $\phi\circ g\in\mathcal G_r$. This condition is natural when the reinsurer may merge class labels under an admissible classification rule, with the resulting rule remaining admissible at the reduced class capacity. Under this condition and the strict increase of $c(K)$, every optimal choice $(K^*,g^*,\boldsymbol p^*)$ uses every class label. Indeed, if a label were unused under $g^*$, it could be removed without changing any insurer's premium, the follower equilibrium, or the reduced premium objective, while strictly reducing the class-capacity cost. Similarly, if two distinct labels used under $g^*$ were assigned the same premium rate, they could be merged without changing any insurer's premium, the follower equilibrium, or the reduced premium objective, again strictly reducing the class-capacity cost. Thus, the premium rates assigned to the optimal classes are pairwise distinct. Taking $r=K$ in the coarsening condition also permits relabeling, so an optimal choice can be represented so that $p^{1,*}<\cdots<p^{K^*,*}$.

\subsection{Retention Regions and Premium Optimization}
\label{subsec:finite_algorithm}

Fix $K\in\{1,\dots,\bar K\}$ and $g\in\mathcal G_K$. Throughout this subsection, we solve the corresponding premium problem with $K$ and $g$ held fixed. If $\mathcal I_k^N=\emptyset$ for some $k$, the coordinate $p^k$ affects neither the follower equilibrium nor the reduced premium objective, so it may be fixed at zero and omitted from the optimization. The construction below is therefore stated for the case $\mathcal I_k^N\neq\emptyset$ for every $k\in\mathcal K$; if some classes are empty, the same construction is applied after deleting their premium coordinates. For notational simplicity, throughout this subsection we suppress the dependence on the fixed $K$ and $g$ and write $\mathcal J^L:=\mathcal J_{K,g}^L$ and $\mathcal B^N:=\mathcal B_{K,g}^N$.

It remains to make the maximization of $\mathcal J^L(\boldsymbol p)$ explicit. The difficulty is that $\mathcal J^L(\boldsymbol p)$ depends on $\widehat q^1(\boldsymbol p),\dots,\widehat q^N(\boldsymbol p)$, which are defined implicitly through the fixed-point equation \eqref{eq:fixed_point_V} and the projection formula \eqref{eq:qhat_projection}. For a pair $(\boldsymbol p,V)$, insurer $i$ is on the full-cession, partial-retention, or full-retention branch of \eqref{eq:qhat_projection} according as $I^i(\boldsymbol p,V)\le0$, $0<I^i(\boldsymbol p,V)<1$, or $I^i(\boldsymbol p,V)\ge1$, respectively. A partition $(\mathcal C,\mathcal P,\mathcal R)$ of $\{1,\dots,N\}$ specifying these branches is called a \emph{follower retention configuration}. Once a configuration is prescribed, \eqref{eq:fixed_point_V} becomes a linear equation for $V$, and the follower equilibrium and $\mathcal J^L$ follow in closed form. We associate with each configuration a closed set of premium-rate vectors on which these branch formulas are consistent. The nonempty ones are compact polytopes covering $\mathcal B^N$, and the leader's objective is at most quadratic on each.

Fix a follower retention configuration $(\mathcal C,\mathcal P,\mathcal R)$. If it is realized at some $\boldsymbol p\in\mathcal B^N$, then \eqref{eq:qhat_projection} gives
\begin{equation}
\widehat{q}^{i}(\boldsymbol{p})=\begin{cases}
0, & i\in\mathcal{C},\\
I^{i}\big(\boldsymbol{p},\widehat{V}^{N}(\boldsymbol{p})\big), & i\in\mathcal{P},\\
1, & i\in\mathcal{R},
\end{cases}
\end{equation}
and substituting into \eqref{eq:Vhat_Sigmahat_def} yields
\begin{equation}
\label{eq:V_configuration_fixed_point}
\widehat{V}^{N}(\boldsymbol{p})=\frac{1}{N}\sum_{i\in\mathcal{R}}v^{i,0}+\frac{1}{N}\sum_{i\in\mathcal{P}}v^{i,0}I^{i}\big(\boldsymbol{p},\widehat{V}^{N}(\boldsymbol{p})\big).
\end{equation}
By \eqref{eq:retention_incentive}, this is a linear equation for $\widehat V^N(\boldsymbol p)$, whose solution is
\begin{equation}
\label{eq:V_configuration}
V_{\mathcal{C},\mathcal{P},\mathcal{R}}^{N}(\boldsymbol{p}):=\frac{\frac{1}{N}\sum_{i\in\mathcal{R}}v^{i,0}+\frac{1}{N}\sum_{i\in\mathcal{P}}\frac{\gamma^{i}v^{i,0}(p^{k^{i}}-a^{i})}{(v^{i,0})^{2}+(v^{i})^{2}(1-\theta^{i}/N)}}{1-\frac{1}{N}\sum_{i\in\mathcal{P}}\frac{\theta^{i}(v^{i,0})^{2}}{(v^{i,0})^{2}+(v^{i})^{2}(1-\theta^{i}/N)}}.
\end{equation}
The denominator is a constant in $(0,1]$, so $V_{\mathcal C,\mathcal P,\mathcal R}^{N}$ is affine in $\boldsymbol p$.

The set of $\boldsymbol p$ for which the prescribed branches are consistent with \eqref{eq:V_configuration} forms the \emph{retention region}
\begin{align}
\label{eq:retention_region}
\mathcal{D}_{\mathcal{C},\mathcal{P},\mathcal{R}}^{N}:=\big\{\boldsymbol{p}\in\mathcal{B}^{N}:\ & I^{i}\big(\boldsymbol{p},V_{\mathcal{C},\mathcal{P},\mathcal{R}}^{N}(\boldsymbol{p})\big)\le0, && i\in\mathcal{C},
\\
& 0\le I^{i}\big(\boldsymbol{p},V_{\mathcal{C},\mathcal{P},\mathcal{R}}^{N}(\boldsymbol{p})\big)\le1, && i\in\mathcal{P},
\\
& I^{i}\big(\boldsymbol{p},V_{\mathcal{C},\mathcal{P},\mathcal{R}}^{N}(\boldsymbol{p})\big)\ge1, && i\in\mathcal{R}\big\}.
\end{align}
Since $V_{\mathcal C,\mathcal P,\mathcal R}^{N}$ and $I^i$ are affine, every condition in \eqref{eq:retention_region} is linear in $\boldsymbol p$, so $\mathcal D_{\mathcal C,\mathcal P,\mathcal R}^{N}$ is either empty or a compact convex polytope. The conditions for $i\in\mathcal P$ are stated with weak inequalities, so $\mathcal D_{\mathcal C,\mathcal P,\mathcal R}^{N}$ contains the premium-rate vectors at which $I^i$ equals $0$ or $1$. Such a premium-rate vector therefore lies in the retention regions of several configurations.

\begin{proposition}[Retention region representation]
\label{prop:retention_regions}
Let $(\mathcal C,\mathcal P,\mathcal R)$ be a follower retention configuration. For every $\boldsymbol p\in\mathcal D_{\mathcal C,\mathcal P,\mathcal R}^{N}$, the unique follower Nash equilibrium of Proposition~\ref{prop:follower_response} satisfies
\begin{equation}
\label{eq:configuration_equilibrium}
\widehat{V}^{N}(\boldsymbol{p})=V_{\mathcal{C},\mathcal{P},\mathcal{R}}^{N}(\boldsymbol{p}),\qquad\widehat{q}^{i}(\boldsymbol{p})=\begin{cases}
0, & i\in\mathcal{C},\\
I^{i}\big(\boldsymbol{p},V_{\mathcal{C},\mathcal{P},\mathcal{R}}^{N}(\boldsymbol{p})\big), & i\in\mathcal{P},\\
1, & i\in\mathcal{R},
\end{cases}
\end{equation}
so that $\mathcal J^L$ is a polynomial of degree at most two on $\mathcal D_{\mathcal C,\mathcal P,\mathcal R}^{N}$. Moreover, the retention regions cover the premium domain:
\begin{equation}
\label{eq:retention_region_cover}
\mathcal{B}^{N}=\bigcup_{(\mathcal{C},\mathcal{P},\mathcal{R})}\mathcal{D}_{\mathcal{C},\mathcal{P},\mathcal{R}}^{N},
\end{equation}
where the union is over all follower retention configurations.
\end{proposition}

\begin{proof}
See \ref{app:2.4}.
\end{proof}

This piecewise-affine structure over a polyhedral cover is reminiscent of the critical-region decomposition in multiparametric quadratic programming \cite{Bemporad2002}, with follower retention configurations playing the role of active sets. Here, however, the configurations are induced by the Nash equilibrium of interacting insurers, and the lifted hyperplane arrangement constructed below shows that only polynomially many of them need to be examined for fixed $K$.

Proposition~\ref{prop:retention_regions} reduces the premium problem to
\begin{equation}
\label{eq:regional_leader_reduction}
\max_{\boldsymbol{p}\in\mathcal{B}^{N}}\mathcal{J}^{L}(\boldsymbol{p})=\max_{\substack{(\mathcal{C},\mathcal{P},\mathcal{R})\\
\mathcal{D}_{\mathcal{C},\mathcal{P},\mathcal{R}}^{N}\neq\emptyset
}
}\;\max_{\boldsymbol{p}\in\mathcal{D}_{\mathcal{C},\mathcal{P},\mathcal{R}}^{N}}\mathcal{J}^{L}(\boldsymbol{p}),
\end{equation}
so that, once the nonempty retention regions are identified, the original problem becomes a finite collection of quadratic programs over compact polytopes. Although \eqref{eq:regional_leader_reduction} is written over all nonempty retention regions, it is sufficient to optimize over any collection of retention regions whose union covers $\mathcal B^N$. Rather than enumerate all $3^N$ follower retention configurations, we obtain such a covering family from a fixed-dimensional hyperplane arrangement.

Regard $V$ in $I^i(\boldsymbol p,V)$ as an independent coordinate and consider the lifted domain $\mathcal B^N\times[0,\bar V^N]\subset\mathbb R^{K+1}$. For each insurer $i$, the switching conditions $I^i(\boldsymbol p,V)=0$ and $I^i(\boldsymbol p,V)=1$ define two parallel affine hyperplanes, and these $2N$ hyperplanes divide the lifted domain into polyhedral cells. On a cell of full dimension $K+1$, each $I^i(\boldsymbol p,V)$ satisfies exactly one of $I^i<0$, $0<I^i<1$, or $I^i>1$ throughout, so the cell determines a unique follower retention configuration. The $2N$ switching hyperplanes divide the lifted domain into at most $\sum_{j=0}^{K+1}\binom{2N}{j}$ full-dimensional cells, which is polynomial in $N$ for fixed $K$; see \cite{Matousek2002}. Each configuration generated by a full-dimensional cell determines $V_{\mathcal C,\mathcal P,\mathcal R}^{N}$ through \eqref{eq:V_configuration} and hence a retention region through \eqref{eq:retention_region}. The nonempty retention regions obtained from these configurations cover $\mathcal B^N$.

It remains to solve the quadratic maximization problem on each nonempty retention region. The regional objective need not be concave, so these are in general nonconvex quadratic programs over polytopes. Such problems can be computationally difficult in general; for example, \cite{PardalosVavasis1991} shows that quadratic minimization remains NP-hard when the Hessian has only one negative eigenvalue. In our setting, each regional problem is $K$-dimensional, with $K$ fixed. We use a recursive facewise search on each region, following the classical idea of reducing polyhedrally constrained nonconvex optimization to lower-dimensional faces; see \cite{Burdet1973}. The procedure yields the complete maximizing set on each region. Other exact global quadratic-programming methods could instead be used to obtain a regional optimizer; see, e.g., \cite{BurerVandenbussche2008,HuMitchellPang2012}.

We refer to the following three steps as the \emph{regional enumeration procedure}:

\begin{enumerate}
\item \textbf{Generate retention regions.}
Enumerate the full-dimensional cells of the arrangement of the $2N$ switching hyperplanes in $\mathcal B^N\times[0,\bar V^N]$, record the distinct follower retention configurations determined by these cells, construct $V_{\mathcal C,\mathcal P,\mathcal R}^{N}$ from \eqref{eq:V_configuration} and $\mathcal D_{\mathcal C,\mathcal P,\mathcal R}^{N}$ from \eqref{eq:retention_region}, and retain the nonempty regions.

\item \textbf{Maximize on each region.}
For every region $\mathcal D_{\mathcal C,\mathcal P,\mathcal R}^{N}$ retained in Step~1, substitute \eqref{eq:configuration_equilibrium} into \eqref{eq:leader_premium_objective}. Starting with $F=\mathcal D_{\mathcal C,\mathcal P,\mathcal R}^{N}$, apply the following recursive routine, which returns the maximal value of $\mathcal J^L$ on $F$ and its complete maximizing set.

    \begin{enumerate}
    \item If $\mathcal J^L$ is constant on $F$, return its common value and $F$ as the maximizing set.
    
    \item If $\mathcal J^L$ is nonconstant affine on $F$, use linear programming to obtain its maximal value on $F$ and return the set of all points in $F$ attaining this value.
    
    \item If the restriction of $\mathcal J^L$ to the affine hull of $F$ is genuinely quadratic, concave, and has a stationary point in $F$, return its maximal value and the intersection of $F$ with the stationary set of this restriction.
    
    \item Otherwise, every maximizer on $F$ lies on its relative boundary. For every facet $G$ of $F$, repeat Steps~2(a)--2(d) with $F$ replaced by $G$. Compare the maximal values returned by these facets and return the largest value together with the union of the corresponding maximizing sets over all facets attaining that value.
    \end{enumerate}

The recursion terminates because the dimension decreases whenever Step~2(d) is applied.

\item \textbf{Select the global maximizers.}
Compare the maximal values returned for the regions retained in Step~1 and keep every regional maximizing set attaining the largest value. Their union is $\arg\max_{\boldsymbol p\in\mathcal B^N}\mathcal J^L(\boldsymbol p)$.
\end{enumerate}

\begin{proposition}[Exact computation of optimal premium-rate vectors]
\label{prop:finite_computation}
For fixed $K\in\{1,\dots,\bar K\}$ and $g\in\mathcal G_K$, after deleting any premium coordinates corresponding to empty classes, the regional enumeration procedure outputs the complete set of maximizers of $\mathcal J^L$ on $\mathcal B^N$ as a finite union of polytopes, with arithmetic complexity $O_K(N^{2K+2})$ for fixed $K$.
\end{proposition}

\begin{proof}
See \ref{app:2.5}.
\end{proof}

Proposition~\ref{prop:finite_computation} relies essentially on $K$ being fixed. The degree and constants in the polynomial complexity bound may depend on $K$, and no polynomial-complexity claim is made when $N$ and $K$ grow jointly. We count arithmetic operations and do not address bit complexity or numerical stability.

Proposition~\ref{prop:finite_computation} gives the complete set of optimal premium-rate vectors on $\mathcal B^N$ for the fixed $K$ and $g$. By the coordinatewise argument leading to \eqref{eq:leader_domain_reduction}, the maximizers on $[0,\infty)^K$ for the nonempty classes are exactly those obtained from the maximizers on $\mathcal B^N$ by independently raising the coordinates that equal $p^{k,\max}$. Thus, the premium problem can be solved exactly in finitely many arithmetic operations for every fixed $K$ and $g$, with polynomial complexity in $N$ for fixed $K$.

For each $K$, only finitely many label vectors can be induced on the given insurer population. Whenever these induced label vectors can be enumerated from $\mathcal G_K$, combining the procedure above with the finite outer comparison in \eqref{eq:classification_argmax} yields an exact finite computation of the constant Stackelberg--Nash equilibria. No polynomial-complexity claim is made for this outer classification search without additional structure on the families $\mathcal G_K$.

\section{Stackelberg Mean Field Game}
\label{sec:smfg}

\subsection{Mean-Field Formulation and Equilibrium Concept}
\label{subsec:smfg_formulation}

We now formulate the mean-field counterpart of the finite-player Stackelberg--Nash game in Section~\ref{sec:finite_game}. As in the common-rate model of \cite{HuKong2026}, the market consists of one reinsurer and a continuum of infinitesimal heterogeneous insurers. As in the finite-player model, the classification of insurers and the associated class-specific pricing are endogenous to the reinsurer's problem. Apart from this extension, the insurance and financial-market structure, CARA preferences, relative performance criterion, and Stackelberg formulation are unchanged.

Heterogeneity across insurers is represented by a random type vector
\begin{equation}
\label{eq:type_MF}
\zeta=(x,\eta,a,\gamma,\theta,v^{0},v,\mu,\sigma^{0},\sigma)\in\mathcal Z.
\end{equation}
The coordinates of $\zeta$ have the same interpretations as the corresponding finite-player characteristics in Section~\ref{subsec:finite_formulation}. For the mean-field analysis, we assume that the type space $\mathcal Z$ introduced in \eqref{eq:type_space_finite} is compact.

For the mean-field analysis, we further assume that every rule $g\in\mathcal G_K$, $K\in\{1,\dots,\bar K\}$, is Borel measurable. Given $K$ and $g\in\mathcal G_K$, write $\kappa:=g(\zeta)\in\mathcal K=\{1,\dots,K\}$ for the class label assigned to the representative insurer. Then $\kappa$ is
$\sigma(\zeta)$-measurable. The law of $\zeta$ together with $g$ determines the population share of each class and, for every class with positive population share, the distribution of insurer characteristics within that class; some labels in $\mathcal K$ may have zero population share.

Let $(\Omega,\mathcal F,\mathbb P)$ support the random type vector $\zeta$ and mutually independent standard Brownian motions $W^0,W,B^0,B,B^L$, and assume that $\zeta$ is independent of these Brownian motions. Here $W^0$ and $B^0$ represent common insurance and financial shocks, respectively, while $W$ and $B$ are the corresponding idiosyncratic shocks and $B^L$ is the reinsurer-specific financial shock. Let $\mathbb F^0=(\mathcal F_t^0)_{0\le t\le T}$ denote the usual augmentation of the filtration generated by $(W^0,B^0)$.

As in the finite-player formulation, we restrict attention to constant controls. Given $K$ and $g$, the reinsurer chooses
\begin{equation}
\boldsymbol{p}_{t}\equiv\boldsymbol{p}=(p^{1},\dots,p^{K})\in[0,\infty)^{K},\qquad\pi_{t}^{L}\equiv\pi^{L}\in\mathbb{R},
\end{equation}
and a representative insurer of type $\zeta$ faces the premium rate $p^\kappa$ associated with its class $\kappa=g(\zeta)$. Its controls satisfy
\begin{equation}
q_{t}^{\zeta}\equiv q^{\zeta}\in[0,1],\qquad\pi_{t}^{\zeta}\equiv\pi^{\zeta}\in\mathbb{R}.
\end{equation}
The reinsurer's controls are deterministic constants, whereas $q^\zeta$ and $\pi^\zeta$ may depend on the insurer type. As in \cite{HuKong2026}, define the admissible set for the representative insurer's controls by
\begin{equation}
\mathcal{A}^{\mathrm{MF}}:=\big\{(q^{\zeta},\pi^{\zeta}):q^{\zeta},\pi^{\zeta}\text{ are }\sigma(\zeta)\text{-measurable},\quad q^{\zeta}\in[0,1]\text{ a.s.},\quad\mathbb{E}[(\pi^{\zeta})^{2}]<\infty\big\}.
\end{equation}

Given $(K,g)$, a leader control $(\boldsymbol p,\pi^L)$, and a representative insurer control $(q^\zeta,\pi^\zeta)\in\mathcal A^{\mathrm{MF}}$, the representative insurer's wealth process satisfies
\begin{equation}
\label{eq:dynamics_insurer_MF}
dX_{t}^{\zeta}=\big(\eta a-(1-q^{\zeta})(p^{\kappa}-a)+\pi^{\zeta}\mu\big)\,dt+q^{\zeta}v^{0}\,dW_{t}^{0}+q^{\zeta}v\,dW_{t}+\pi^{\zeta}\sigma^{0}\,dB_{t}^{0}+\pi^{\zeta}\sigma\,dB_{t},
\end{equation}
with $X_{0}^{\zeta}=x$. The corresponding mean-field wealth process of the reinsurer is
\begin{equation}
\label{eq:dynamics_reinsurer_MF}
dX_{t}^{L,\mathrm{MF}}=\big(\mathbb{E}[(1-q^{\zeta})(p^{\kappa}-a)]+\pi^{L}\mu^{L}-c(K)\big)\,dt+\mathbb{E}[(1-q^{\zeta})v^{0}]\,dW_{t}^{0}+\pi^{L}\sigma^{L,0}\,dB_{t}^{0}+\pi^{L}\sigma^{L}\,dB_{t}^{L},
\end{equation}
with $X_{0}^{L,\mathrm{MF}}=x^{L}$. Equation~\eqref{eq:dynamics_reinsurer_MF} is the continuum counterpart of \eqref{eq:dynamics_reinsurer}: the $1/N$-scaled finite-player aggregates are replaced by expectations with respect to the type distribution, while the idiosyncratic insurance-claim risks diversify away. Since the controls are $\sigma(\zeta)$-measurable and $\zeta$ is independent of the common noises, the aggregate coefficients in \eqref{eq:dynamics_reinsurer_MF} are deterministic expectations over the type distribution.

Since an individual insurer is infinitesimal in the mean field game, it takes the population-average terminal wealth as given. For an $\mathcal F_T^0$-measurable candidate $\overline X_T$ for this population average, the representative insurer maximizes
\begin{equation}
\label{eq:J_insurer_MF}
J^{\mathrm{MF}}\big((q^{\zeta},\pi^{\zeta});\overline{X}_{T},(K,g,\boldsymbol{p},\pi^{L})\big):=\mathbb{E}\Big[-\exp\Big(-\frac{1}{\gamma}\big(X_{T}^{\zeta}-\theta\overline{X}_{T}\big)\Big)\Big]
\end{equation}
over $(q^\zeta,\pi^\zeta)\in\mathcal A^{\mathrm{MF}}$. The reinsurer maximizes
\begin{equation}
\label{eq:J_reinsurer_MF}
J^{L,\mathrm{MF}}\big((K,g,\boldsymbol{p},\pi^{L});q^{\zeta},\pi^{\zeta}\big):=\mathbb{E}\Big[-\exp\Big(-\frac{1}{\gamma^{L}}X_{T}^{L,\mathrm{MF}}\Big)\Big]
\end{equation}
over $K\in\{1,\dots,\bar K\}$, $g\in\mathcal G_K$, $\boldsymbol p\in[0,\infty)^K$, and $\pi^L\in\mathbb R$. As in \cite{HuKong2026}, for a fixed candidate $\overline X_T$, maximization of \eqref{eq:J_insurer_MF} over $\sigma(\zeta)$-measurable controls is equivalent to typewise maximization conditional on $\zeta$ for almost every type.

The reinsurer acts as the Stackelberg leader, choosing $K$, $g\in\mathcal G_K$, the premium-rate control $\boldsymbol p$, and its investment control $\pi^L$. The representative insurer then chooses its retention-investment control, taking the candidate population average $\overline X_T$ as given. In equilibrium, this candidate must coincide with the population average generated by the resulting control. The reinsurer anticipates this follower equilibrium response when choosing its control.

\begin{definition}[Constant Stackelberg mean field equilibrium]
\label{def:CSMFE}
Fix $K\in\{1,\dots,\bar K\}$, $g\in\mathcal G_K$, and a constant leader control $(\boldsymbol p,\pi^L)\in[0,\infty)^K\times\mathbb R$. A pair $(q^\zeta,\pi^\zeta)\in\mathcal A^{\mathrm{MF}}$ is called a \emph{constant follower mean field equilibrium (MFE) response to $(K,g,\boldsymbol p,\pi^L)$} if there exists an $\mathcal F_T^0$-measurable random variable $\overline X_T$ such that, given $\overline X_T$, $(q^\zeta,\pi^\zeta)$ maximizes \eqref{eq:J_insurer_MF} over $\mathcal A^{\mathrm{MF}}$ and
\begin{equation}
\label{eq:MF_consistency_condition}
\overline{X}_{T}=\mathbb{E}[X_{T}^{\zeta}\mid\mathcal{F}_{T}^{0}],
\end{equation}
where $X^\zeta$ solves \eqref{eq:dynamics_insurer_MF} under $(q^\zeta,\pi^\zeta)$.

A profile $(K^{\mathrm{MF},*},g^{\mathrm{MF},*},\boldsymbol p^{\mathrm{MF},*},\pi^{L,\mathrm{MF},*},q^{\zeta,*},\pi^{\zeta,*})$ is called a \emph{constant Stackelberg mean field equilibrium} if $(q^{\zeta,*},\pi^{\zeta,*})$ is a constant follower MFE response to $(K^{\mathrm{MF},*},g^{\mathrm{MF},*},\boldsymbol p^{\mathrm{MF},*},\pi^{L,\mathrm{MF},*})$ and $(K^{\mathrm{MF},*},g^{\mathrm{MF},*},\boldsymbol p^{\mathrm{MF},*},\pi^{L,\mathrm{MF},*})$ maximizes the reinsurer's objective \eqref{eq:J_reinsurer_MF} over $K\in\{1,\dots,\bar K\}$, $g\in\mathcal G_K$, $\boldsymbol p\in[0,\infty)^K$, and $\pi^L\in\mathbb R$, given the induced follower equilibrium response.
\end{definition}

We first characterize the follower mean field equilibrium for fixed $K$, $g$, and $\boldsymbol p$, and then substitute this response into the reinsurer's objective to formulate the resulting classification and pricing problem.

\subsection{Follower Mean Field Equilibrium Response}
\label{subsec:smfg_followers}

We characterize the constant follower mean field equilibrium response for fixed $K\in\{1,\dots,\bar K\}$, $g\in\mathcal G_K$, and $\boldsymbol p\in[0,\infty)^K$. For notational simplicity, we suppress the dependence on $K$ and $g$ throughout this subsection. Since the reinsurer's investment control $\pi^L$ does not enter \eqref{eq:dynamics_insurer_MF} or \eqref{eq:J_insurer_MF}, the follower equilibrium response depends on the leader's remaining control only through $\boldsymbol p$.

For a fixed premium-rate vector, the follower-side derivation follows the common-rate analysis of \cite{HuKong2026}, with the scalar premium rate $p$ replaced by the class-specific premium rate $p^\kappa$ faced by the representative insurer. For a constant control pair $(q^\zeta,\pi^\zeta)\in\mathcal A^{\mathrm{MF}}$, the consistency condition \eqref{eq:MF_consistency_condition} gives
\begin{equation}
\overline{X}_{T}=\mathbb{E}[x]+T\big(\mathbb{E}[\eta a]-\mathbb{E}[(1-q^{\zeta})(p^{\kappa}-a)]+\mathbb{E}[\pi^{\zeta}\mu]\big)+\mathbb{E}[q^{\zeta}v^{0}]\,W_{T}^{0}+\mathbb{E}[\pi^{\zeta}\sigma^{0}]\,B_{T}^{0}.
\end{equation}
Thus, under the consistency condition, the candidate population average has the affine form $C+VW_T^0+\Sigma B_T^0$, with $V=\mathbb E[q^\zeta v^0]$ and $\Sigma=\mathbb E[\pi^\zeta\sigma^0]$. For a given candidate average, the constant term $C$ does not affect the representative insurer's optimal controls, so the population enters its typewise optimization only through the two common-noise exposures $V$ and $\Sigma$. Applying the same CARA--Gaussian reduction as in \cite{HuKong2026} then separates the retention and investment decisions.

\begin{proposition}[Follower MFE for a fixed premium-rate vector]
\label{prop:CMFER}
For every fixed $\boldsymbol p\in[0,\infty)^K$, the follower-side game admits a unique constant follower mean field equilibrium response $(\widehat q^\zeta(\boldsymbol p),\widehat\pi^\zeta)$.

Define the average common-insurance and common-financial exposures associated with the equilibrium response by
\begin{equation}
\label{eq:Vhat_Sigmahat_MF}
\widehat{V}(\boldsymbol{p}):=\mathbb{E}[\widehat{q}^{\zeta}(\boldsymbol{p})v^{0}],\qquad\widehat{\Sigma}:=\mathbb{E}[\widehat{\pi}^{\zeta}\sigma^{0}],
\end{equation}
and define
\begin{equation}
\label{eq:retention_incentive_MF}
I^{\zeta}(\boldsymbol{p},V):=\frac{(p^{\kappa}-a)+\frac{1}{\gamma}\theta v^{0}V}{\frac{1}{\gamma}\big((v^{0})^{2}+v^{2}\big)},\qquad\boldsymbol{p}\in[0,\infty)^{K},\quad V\in\mathbb{R}.
\end{equation}
Then
\begin{equation}
\label{eq:pihat_MF}
\widehat{\pi}^{\zeta}=\frac{\mu+\frac{1}{\gamma}\theta\sigma^{0}\widehat{\Sigma}}{\frac{1}{\gamma}\big((\sigma^{0})^{2}+\sigma^{2}\big)},\qquad\widehat{\Sigma}=\frac{\mathbb{E}\big[\gamma\mu\sigma^{0}/((\sigma^{0})^{2}+\sigma^{2})\big]}{1-\mathbb{E}\big[\theta(\sigma^{0})^{2}/((\sigma^{0})^{2}+\sigma^{2})\big]},
\end{equation}
and
\begin{equation}
\label{eq:qhat_MF}
\widehat{q}^{\zeta}(\boldsymbol{p})=\Pi_{[0,1]}\big(I^{\zeta}(\boldsymbol{p},\widehat{V}(\boldsymbol{p}))\big).
\end{equation}
The average common-insurance exposure $\widehat V(\boldsymbol p)$ is determined as the unique solution of the scalar fixed-point equation
\begin{equation}
\label{eq:fixed_point_V_MF}
V=\mathbb{E}\big[v^{0}\Pi_{[0,1]}\big(I^{\zeta}(\boldsymbol{p},V)\big)\big].
\end{equation}
\end{proposition}

\begin{proof}
See \ref{app:3.1}.
\end{proof}

Although the reinsurer chooses a $K$-dimensional premium-rate vector, the follower interaction remains summarized by the scalar average common-insurance exposure $\widehat V(\boldsymbol p)$. Once \eqref{eq:fixed_point_V_MF} determines $\widehat V(\boldsymbol p)$, the equilibrium retention response follows from \eqref{eq:qhat_MF}, while the investment response is independent of $\boldsymbol p$ and given by \eqref{eq:pihat_MF}. The interpretation of $I^\zeta(\boldsymbol p,\widehat V(\boldsymbol p))$ and its projection is the same as in Section~\ref{subsec:finite_followers}; in particular, when $\theta=0$, the retention response depends on the premium-rate vector only through the insurer's own class rate $p^\kappa$.

We next characterize how equilibrium retentions vary with the premium-rate vector. We write $\boldsymbol p\le\boldsymbol p'$ for the coordinatewise order on $[0,\infty)^K$.

\begin{proposition}[Premium-rate response of MFE retentions]
\label{prop:premium_response_CMFER}
The map $\boldsymbol p\mapsto\widehat V(\boldsymbol p)$ is continuous on $[0,\infty)^K$, and, for almost every type $\zeta$, so is $\boldsymbol p\mapsto\widehat q^\zeta(\boldsymbol p)$. Moreover, if $\boldsymbol p\le\boldsymbol p'$, then $\widehat V(\boldsymbol p)\le\widehat V(\boldsymbol p')$ and $\widehat q^\zeta(\boldsymbol p)\le\widehat q^\zeta(\boldsymbol p')$ for a.e. $\zeta$.

Define the maximal average common-insurance exposure and its classwise contributions by
\begin{equation}
\label{eq:classwise_max_exposure_MF}
\bar{V}:=\mathbb{E}[v^{0}],\qquad\bar{V}^{k}:=\mathbb{E}[v^{0}\mathbf{1}_{\{\kappa=k\}}],\qquad k\in\mathcal{K},
\end{equation}
so that $\bar V=\sum_{k=1}^K\bar V^k$. For each $k\in\mathcal K$ with $\mathbb P(\kappa=k)>0$, define the classwise lower and upper premium-rate bounds by
\begin{equation}
\label{eq:pminmax_MF}
\begin{aligned}
&p^{k,\mathrm{MF},\min}:=\max\Big\{0,\,\underset{\kappa=k}{\mathrm{ess\,inf}}\Big[a-\frac{1}{\gamma}\theta v^{0}\big(\bar{V}-\bar{V}^{k}\big)\Big]\Big\},
\\
&p^{k,\mathrm{MF},\max}:=\underset{\kappa=k}{\mathrm{ess\,sup}}\Big[a+\frac{1}{\gamma}\big((v^{0})^{2}+v^{2}\big)-\frac{1}{\gamma}\theta v^{0}\bar{V}^{k}\Big],
\end{aligned}
\end{equation}
where the essential infimum and supremum are taken with respect to the conditional type distribution given $\kappa=k$. Then $p^{k,\mathrm{MF},\min}<p^{k,\mathrm{MF},\max}$ for every $k\in\mathcal K$ with $\mathbb P(\kappa=k)>0$. Moreover, for every such $k$ and every $\boldsymbol p\in[0,\infty)^K$, regardless of the premium rates assigned to the other classes,
\begin{equation}
\label{eq:classwise_full_retention_bound_MF}
\widehat{q}^{\zeta}(\boldsymbol{p})=1\quad\text{for a.e. }\zeta\text{ with }\kappa=k\quad\text{whenever}\quad p^{k}\ge p^{k,\mathrm{MF},\max},
\end{equation}
and, if in addition $p^{k,\mathrm{MF},\min}>0$,
\begin{equation}
\label{eq:classwise_full_cession_bound_MF}
\widehat{q}^{\zeta}(\boldsymbol{p})=0\quad\text{for a.e. }\zeta\text{ with }\kappa=k\quad\text{whenever}\quad0\le p^{k}\le p^{k,\mathrm{MF},\min}.
\end{equation}
\end{proposition}

\begin{proof}
See \ref{app:3.2}.
\end{proof}

The monotonicity in Proposition~\ref{prop:premium_response_CMFER} yields the same cross-class spillover as in Section~\ref{subsec:finite_followers}. An increase in one class's premium rate weakly raises $\widehat V(\boldsymbol p)$ and hence the retention incentives of every type with positive relative performance concern, regardless of class. Thus, although each type is charged only its own class rate, the reinsurer's class-specific rate choices remain coupled through $\widehat V(\boldsymbol p)$.

The quantities in \eqref{eq:classwise_max_exposure_MF} are the mean-field counterparts of $\bar V^N$ and $\bar V^{N,k}$ in \eqref{eq:classwise_max_exposure}. In particular, for a class with positive population share, $\bar{V}^{k}=\mathbb{P}(\kappa=k)\mathbb{E}[v^{0}\mid\kappa=k]$ is the maximal contribution of class $k$ to the population-average common-insurance exposure, rather than the conditional average within that class. Likewise, $\bar{V}-\bar{V}^{k}=\mathbb{E}[v^{0}\mathbf{1}_{\{\kappa\ne k\}}]$ is the maximal contribution of the remaining classes.

The bounds in \eqref{eq:pminmax_MF} have the same classwise interpretation as their finite-player counterparts: the lower bound uses the maximal exposure that can be generated outside class $k$, whereas the upper bound uses the maximal exposure generated by class $k$ itself. The bound $p^{k,\mathrm{MF},\min}$ can equal zero, in which case \eqref{eq:classwise_full_cession_bound_MF} is vacuous.

The bounds in \eqref{eq:pminmax_MF} are sufficient but not necessary, and they constrain a class as a whole rather than its individual types. In the common-rate model of \cite{HuKong2026}, each type has its own pair of thresholds that gives a necessary and sufficient condition for its retention status. Under class-specific pricing, the switching conditions for a type with positive relative performance concern may depend not only on its own class rate $p^\kappa$, but also on rates assigned to other classes through $\widehat V(\boldsymbol p)$.

\subsection{Leader's Optimization Problem and Constant Stackelberg Mean Field Equilibrium}
\label{subsec:smfg_leader}

We now solve the leader's problem after substituting the follower mean field equilibrium response characterized in Proposition~\ref{prop:CMFER}. For each $K\in\{1,\dots,\bar K\}$, the reinsurer chooses $g\in\mathcal G_K$, and, for fixed $(K,g)$, chooses $\boldsymbol p\in[0,\infty)^K$. As in the common-rate model of \cite{HuKong2026}, applying the CARA--Gaussian reduction to the reinsurer's objective separates the investment decision from the choices of $K$, $g$, and $\boldsymbol p$. Discarding the terms that do not depend on the leader's choices and dividing by $T>0$, the reinsurer's problem is equivalent to maximizing
\begin{equation}
\label{eq:leader_reduced_objective_MF}
\mu^{L}\pi^{L}-\frac{1}{2\gamma^{L}}\big[(\sigma^{L,0})^{2}+(\sigma^{L})^{2}\big](\pi^{L})^{2}+\mathcal{J}_{K,g}^{L,\mathrm{MF}}(\boldsymbol{p})-c(K),
\end{equation}
where the reduced premium objective is defined by
\begin{equation}
\label{eq:leader_premium_objective_MF}
\mathcal{J}_{K,g}^{L,\mathrm{MF}}(\boldsymbol{p}):=\mathbb{E}\big[\big(1-\widehat{q}^{\zeta}(\boldsymbol{p})\big)(p^{\kappa}-a)\big]-\frac{1}{2\gamma^{L}}\Big(\mathbb{E}\big[\big(1-\widehat{q}^{\zeta}(\boldsymbol{p})\big)v^{0}\big]\Big)^{2},
\end{equation}
with $\kappa=g(\zeta)$ and the dependence of the follower equilibrium response on the fixed pair $(K,g)$ suppressed as in Section~\ref{subsec:smfg_followers}. Unlike its finite-player counterpart \eqref{eq:leader_premium_objective}, \eqref{eq:leader_premium_objective_MF} contains no idiosyncratic insurance-risk term, since that risk diversifies away in the continuum population.

For notational convenience, if $\mathbb P(\kappa=k)=0$, set $p^{k,\mathrm{MF},\min}=p^{k,\mathrm{MF},\max}=0$. For fixed $K$ and $g$, define
\begin{equation}
\mathcal{B}_{K,g}^{\mathrm{MF}}:=\prod_{k=1}^{K}[p^{k,\mathrm{MF},\min},\,p^{k,\mathrm{MF},\max}]\subset[0,\infty)^K.
\end{equation}
The classwise premium-rate bounds in Proposition~\ref{prop:premium_response_CMFER} will be used below to restrict the fixed-$(K,g)$ premium problem to this compact set.

Unlike the finite-player problem, the outer optimization over classification rules is not automatically finite. Since mean-field quantities are unchanged when two classification rules agree almost surely, define
\begin{equation}
d_{K}(g,h):=\mathbb{P}\big(g(\zeta)\neq h(\zeta)\big),\qquad g,h\in\mathcal{G}_{K}.
\end{equation}
Then $d_K$ is a pseudometric on $\mathcal G_K$. Compactness of $\mathcal G_K$ under the pseudometric $d_K$ will be the additional condition used below for existence of an optimal classification rule.

\begin{proposition}[Constant Stackelberg mean field equilibria]
\label{prop:CSMFE_existence}
The leader's optimal investment control is unique and is given by
\begin{equation}
\label{eq:pistar_mf}
\pi^{L,\mathrm{MF},*}=\frac{\gamma^{L}\mu^{L}}{(\sigma^{L,0})^{2}+(\sigma^{L})^{2}}.
\end{equation}
For every fixed $K\in\{1,\dots,\bar K\}$ and $g\in\mathcal G_K$, the reduced premium objective $\mathcal J_{K,g}^{L,\mathrm{MF}}$ attains its maximum on $\mathcal B_{K,g}^{\mathrm{MF}}$.

If, in addition, for every $K\in\{1,\dots,\bar K\}$, $\mathcal G_K$ is compact under the pseudometric $d_K$, then there exists at least one pair $(K^{\mathrm{MF},*},g^{\mathrm{MF},*})$ satisfying
\begin{equation}
\label{eq:classification_argmax_MF}
(K^{\mathrm{MF},*},g^{\mathrm{MF},*})\in
\underset{\substack{K\in\{1,\dots,\bar K\}\\g\in\mathcal G_K}}{\arg\max}\,
\Big\{
\max_{\boldsymbol p\in\mathcal B_{K,g}^{\mathrm{MF}}}
\mathcal J_{K,g}^{L,\mathrm{MF}}(\boldsymbol p)-c(K)
\Big\}.
\end{equation}
For any such $(K^{\mathrm{MF},*},g^{\mathrm{MF},*})$, there exists at least one optimal premium-rate vector $\boldsymbol p^{\mathrm{MF},*}$ satisfying
\begin{equation}
\label{eq:pstar_argmax_MF}
\boldsymbol p^{\mathrm{MF},*}\in
\underset{\boldsymbol p\in\mathcal B_{K^{\mathrm{MF},*},g^{\mathrm{MF},*}}^{\mathrm{MF}}}{\arg\max}\,
\mathcal J_{K^{\mathrm{MF},*},g^{\mathrm{MF},*}}^{L,\mathrm{MF}}(\boldsymbol p).
\end{equation}
For any such $\boldsymbol p^{\mathrm{MF},*}$, define
\begin{equation}
q^{\zeta,*}:=\widehat q^\zeta(\boldsymbol p^{\mathrm{MF},*}),\qquad
\pi^{\zeta,*}:=\widehat\pi^\zeta,
\end{equation}
where the follower equilibrium response is evaluated under $(K^{\mathrm{MF},*},g^{\mathrm{MF},*})$. Then $(K^{\mathrm{MF},*},g^{\mathrm{MF},*}$, $\boldsymbol p^{\mathrm{MF},*},\pi^{L,\mathrm{MF},*},q^{\zeta,*},\pi^{\zeta,*})$ is a constant Stackelberg mean field equilibrium. The optimal choices of $K$, $g$, and $\boldsymbol p$ need not be unique, and therefore the constant Stackelberg mean field equilibrium need not be unique.
\end{proposition}

\begin{proof}
See \ref{app:3.3}.
\end{proof}

The classwise full-cession and full-retention properties in Proposition~\ref{prop:premium_response_CMFER} yield the mean-field counterpart of the finite-player domain reduction \eqref{eq:leader_domain_reduction}:
\begin{equation}
\label{eq:leader_domain_reduction_MF}
\max_{\boldsymbol p\in[0,\infty)^K}\mathcal J_{K,g}^{L,\mathrm{MF}}(\boldsymbol p)
=
\max_{\boldsymbol p\in\mathcal B_{K,g}^{\mathrm{MF}}}\mathcal J_{K,g}^{L,\mathrm{MF}}(\boldsymbol p).
\end{equation}
The same coordinatewise argument as in Section~\ref{subsec:finite_leader} applies, with empty classes replaced by zero-population-share classes and the corresponding classwise statements interpreted almost surely. Thus, $\mathcal B_{K,g}^{\mathrm{MF}}$ contains an optimal premium-rate vector. Moreover, the maximizers on $[0,\infty)^K$ are obtained from the maximizers on $\mathcal B_{K,g}^{\mathrm{MF}}$ by independently raising any premium coordinates that equal their upper classwise bounds; premium coordinates corresponding to zero-population-share classes are payoff-irrelevant.

The compactness of $\mathcal G_K$ under the pseudometric $d_K$ is needed only for attainment of the outer optimization over classification rules. The required continuity of the follower equilibrium response and the reduced premium objective with respect to the classification rule under the pseudometric $d_K$ is established in \ref{app:3.3}. No such compactness condition is needed in the finite-player problem, where for fixed $N$ and $K$ the admissible classification rules induce only finitely many label vectors on the insurer population.

\begin{remark}
\label{rem:classification_compactness}
The compactness condition on $\mathcal G_K$ is satisfied by many standard classification families. In particular, suppose that $\mathcal G_K=\{g_\vartheta:\vartheta\in\Theta_K\}$, where $\Theta_K$ is a compact parameter space and the map $\vartheta\mapsto g_\vartheta$ from $\Theta_K$ into $(\mathcal G_K,d_K)$ is continuous. Then $\mathcal G_K$ is compact under $d_K$ as the continuous image of a compact space. This covers, for example, finite collections of admissible classification rules. It also covers classifications obtained by partitioning a risk score into $K$ bands using cutoffs ranging over compact sets, as well as bounded-depth decision trees with split thresholds ranging over compact sets (see, e.g., \cite{WernerModlin2016}), whenever the relevant score or splitting variables have zero probability of lying on the corresponding classification boundaries.
\end{remark}

The coarsening argument in Section~\ref{subsec:finite_leader} also carries over directly to the mean-field problem, with an unused finite-player class replaced by a class of zero population share. Hence, if $(\mathcal G_K)_{K=1}^{\bar K}$ is closed under coarsening and $c(K)$ is strictly increasing, every class under an optimal mean-field classification has positive population share and distinct optimal classes are assigned distinct premium rates. Thus, $K^{\mathrm{MF},*}$ equals the number of distinct pricing classes actually used by the reinsurer, and, after relabeling, an optimal choice may be represented with strictly increasing premium rates.

The regional enumeration procedure of Section~\ref{subsec:finite_algorithm} relies on the finite collection of switching hyperplanes generated by the $N$ insurers. For a general continuum type distribution, the corresponding family indexed by insurer types is generally infinite, so this finite-arrangement construction has no direct counterpart. For fixed $K$ and $g$, the mean-field premium problem instead remains a $K$-dimensional optimization problem in which, for each $\boldsymbol p$, the scalar fixed-point equation \eqref{eq:fixed_point_V_MF} determines $\widehat V(\boldsymbol p)$ and hence \eqref{eq:leader_premium_objective_MF}. If the type distribution has finite support, only finitely many switching hyperplanes arise, and the retention-region construction of Section~\ref{subsec:finite_algorithm} has a weighted mean-field analogue in which expectations are finite sums over the support points with their corresponding probabilities.

\begin{remark}
When $K=1$, the classification rule is constant, the premium-rate vector reduces to a single rate, and $c(1)=0$. In both the finite-player and mean field games, the follower equilibrium responses, premium-rate bounds, and reduced premium objectives reduce to those of the common-rate model in \cite{HuKong2026}. In the finite-player case, premium optimization reduces to the one-dimensional threshold-based procedure of that paper, whereas for $K>1$ the retention regions are generally multidimensional polytopes.
\end{remark}

\section{Convergence from the Finite-Player Game to the Mean Field Game}
\label{sec:convergence}

\subsection{Primitive-Type Setup and Convergence Assumptions}
\label{subsec:convergence_setup}

In this section, we establish the Stackelberg mean field game in Section~\ref{sec:smfg} as the large-population limit of the finite-player Stackelberg--Nash game in Section~\ref{sec:finite_game}, extending the convergence analysis of \cite{HuKong2026}. Since $\bar K$ is fixed, convergence may be established separately for each $K$. The additional difficulty relative to \cite{HuKong2026} is that the classification rule is itself optimized over, so the finite-to-mean-field convergence must be uniform over $g\in\mathcal G_K$.

To compare the finite-player and mean-field models on the common primitive type space, we make the $N$-dependence of the finite-player types in \eqref{eq:type_finite} explicit. For insurer $i=1,\dots,N$, define
\begin{equation}
\zeta^{i,N}:=\big(x^{i,N},\eta^{i,N},a^{i,N},\gamma^{i,N},\theta^{i,N},v^{i,N,0},v^{i,N},\mu^{i,N},\sigma^{i,N,0},\sigma^{i,N}\big)\in\mathcal{Z},
\end{equation}
and let
\begin{equation}
\mathfrak{m}^{N}:=\frac{1}{N}\sum_{i=1}^{N}\delta_{\zeta^{i,N}},\qquad\mathfrak{m}:=\mathcal{L}(\zeta),
\end{equation}
where $\zeta$ is the mean-field type defined in \eqref{eq:type_MF}. Given $K\in\{1,\dots,\bar K\}$ and $g\in\mathcal G_K$, the endogenous class labels are $k^{i,N}:=g(\zeta^{i,N})$ in the finite-player model and $\kappa:=g(\zeta)$ in the mean-field model.

For a generic type $z\in\mathcal Z$, write
\begin{equation}
z=(x_{z},\eta_{z},a_{z},\gamma_{z},\theta_{z},v_{z}^{0},v_{z},\mu_{z},\sigma_{z}^{0},\sigma_{z}).
\end{equation}
For fixed $K$, let $\mathcal Y_K:=\mathcal Z\times\mathcal K$, where $\mathcal K=\{1,\dots,K\}$, and equip $\mathcal Y_K$ with the product metric $\|z-z'\|+\mathbf 1_{\{k\neq k'\}}$ for $(z,k),(z',k')\in\mathcal Y_K$, where $\|\cdot\|$ is the Euclidean norm inherited from $\mathbb R^{10}$. For $g\in\mathcal G_K$, define the induced finite-player empirical distribution and mean-field distribution on $\mathcal Y_K$ by
\begin{equation}
\label{eq:induced_classification_measures}
\nu_{g}^{N}:=\frac{1}{N}\sum_{i=1}^{N}\delta_{(\zeta^{i,N},g(\zeta^{i,N}))},\qquad\nu_{g}:=\mathcal{L}\big(\zeta,g(\zeta)\big).
\end{equation}

For probability measures $\mu$ and $\nu$ on $\mathcal Y_K$, let
\begin{equation}
d_{\mathrm{BL}}(\mu,\nu):=\sup_{\substack{\|f\|_{\infty}\le1\\
\mathrm{Lip}(f)\le1
}
}\Big|\int_{\mathcal{Y}_{K}}f\,d\mu-\int_{\mathcal{Y}_{K}}f\,d\nu\Big|,
\end{equation}
where the Lipschitz constant is taken with respect to the product metric above. This is the bounded-Lipschitz metric on $\mathcal P(\mathcal Y_K)$, and it metrizes weak convergence on the compact metric space $\mathcal Y_K$. Recall also that $d_K(g,h):=\mathbb P(g(\zeta)\neq h(\zeta))$ is the pseudometric on $\mathcal G_K$ introduced in Section~\ref{subsec:smfg_leader}.

\begin{assumption}
\label{assump:convergence}
Throughout this section, we impose the following conditions.
\begin{enumerate}

\item $N\ge\max\{2,\bar K\}$ and $\mathcal Z$ is compact.

\item For every $K\in\{1,\dots,\bar K\}$, $\mathcal G_K$ is compact under the pseudometric $d_K$.

\item For every $K\in\{1,\dots,\bar K\}$,
\begin{equation}
\label{eq:uniform_classification_convergence}
\sup_{g\in\mathcal G_K}d_{\mathrm{BL}}\big(\nu_g^N,\nu_g\big)\longrightarrow0\qquad\text{as }N\to\infty.
\end{equation}
\end{enumerate}
\end{assumption}

Condition~\eqref{eq:uniform_classification_convergence} requires the finite-player joint type-class distribution to converge to its mean-field counterpart uniformly over the admissible classification rules. Since the first marginals of $\nu_g^N$ and $\nu_g$ are $\mathfrak m^N$ and $\mathfrak m$, respectively, it in particular implies $\mathfrak m^N\Rightarrow\mathfrak m$. The compactness condition is the one used in Proposition~\ref{prop:CSMFE_existence} to ensure attainment of the outer mean-field optimization over classification rules.

\begin{remark}
\label{rem:uniform_classification_convergence}
Condition~\eqref{eq:uniform_classification_convergence} follows from $\mathfrak m^N\Rightarrow\mathfrak m$ for several standard classification families. If $\mathcal G_K$ is finite and, for every $g\in\mathcal G_K$ and $k\in\mathcal K$, the boundary of $\{z:g(z)=k\}$ has zero $\mathfrak m$-measure, then $\nu_g^N\Rightarrow\nu_g$ for each $g$, and finiteness makes the convergence uniform over $\mathcal G_K$.

The condition also holds for classifications obtained by partitioning a continuous insurer risk score $s:\mathcal Z\to\mathbb R$ into $K$ bands using cutoffs ranging over a compact set, provided that the distribution of $s(\zeta)$ is atomless. Similarly, it holds for bounded-depth decision trees constructed from finitely many continuous splitting variables, with split thresholds ranging over compact sets, provided that the corresponding splitting variables have atomless distributions (cf. Remark~\ref{rem:classification_compactness}). In these cases, no sampling assumption on the finite-player types is required beyond $\mathfrak m^N\Rightarrow\mathfrak m$ (see \ref{app:uniform_classification_convergence} for a proof).
\end{remark}

We next place the finite-player and mean-field premium problems on common compact domains. Define
\begin{equation}
\bar{p}:=\max_{z\in\mathcal{Z}}\big\{ a_{z}+\tfrac{1}{\gamma_{z}}\big((v_{z}^{0})^{2}+(v_{z})^{2}\big)\big\}<\infty,\qquad\overline{\mathcal{B}}_{K}:=[0,\bar{p}]^{K},\quad K\in\{1,\dots,\bar{K}\}.
\end{equation}
The classwise premium-rate bounds in Propositions~\ref{prop:premium_response} and~\ref{prop:premium_response_CMFER} imply $\mathcal B_{K,g}^N\subseteq\overline{\mathcal B}_K$ and $\mathcal B_{K,g}^{\mathrm{MF}}\subseteq\overline{\mathcal B}_K$. Hence, by \eqref{eq:leader_domain_reduction} and \eqref{eq:leader_domain_reduction_MF}, the finite-player and mean-field premium problems for fixed $(K,g)$ may both be studied on $\overline{\mathcal B}_K$ without changing their optimal values.

We now rewrite the follower equilibrium responses of Sections~\ref{subsec:finite_followers} and~\ref{subsec:smfg_followers} on the common type-class space. Let $\bar v^0:=\max_{z\in\mathcal Z}v_z^0$. For $(z,k)\in\mathcal Y_K$, $\boldsymbol p\in\overline{\mathcal B}_K$, and $V\in[0,\bar v^0]$, define
\begin{equation}
\label{eq:type_retention_incentive}
I^{N}(z,k;\boldsymbol{p},V):=\frac{(p^{k}-a_{z})+\frac{1}{\gamma_{z}}\theta_{z}v_{z}^{0}V}{\frac{1}{\gamma_{z}}\big((v_{z}^{0})^{2}+(v_{z})^{2}(1-\theta_{z}/N)\big)},\qquad I(z,k;\boldsymbol{p},V):=\frac{(p^{k}-a_{z})+\frac{1}{\gamma_{z}}\theta_{z}v_{z}^{0}V}{\frac{1}{\gamma_{z}}\big((v_{z}^{0})^{2}+(v_{z})^{2}\big)}.
\end{equation}
These are the type-class versions of \eqref{eq:retention_incentive} and \eqref{eq:retention_incentive_MF}, respectively; in particular, $I^N(\zeta^{i,N},g(\zeta^{i,N});\boldsymbol p,V)=I^i(\boldsymbol p,V)$ and $I(\zeta,g(\zeta);\boldsymbol p,V)=I^\zeta(\boldsymbol p,V)$.

To make the dependence on the classification rule explicit, write $\widehat V_g^N(\boldsymbol p)$ and $\widehat V_g(\boldsymbol p)$ for the quantities $\widehat V^N(\boldsymbol p)$ in \eqref{eq:Vhat_Sigmahat_def} and $\widehat V(\boldsymbol p)$ in \eqref{eq:Vhat_Sigmahat_MF}, respectively, when the classification rule is $g$. To express the fixed-point equations \eqref{eq:fixed_point_V} and \eqref{eq:fixed_point_V_MF} on the common type-class space, define
\begin{equation}
\label{eq:type_fixed_point_maps}
F_{g}^{N}(\boldsymbol{p},V):=\int_{\mathcal{Y}_{K}}v_{z}^{0}\Pi_{[0,1]}\big(I^{N}(z,k;\boldsymbol{p},V)\big)\,\nu_{g}^{N}(dz,dk),\quad F_{g}(\boldsymbol{p},V):=\int_{\mathcal{Y}_{K}}v_{z}^{0}\Pi_{[0,1]}\big(I(z,k;\boldsymbol{p},V)\big)\,\nu_{g}(dz,dk).
\end{equation}
Then $\widehat V_g^N(\boldsymbol p)$ and $\widehat V_g(\boldsymbol p)$ are the unique fixed points of $F_g^N(\boldsymbol p,\cdot)$ and $F_g(\boldsymbol p,\cdot)$, respectively. Using these fixed points, define the type-class retention responses by
\begin{equation}
\label{eq:qhat_type_form}
\widehat{q}_{g}^{N}(z,k;\boldsymbol{p}):=\Pi_{[0,1]}\big(I^{N}(z,k;\boldsymbol{p},\widehat{V}_{g}^{N}(\boldsymbol{p}))\big),\qquad\widehat{q}_{g}(z,k;\boldsymbol{p}):=\Pi_{[0,1]}\big(I(z,k;\boldsymbol{p},\widehat{V}_{g}(\boldsymbol{p}))\big).
\end{equation}
By \eqref{eq:qhat_projection} and \eqref{eq:qhat_MF}, $\widehat q_g^N(\zeta^{i,N},g(\zeta^{i,N});\boldsymbol p)=\widehat q^i(\boldsymbol p)$ and $\widehat q_g(\zeta,g(\zeta);\boldsymbol p)=\widehat q^\zeta(\boldsymbol p)$.

The investment responses \eqref{eq:pihat} and \eqref{eq:pihat_MF} are independent of $K$, $g$, and $\boldsymbol p$ and are represented on the primitive type space by
\begin{equation}
\label{eq:pihat_type_form}
\widehat{\pi}^{N}(z):=\frac{\mu_{z}+\frac{1}{\gamma_{z}}\theta_{z}\sigma_{z}^{0}\widehat{\Sigma}^{N}}{\frac{1}{\gamma_{z}}\big((\sigma_{z}^{0})^{2}+\sigma_{z}^{2}(1-\theta_{z}/N)\big)},\qquad\widehat{\pi}(z):=\frac{\mu_{z}+\frac{1}{\gamma_{z}}\theta_{z}\sigma_{z}^{0}\widehat{\Sigma}}{\frac{1}{\gamma_{z}}\big((\sigma_{z}^{0})^{2}+\sigma_{z}^{2}\big)},
\end{equation}
where the average common-financial exposures $\widehat\Sigma^N$ and $\widehat\Sigma$ appearing in these formulas can be written as
\begin{equation}
\label{eq:Sigmahat_type_form}
\widehat{\Sigma}^{N}=\frac{\int_{\mathcal{Z}}\frac{\gamma_{z}\sigma_{z}^{0}\mu_{z}}{(\sigma_{z}^{0})^{2}+\sigma_{z}^{2}(1-\theta_{z}/N)}\,\mathfrak{m}^{N}(dz)}{1-\int_{\mathcal{Z}}\frac{\theta_{z}(\sigma_{z}^{0})^{2}}{(\sigma_{z}^{0})^{2}+\sigma_{z}^{2}(1-\theta_{z}/N)}\,\mathfrak{m}^{N}(dz)},\qquad\widehat{\Sigma}=\frac{\int_{\mathcal{Z}}\frac{\gamma_{z}\sigma_{z}^{0}\mu_{z}}{(\sigma_{z}^{0})^{2}+\sigma_{z}^{2}}\,\mathfrak{m}(dz)}{1-\int_{\mathcal{Z}}\frac{\theta_{z}(\sigma_{z}^{0})^{2}}{(\sigma_{z}^{0})^{2}+\sigma_{z}^{2}}\,\mathfrak{m}(dz)}.
\end{equation}
Thus, $\widehat\pi^N(\zeta^{i,N})=\widehat\pi^i$ and $\widehat\pi(\zeta)=\widehat\pi^\zeta$.

\subsection{Convergence of the Follower Equilibrium Response}
\label{subsec:convergence_follower}

We first establish uniform convergence of the equilibrium retention response. The uniformity is required not only over the premium-rate vector but also over the admissible classification rules.

\begin{proposition}
\label{prop:qhat_uniform_convergence}
For every $K\in\{1,\dots,\bar K\}$,
\begin{equation}
\label{eq:retention_uniform_convergence}
\sup_{\substack{g\in\mathcal{G}_{K}\\
\boldsymbol{p}\in\overline{\mathcal{B}}_{K}
}
}\big|\widehat{V}_{g}^{N}(\boldsymbol{p})-\widehat{V}_{g}(\boldsymbol{p})\big|\longrightarrow0,\qquad\sup_{\substack{g\in\mathcal G_K\\
(z,k)\in\mathcal Y_K,\ \boldsymbol p\in\overline{\mathcal B}_K}}
\big|\widehat q_g^N(z,k;\boldsymbol p)-\widehat q_g(z,k;\boldsymbol p)\big|
\longrightarrow0.
\end{equation}
\end{proposition}

\begin{proof}
See \ref{app:4.1}.
\end{proof}

Since $\bar K$ is finite, the convergences in \eqref{eq:retention_uniform_convergence} also hold uniformly over $K\in\{1,\dots,\bar K\}$.

The investment responses are independent of $K$, $g$, and $\boldsymbol p$, so their convergence is unaffected by the endogenous classification.

\begin{proposition}
\label{prop:pihat_uniform_convergence}
We have
\begin{equation}
\widehat{\Sigma}^{N}\longrightarrow\widehat{\Sigma},\qquad\sup_{z\in\mathcal{Z}}\big|\widehat{\pi}^{N}(z)-\widehat{\pi}(z)\big|\longrightarrow0.
\end{equation}
\end{proposition}

\begin{proof}
See \ref{app:4.2}.
\end{proof}

We next consider sequences of classification rules and premium-rate vectors that vary with $N$.

\begin{proposition}[Convergence of follower type-class-control distributions]
\label{prop:profile_distribution_convergence}
Fix $K\in\{1,\dots,\bar K\}$. Let $g_N,g\in\mathcal G_K$ satisfy $d_K(g_N,g)\to0$, and let $\boldsymbol p^N,\boldsymbol p\in\overline{\mathcal B}_K$ satisfy $\boldsymbol p^N\to\boldsymbol p$. Then
\begin{equation}
\label{eq:profile_distribution_convergence}
\frac{1}{N}\sum_{i=1}^{N}\delta_{\big(\zeta^{i,N},g_{N}(\zeta^{i,N}),\widehat{q}_{g_{N}}^{N}(\zeta^{i,N},g_{N}(\zeta^{i,N});\boldsymbol{p}^{N}),\widehat{\pi}^{N}(\zeta^{i,N})\big)}\Rightarrow\mathcal{L}\big(\zeta,g(\zeta),\widehat{q}_{g}(\zeta,g(\zeta);\boldsymbol{p}),\widehat{\pi}(\zeta)\big).
\end{equation}
\end{proposition}

\begin{proof}
See \ref{app:4.3}.
\end{proof}

\subsection{Convergence of the Leader Problems}
\label{subsec:convergence_leader}

By \eqref{eq:pistar_finite} and \eqref{eq:pistar_mf}, the leader's optimal investment control is identical in the finite-player and mean-field problems. We therefore focus on the reinsurer's choices $(K,g,\boldsymbol p)$, which we refer to as a \emph{pricing policy}, and their associated objective values.

Fix $K\in\{1,\dots,\bar K\}$ and $g\in\mathcal G_K$. Using \eqref{eq:induced_classification_measures}, the finite-player reduced premium objective in \eqref{eq:leader_premium_objective} can be written as
\begin{align}
\label{eq:leader_premium_objective_typeform}
\mathcal{J}_{K,g}^{L,N}(\boldsymbol{p})&=\int_{\mathcal{Y}_{K}}\big(1-\widehat{q}_{g}^{N}(z,k;\boldsymbol{p})\big)(p^{k}-a_{z})\,\nu_{g}^{N}(dz,dk)
\\
&-\frac{1}{2\gamma^{L}}\Big[\Big(\int_{\mathcal{Y}_{K}}\big(1-\widehat{q}_{g}^{N}(z,k;\boldsymbol{p})\big)v_{z}^{0}\,\nu_{g}^{N}(dz,dk)\Big)^{2}+\frac{1}{N}\int_{\mathcal{Y}_{K}}\big(1-\widehat{q}_{g}^{N}(z,k;\boldsymbol{p})\big)^{2}(v_{z})^{2}\,\nu_{g}^{N}(dz,dk)\Big],
\end{align}
while the mean-field reduced premium objective in \eqref{eq:leader_premium_objective_MF} becomes
\begin{equation}
\label{eq:leader_premium_objective_MF_typeform}
\mathcal{J}_{K,g}^{L,\mathrm{MF}}(\boldsymbol{p})=\int_{\mathcal{Y}_{K}}\big(1-\widehat{q}_{g}(z,k;\boldsymbol{p})\big)(p^{k}-a_{z})\,\nu_{g}(dz,dk)-\frac{1}{2\gamma^{L}}\Big(\int_{\mathcal{Y}_{K}}\big(1-\widehat{q}_{g}(z,k;\boldsymbol{p})\big)v_{z}^{0}\,\nu_{g}(dz,dk)\Big)^{2}.
\end{equation}
The mean-field objective is invariant under $d_K$-equivalence of classification rules.

\begin{proposition}
\label{prop:J_uniform_convergence}
For every $K\in\{1,\dots,\bar K\}$,
\begin{equation}
\label{eq:J_uniform_convergence}
\sup_{\substack{g\in\mathcal{G}_{K}\\
\boldsymbol{p}\in\overline{\mathcal{B}}_{K}
}
}\big|\mathcal{J}_{K,g}^{L,N}(\boldsymbol{p})-\mathcal{J}_{K,g}^{L,\mathrm{MF}}(\boldsymbol{p})\big|\longrightarrow0.
\end{equation}
\end{proposition}

\begin{proof}
See \ref{app:4.4}.
\end{proof}

Proposition~\ref{prop:J_uniform_convergence} combines the uniform convergence of the follower retention responses in Proposition~\ref{prop:qhat_uniform_convergence}, the uniform convergence of the induced type-class distributions in \eqref{eq:uniform_classification_convergence}, and the vanishing of the final idiosyncratic insurance-risk term in \eqref{eq:leader_premium_objective_typeform}, which is uniformly of order $1/N$.

Including the class-capacity cost, define the finite-player and mean-field pricing-policy objectives by
\begin{equation}
\Phi^{N}(K,g,\boldsymbol{p}):=\mathcal{J}_{K,g}^{L,N}(\boldsymbol{p})-c(K),\qquad
\Phi^{\mathrm{MF}}(K,g,\boldsymbol{p}):=\mathcal{J}_{K,g}^{L,\mathrm{MF}}(\boldsymbol{p})-c(K).
\end{equation}
Since $\bar K$ is finite and the same class-capacity cost appears in both problems, Proposition~\ref{prop:J_uniform_convergence} yields
\begin{equation}
\label{eq:classification_premium_uniform_convergence}
\max_{1\le K\le\bar{K}}\sup_{\substack{g\in\mathcal{G}_{K}\\
\boldsymbol{p}\in\overline{\mathcal{B}}_{K}
}
}\big|\Phi^{N}(K,g,\boldsymbol{p})-\Phi^{\mathrm{MF}}(K,g,\boldsymbol{p})\big|\longrightarrow0.
\end{equation}
Consequently, the corresponding optimal values satisfy
\begin{equation}
\max_{\substack{1\le K\le\bar{K},g\in\mathcal{G}_{K}\\
\boldsymbol{p}\in\overline{\mathcal{B}}_{K}
}
}\Phi^{N}(K,g,\boldsymbol{p})\longrightarrow\max_{\substack{1\le K\le\bar{K},g\in\mathcal{G}_{K}\\
\boldsymbol{p}\in\overline{\mathcal{B}}_{K}
}
}\Phi^{\mathrm{MF}}(K,g,\boldsymbol{p}).
\end{equation}

\subsection{Convergence of Optimal Pricing Policies and Stackelberg Equilibria}
\label{subsec:convergence_equilibria}

We now pass from convergence of the leader objectives to convergence of their optimizers. 

\begin{proposition}[Subsequential convergence of optimal pricing policies]
\label{prop:optimal_choice_convergence}
Let $(K^{N,*},g^{N,*},\boldsymbol p^{N,*})_{N\ge1}$ be any sequence such that, for each $N$,
\begin{equation}
\label{eq:finite_optimal_choice}
(K^{N,*},g^{N,*},\boldsymbol{p}^{N,*})\in\underset{\substack{1\le K\le\bar{K},\ g\in\mathcal{G}_{K}\\
\boldsymbol{p}\in\overline{\mathcal{B}}_{K}
}
}{\arg\max}\,\Phi^{N}(K,g,\boldsymbol{p}).
\end{equation}
Then every subsequence $(N_k)_{k\ge1}$ admits a further subsequence $(N_{k_j})_{j\ge1}$ for which there exist $K^\infty\in\{1,\dots,\bar K\}$, $g^\infty\in\mathcal G_{K^\infty}$, and $\boldsymbol p^\infty\in\overline{\mathcal B}_{K^\infty}$ such that
\begin{equation}
\label{eq:optimal_choice_subsequence_convergence}
K^{N_{k_j},*}=K^{\infty},\qquad d_{K^{\infty}}(g^{N_{k_j},*},g^{\infty})\longrightarrow0,\qquad\boldsymbol{p}^{N_{k_j},*}\longrightarrow\boldsymbol{p}^{\infty}.
\end{equation}
Moreover,
\begin{equation}
\label{eq:optimal_choice_limit_optimality}
(K^{\infty},g^{\infty},\boldsymbol{p}^{\infty})\in\underset{\substack{1\le K\le\bar{K},\ g\in\mathcal{G}_{K}\\
\boldsymbol{p}\in\overline{\mathcal{B}}_{K}
}
}{\arg\max}\,\Phi^{\mathrm{MF}}(K,g,\boldsymbol{p}).
\end{equation}
\end{proposition}

\begin{proof}
See \ref{app:4.5}.
\end{proof}

No uniqueness of the mean-field optimizer is required. Different subsequences may converge to different optimal pricing policies. 

We next combine Proposition~\ref{prop:optimal_choice_convergence} with the follower distributional convergence in Proposition~\ref{prop:profile_distribution_convergence} to obtain convergence of the corresponding Stackelberg--Nash equilibria.

\begin{theorem}[Subsequential convergence of Stackelberg--Nash equilibria]
\label{thm:empirical_profile_convergence}
Let $(K^{N,*},g^{N,*},\boldsymbol p^{N,*})_{N\ge1}$ be any sequence of finite-player optimal pricing policies satisfying \eqref{eq:finite_optimal_choice}, and define the corresponding follower equilibrium responses by $q^{i,N,*}:=\widehat{q}_{g^{N,*}}^{N}\big(\zeta^{i,N},g^{N,*}(\zeta^{i,N});\boldsymbol{p}^{N,*}\big)$ and $\pi^{i,N,*}:=\widehat{\pi}^{N}(\zeta^{i,N})$, $i=1,\dots,N$. Then every subsequence $(N_k)_{k\ge1}$ admits a further subsequence $(N_{k_j})_{j\ge1}$ and an optimal mean-field pricing policy $(K^\infty,g^\infty,\boldsymbol p^\infty)$ satisfying \eqref{eq:optimal_choice_subsequence_convergence}--\eqref{eq:optimal_choice_limit_optimality} such that
\begin{equation}
\label{eq:subsequential_equilibrium_convergence}
\frac{1}{N_{k_j}}\sum_{i=1}^{N_{k_j}}\delta_{\big(\zeta^{i,N_{k_j}},g^{N_{k_j},*}(\zeta^{i,N_{k_j}}),q^{i,N_{k_j},*},\pi^{i,N_{k_j},*}\big)}\Rightarrow\mathcal{L}\big(\zeta,g^{\infty}(\zeta),\widehat{q}_{g^{\infty}}\big(\zeta,g^{\infty}(\zeta);\boldsymbol{p}^{\infty}\big),\widehat{\pi}(\zeta)\big).
\end{equation}
Together with the optimal leader investment in \eqref{eq:pistar_mf}, the limiting pricing policy $(K^\infty,g^\infty,\boldsymbol p^\infty)$ and the corresponding follower mean field equilibrium response form a constant Stackelberg mean field equilibrium.
\end{theorem}

\begin{proof}
See \ref{app:4.6}.
\end{proof}

The preceding theorem also yields a weak-limit characterization of the large-population limits of finite-player Stackelberg--Nash equilibria.

\begin{corollary}
Every weak limit point of the empirical type-class-control distributions of finite-player Stackelberg--Nash equilibria is induced by a constant Stackelberg mean field equilibrium.

More precisely, let $(K^{N,*},g^{N,*},\boldsymbol p^{N,*})_{N\ge1}$ and the corresponding follower equilibrium responses be as in Theorem~\ref{thm:empirical_profile_convergence}. Suppose that, along a subsequence $(N_k)_{k\ge1}$,
\begin{equation}
\frac{1}{N_{k}}\sum_{i=1}^{N_{k}}\delta_{\big(\zeta^{i,N_{k}},g^{N_{k},*}(\zeta^{i,N_{k}}),q^{i,N_{k},*},\pi^{i,N_{k},*}\big)}\Rightarrow\Lambda
\end{equation}
for some probability distribution $\Lambda$ on $\mathcal Z\times\{1,\dots,\bar K\}\times[0,1]\times\mathbb R$. Then there exists an optimal mean-field pricing policy $(K^\infty,g^\infty,\boldsymbol p^\infty)$ such that
\begin{equation}
\label{eq:Lambda_characterization}
\Lambda=\mathcal{L}\big(\zeta,g^{\infty}(\zeta),\widehat{q}_{g^{\infty}}\big(\zeta,g^{\infty}(\zeta);\boldsymbol{p}^{\infty}\big),\widehat{\pi}(\zeta)\big).
\end{equation}
Together with the optimal leader investment in \eqref{eq:pistar_mf}, this distribution is induced by a constant Stackelberg mean field equilibrium.
\end{corollary}

\begin{proof}
Apply Theorem~\ref{thm:empirical_profile_convergence} to the subsequence $(N_k)_{k\ge1}$. Along a further subsequence, the empirical distributions converge to the distribution induced by an optimal mean-field pricing policy. Since the original subsequence already converges weakly to $\Lambda$, the same further subsequence also converges to $\Lambda$, and the uniqueness of weak limits gives \eqref{eq:Lambda_characterization}.
\end{proof}

Together, Propositions~\ref{prop:qhat_uniform_convergence}--\ref{prop:optimal_choice_convergence} and Theorem~\ref{thm:empirical_profile_convergence} justify the Stackelberg mean field game in Section~\ref{sec:smfg} as a large-population approximation of the finite-player Stackelberg--Nash game in Section~\ref{sec:finite_game}.

\section{Numerical Illustrations} 
\label{sec:numerics}

We now illustrate the finite-player reinsurer's problem developed in Section~\ref{sec:finite_game}. Since the investment controls are explicit and separate, we focus on the follower equilibrium, the reduced premium objective, and the optimal choices of $K$, $g$, and $\boldsymbol p$. Unless otherwise stated, we set $\gamma^i=1$, $\theta^i=0.5$ for all insurers, and $\gamma^L=5$.

We use three nested finite-population examples. The three-insurer example has $a^i\in\{1,1.2,1.4\}$, with $v^i=0.4$ and $v^{i,0}=0.6$. The six-insurer population is the $3\times2$ factorial design in $(a^i,v^i)$, with $a^i\in\{1,1.2,1.4\}$, $v^i\in\{0.4,0.6\}$, and $v^{i,0}=0.6$. The twelve-insurer population is the full $3\times2\times2$ factorial design in $(a^i,v^i,v^{i,0})$, with $v^{i,0}\in\{0.4,0.6\}$. For the three- and six-insurer populations, we set $\bar K=N$, allowing both a common premium rate ($K=1$) and a classification with one class per insurer ($K=N$). In Sections~\ref{subsec:numerics_geometry} and~\ref{subsec:numerics_granularity}, we take the admissible classification families to induce all partitions of the realized insurer population consistent with the available class capacity; Section~\ref{subsec:numerics_characteristics} then restricts the characteristics available to the classifier. Throughout this section, classifications are identified up to relabeling and are reported as partitions of insurer indices.

\subsection{From Fixed-Classification Analysis to Optimal Classification}
\label{subsec:numerics_geometry}

We use the three-insurer example to illustrate the follower equilibrium and premium-rate optimization for fixed $(K,g)$ (Sections~\ref{subsec:finite_followers} and~\ref{subsec:finite_algorithm}), followed by the outer choice of class capacity and classification (Section~\ref{subsec:finite_leader}).

\begin{figure}[htb]
    \centering
    \begin{subfigure}[t]{0.45\textwidth}
        \centering
        \includegraphics[width=\linewidth]{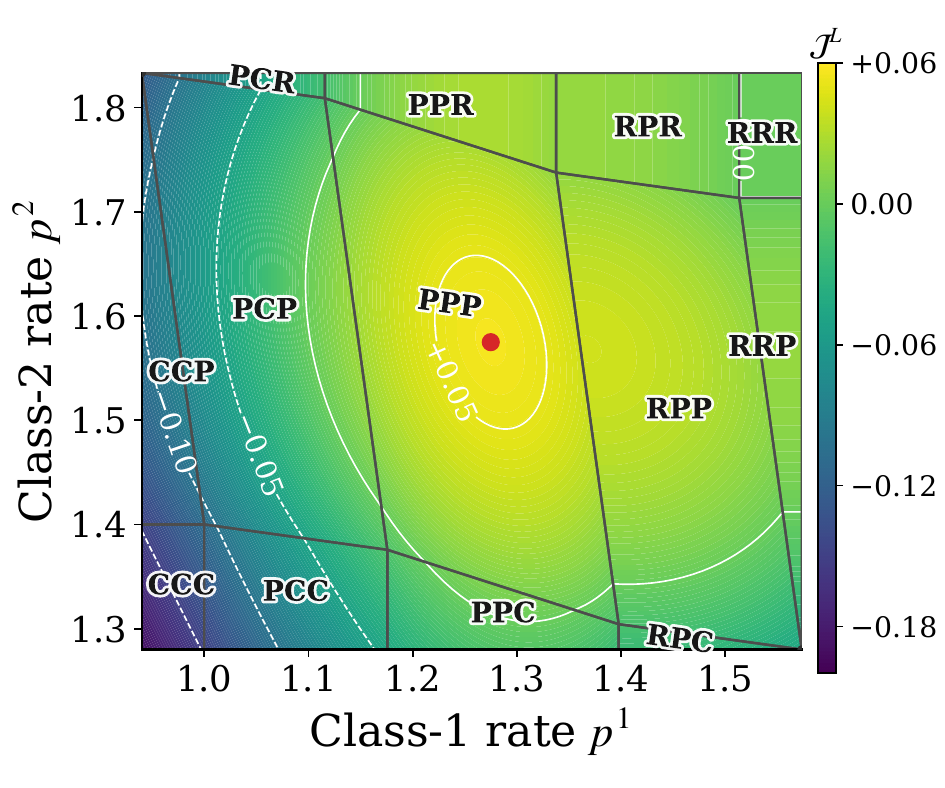}
        \caption{Retention regions and reduced premium objective.}
        \label{fig:n3_geometry}
    \end{subfigure}
    \hfill
    \begin{subfigure}[t]{0.45\textwidth}
        \centering
        \includegraphics[width=\linewidth]{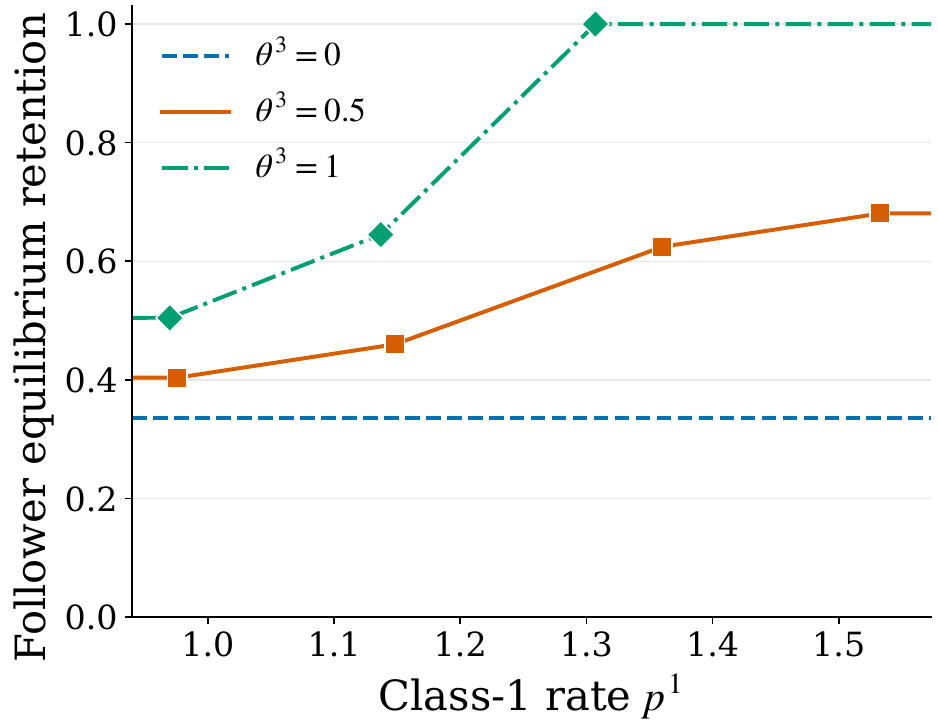}
        \caption{Cross-class spillover.}
        \label{fig:n3_spillover}
    \end{subfigure}
    \caption{Fixed-classification analysis in the three-insurer example with $K=2$ and classification $\{1,2\}\mid\{3\}$. Panel~(a) overlays the reduced premium objective $\mathcal J^L_{K,g}$ and the follower retention regions. Each three-letter label records the full-cession ($C$), partial-retention ($P$), or full-retention ($R$) status of insurers~1, 2, and 3, respectively; the filled red circle marks the global maximizer of the reduced premium objective. Panel~(b) shows insurer~3's equilibrium retention $\widehat q^3$ as the class-1 premium rate $p^1$ varies, with the class-2 premium rate fixed at $p^2\approx1.575$ and $\theta^3\in\{0,0.5,1\}$.}
    \label{fig:n3_fixed_classification}
\end{figure}

For the fixed-classification problem, we take $K=2$ and the classification $\{1,2\}\mid\{3\}$, so insurers~1 and~2 face the class-1 premium rate $p^1$, while insurer~3 faces the class-2 premium rate $p^2$. Figure~\ref{fig:n3_fixed_classification}(a) illustrates the retention-region decomposition of Proposition~\ref{prop:retention_regions}: equilibrium retentions are affine in $\boldsymbol p$ and the reduced premium objective $\mathcal J^L_{K,g}$ is at most quadratic, but need not be concave, on each region. This piecewise structure underlies the exact premium-rate optimization procedure of Proposition~\ref{prop:finite_computation}. The global maximizer is $\boldsymbol p^*\approx(1.2749,1.5749)$, with equilibrium retentions $(\widehat q^1(\boldsymbol p^*),\widehat q^2(\boldsymbol p^*),\widehat q^3(\boldsymbol p^*))\approx(0.7610,0.3556,0.5583)$. Thus, all three insurers choose partial retention at the optimum.

Still holding the classification fixed, Figure~\ref{fig:n3_fixed_classification}(b) illustrates the cross-class spillover discussed after Proposition~\ref{prop:premium_response}. We fix $p^2\approx1.5749$, its optimal value for the baseline $\theta^3=0.5$, and vary $p^1$. When $\theta^3=0$, $\widehat q^3$ is independent of $p^1$ by \eqref{eq:qhat_theta_zero}. When $\theta^3>0$, a change in $p^1$ can alter the retentions of insurers~1 and~2 and hence $\widehat V^N$, affecting $\widehat q^3$ even though insurer~3's premium rate remains $p^2$. For $\theta^3=0.5$, the four kinks in $\widehat q^3$ correspond to the retention-region boundaries crossed in panel~(a) along $p^2\approx1.575$. As $p^1$ increases, the retention configurations follow $\mathrm{CCP}\to\mathrm{PCP}\to\mathrm{PPP}\to\mathrm{RPP}\to\mathrm{RRP}$. For $\theta^3=1$, insurer~3 reaches full retention at $p^1\approx1.307$, so its reinsurance demand vanishes despite its unchanged class-2 premium rate.

\begin{figure}[htb]
    \centering
    \begin{subfigure}[t]{0.60\textwidth}
        \centering
        \includegraphics[width=\linewidth]{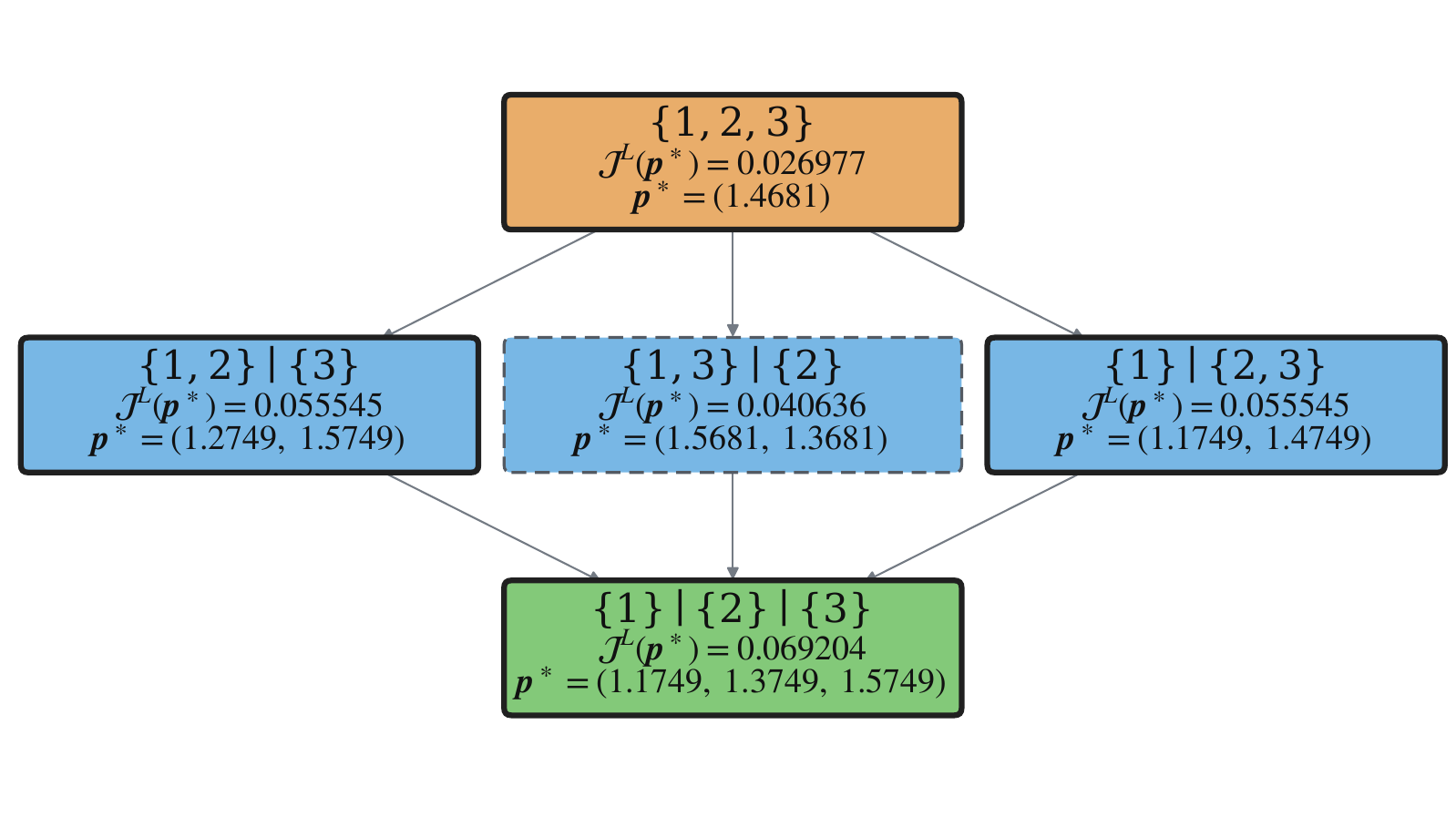}
        \caption{Classification-refinement lattice with optimized premium-rate vectors.}
        \label{fig:n3_lattice}
    \end{subfigure}
    \hfill
    \begin{subfigure}[t]{0.35\textwidth}
        \centering
        \includegraphics[width=\linewidth]{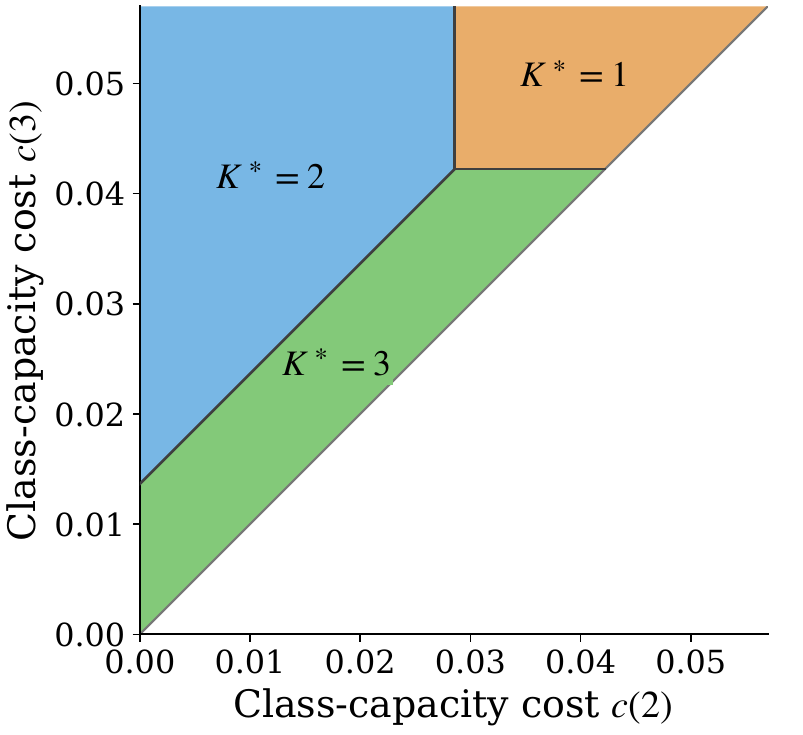}
        \caption{Optimal class capacity under class-capacity costs.}
        \label{fig:n3_cost_plane}
    \end{subfigure}
    \caption{Classification and premium-rate optimization in the three-insurer example. Panel~(a) shows each partition, its optimized reduced premium objective $\mathcal J^L_{K,g}(\boldsymbol p^*)$, and the corresponding optimal premium-rate vector $\boldsymbol p^*$; edges represent one-step refinements. Solid thick borders identify the best partitions at each class capacity, whereas the dashed border marks the nonoptimal partition. Panel~(b) shows the optimal class capacity $K^*$ over the admissible region $0=c(1)<c(2)<c(3)$, with boundaries indicating ties.}
    \label{fig:n3_outer_optimization}
\end{figure}

We next optimize over $(K,g)$. Figure~\ref{fig:n3_outer_optimization}(a) compares all five partitions by their optimized reduced premium objectives, before deducting $c(K)$. At $K=2$, $\{1,2\}\mid\{3\}$ and $\{1\}\mid\{2,3\}$ attain the same value, while $\{1,3\}\mid\{2\}$ yields a lower value. Thus, class composition matters even at fixed capacity. The highest reduced premium objective values for $K=1,2,3$ are approximately $0.026977$, $0.055545$, and $0.069204$, respectively. Before accounting for class-capacity costs, the highest value is attained by assigning each insurer a separate premium rate.

We now subtract $c(K)$ from these optimized values to determine $K^*$, as in \eqref{eq:classification_argmax}. Figure~\ref{fig:n3_outer_optimization}(b) shows $K^*$ over $0=c(1)<c(2)<c(3)$. The values after deducting class-capacity costs coincide for $K=1$ and $K=2$ when $c(2)\approx0.028568$, for $K=2$ and $K=3$ when $c(3)-c(2)\approx0.013660$, and for $K=1$ and $K=3$ when $c(3)\approx0.042227$. These equalities give the pairwise indifference lines shown in Figure~\ref{fig:n3_outer_optimization}(b). The figure illustrates the trade-off between the benefits and costs of additional rate differentiation: increasing class capacity can raise the optimized reduced premium objective, but is worthwhile only when the gain exceeds the additional class-capacity cost.

\subsection{Pricing Granularity and Class-Capacity Costs}
\label{subsec:numerics_granularity}

We next move to the six-insurer population, which adds heterogeneity in idiosyncratic claim volatility while retaining unrestricted classification. We index insurers so that pairs $(1,2)$, $(3,4)$, and $(5,6)$ have expected claim rates $1$, $1.2$, and $1.4$, respectively. Within each pair, the first insurer has $v^i=0.4$ and the second has $v^i=0.6$, while $v^{i,0}=0.6$ for all insurers. We examine how the optimal classification and the value of additional class capacity change as $K$ ranges from $1$ to $6$.

\begin{table}[htb]
    \centering
    \caption{Optimal classifications and the value of additional class capacity in the six-insurer example.}
    \label{tab:n6_granularity}
    \small
    \setlength{\tabcolsep}{5pt}
    \renewcommand{\arraystretch}{1.12}
    \begin{tabular}{@{}c l c c@{}}
        \toprule
        $K$
        & Optimal classification(s)
        & \begin{tabular}[c]{@{}c@{}}
              Optimized reduced\\
              premium objective
          \end{tabular}
        & \begin{tabular}[c]{@{}c@{}}
              Gain over\\
              previous capacity
          \end{tabular}
        \\
        \midrule
        
        1
        & $\{1,2,3,4,5,6\}$
        & $0.053154$
        & -- \\[0.2em]
\hline
        2
        & $\{1,2,3\}\mid\{4,5,6\}$
        & $0.083901$
        & $0.030747$ \\[0.2em]
\hline
        3
        & $\{1,2\}\mid\{3,4\}\mid\{5,6\}$
        & $0.091747$
        & $0.007846$ \\[0.2em]
\hline
        4
        & \begin{tabular}[c]{@{}l@{}}
              $\{1,2\}\mid\{3,4\}\mid\{5\}\mid\{6\}$,\\
              $\{1,2\}\mid\{3\}\mid\{4\}\mid\{5,6\}$,\\
              $\{1\}\mid\{2\}\mid\{3,4\}\mid\{5,6\}$
          \end{tabular}
        & $0.092966$
        & $0.001219$ \\[0.3em]
\hline
        5
        & \begin{tabular}[c]{@{}l@{}}
              $\{1,2\}\mid\{3\}\mid\{4\}\mid\{5\}\mid\{6\}$,\\
              $\{1\}\mid\{2\}\mid\{3,4\}\mid\{5\}\mid\{6\}$,\\
              $\{1\}\mid\{2\}\mid\{3\}\mid\{4\}\mid\{5,6\}$
          \end{tabular}
        & $0.094186$
        & $0.001219$ \\[0.3em]
\hline
        6
        & $\{1\}\mid\{2\}\mid\{3\}\mid\{4\}\mid\{5\}\mid\{6\}$
        & $0.095405$
        & $0.001219$
        \\
        \bottomrule
    \end{tabular}
\end{table}

Table~\ref{tab:n6_granularity} reports the optimal classifications and optimized reduced premium objectives for $K=1,\ldots,6$. The gains from increasing $K$ to $2$ and $3$ are substantially larger than those from subsequent increases. In particular, $K=3$ captures approximately $91.3\%$ of the increase in the optimized reduced premium objective from a common premium rate ($K=1$) to a separate premium rate for each insurer ($K=6$), before deducting class-capacity costs.

The optimal classifications need not form a refinement sequence as class capacity increases. For $K=2$, the unique optimum is $\{1,2,3\}\mid\{4,5,6\}$, whereas for $K=3$ it is $\{1,2\}\mid\{3,4\}\mid\{5,6\}$. Although insurers~3 and~4 have the same expected claim rate, they differ in idiosyncratic claim volatility and are separated at $K=2$ but grouped together at $K=3$. Thus, increasing class capacity can require regrouping insurers rather than simply splitting existing classes. For $K=4$ and $K=5$, the optimum is nonunique, with the tied classifications reported in Table~\ref{tab:n6_granularity}.

\begin{figure}[htb]
    \centering
    \begin{subfigure}[t]{0.45\textwidth}
        \centering
        \includegraphics[width=\linewidth]{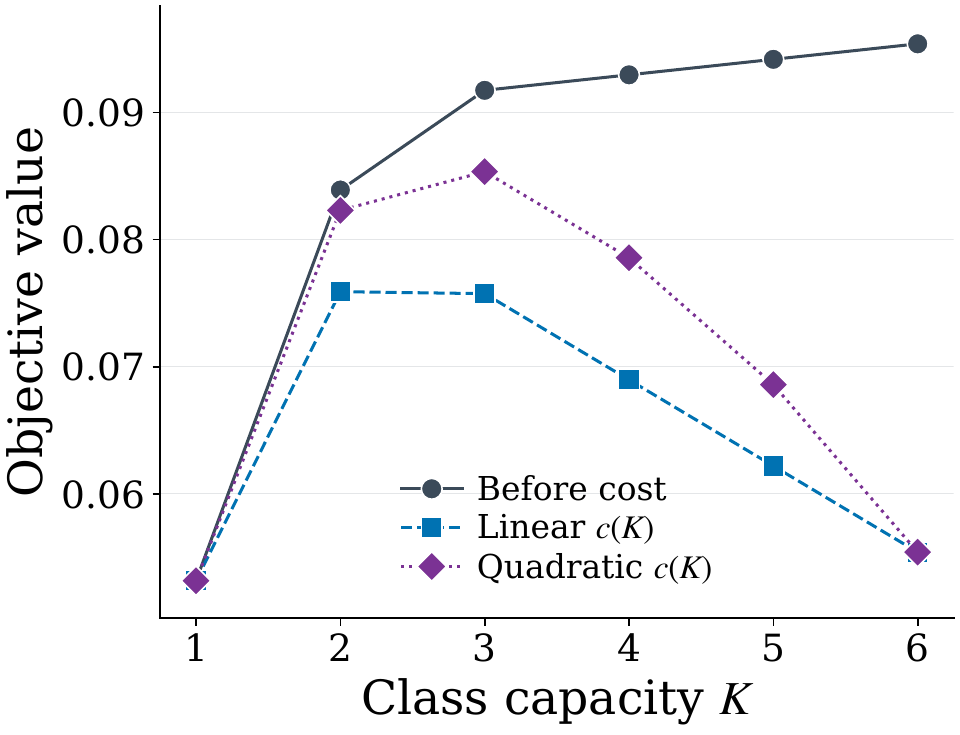}
        \caption{Values before and after deducting $c(K)$.}
        \label{fig:n6_value_profiles}
    \end{subfigure}
    \hfill
    \begin{subfigure}[t]{0.45\textwidth}
        \centering
        \includegraphics[width=\linewidth]{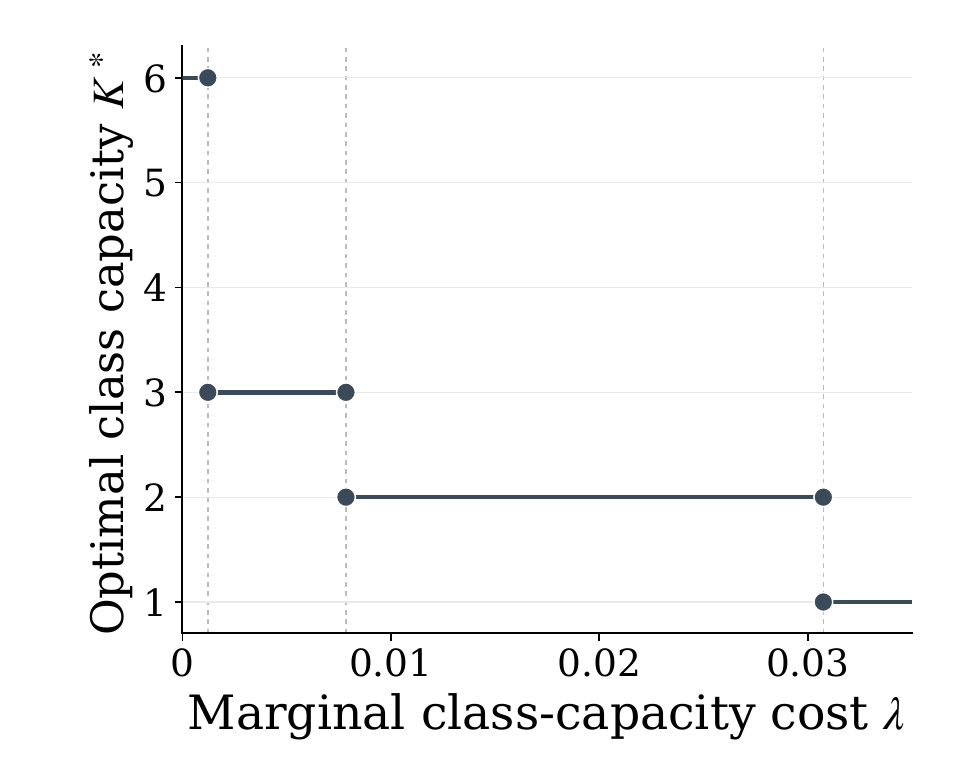}
        \caption{Optimal class capacity under linear class-capacity costs.}
        \label{fig:n6_optimal_K}
    \end{subfigure}
    \caption{Pricing granularity and class-capacity costs in the six-insurer example. Panel~(a) shows, for each $K$, the optimized reduced premium objective and the corresponding values after deducting $c(K)$ under the linear and quadratic specifications $c(K)=0.008(K-1)$ and $c(K)=0.0016(K-1)^2$, respectively. Panel~(b) shows the optimal class capacity under $c(K)=\lambda(K-1)$ as the marginal class-capacity cost $\lambda$ varies. At each threshold, the two filled markers indicate the two class capacities that are simultaneously optimal.}
    \label{fig:n6_granularity}
\end{figure}

Figure~\ref{fig:n6_granularity}(a) compares the optimized reduced premium objectives with their values after deducting $c(K)$. With unrestricted classification, larger class capacities can replicate the rate assignments attainable at smaller capacities, so the optimized reduced premium objective is nondecreasing in $K$; here it increases strictly. We then consider two illustrative cost specifications: $c(K)=0.008(K-1)$ and $c(K)=0.0016(K-1)^2$. Both satisfy $c(6)=0.04$ but have different marginal class-capacity costs. Under the linear specification, the gain from $K=1$ to $K=2$ exceeds the marginal cost $0.008$, while subsequent gains do not, giving $K^*=2$. Under the quadratic specification, the gains from increasing $K$ to $2$ and $3$ exceed their corresponding additional costs, but later gains do not, giving $K^*=3$. Thus, even with the same cost at $K=6$, the shape of the cost schedule affects the optimal class capacity.

Figure~\ref{fig:n6_granularity}(b) shows how the optimal class capacity varies with the marginal class-capacity cost $\lambda$ under $c(K)=\lambda(K-1)$. As $\lambda$ increases, the computed optimal class capacity follows $K^*:6\to3\to2\to1$, with both capacities optimal at each transition threshold. In particular, the computed values indicate a direct transition from $K=6$ to $K=3$, without an interval in which $K=4$ or $K=5$ is optimal, up to numerical precision.

\subsection{Characteristic Restrictions and Score-Based Classification }
\label{subsec:numerics_characteristics}

We now fix the class capacity at $K=2$ and use the twelve-insurer population to examine how restrictions on the insurer characteristics available to the classification rule affect the optimized reduced premium objective. These restrictions determine the admissible classification family $\mathcal G_K$ in the finite-player problem. Since $K$ is fixed, the class-capacity cost $c(2)$ is common to all alternatives and does not affect their ranking. Within each expected claim rate $a^i\in\{1,1.2,1.4\}$, we index the four volatility pairs $(v^{i,0},v^i)$ as $(0.4,0.4)$, $(0.4,0.6)$, $(0.6,0.4)$, and $(0.6,0.6)$.

For each characteristic restriction, we allow all nontrivial two-class partitions of the distinct profiles realized under that restriction. If a restriction induces $m$ distinct profiles, there are $2^{m-1}-1$ such partitions up to relabeling. We also consider $S=(v^0)^2+v^2$, the total instantaneous claim-variance rate. Under unrestricted $(a,v,v^0)$ classification, all twelve insurer types are distinct, giving $2^{12-1}-1=2047$ admissible partitions. Table~\ref{tab:n12_characteristics} reports the optimal classifications and optimized reduced premium objectives under these alternative characteristic restrictions.

\begin{table}[htb]
    \centering
    \caption{Optimal two-class classifications, class-specific premium rates, and reduced premium objective values under alternative characteristic restrictions in the twelve-insurer example. Here $S=(v^0)^2+v^2$. In each partition, the lower-rate class is listed first.}
    \label{tab:n12_characteristics}
    \small
    \setlength{\tabcolsep}{2.5pt}
    \renewcommand{\arraystretch}{1.15}
    \begin{tabular}{@{}l c c c c c@{}}
        \toprule
        \begin{tabular}[c]{@{}l@{}}
            Available\\
            characteristics
        \end{tabular}
        &
        \begin{tabular}[c]{@{}c@{}}
            Admissible\\
            partitions
        \end{tabular}
        &
        \begin{tabular}[c]{@{}c@{}}
            Optimal\\
            classification(s)
        \end{tabular}
        &
        \begin{tabular}[c]{@{}c@{}}
            Optimal\\
            premium rates
        \end{tabular}
        &
        \begin{tabular}[c]{@{}c@{}}
            Optimized reduced\\
            premium objective
        \end{tabular}
        &
        \begin{tabular}[c]{@{}c@{}}
            Gain over\\
            $a$-only
        \end{tabular}
        \\
        \midrule
        $a$
        & $3$
        & \begin{tabular}[c]{@{}l@{}}
              $\{1,2,3,4\}\mid\{5,\ldots,12\}$\\
              $\{1,\ldots,8\}\mid\{9,10,11,12\}$
          \end{tabular}
        & \begin{tabular}[c]{@{}c@{}}
              $(1.1867,1.5258)$\\
              $(1.3258,1.5867)$
          \end{tabular}
        & $0.071191$
        & -- \\[0.3em]
        \midrule
        $(a,v^0)$
        & $31$
        & $\{1,\ldots,6\}\mid\{7,\ldots,12\}$
        & $(1.2879,1.5421)$
        & $0.071268$
        & $0.000077$ \\[0.2em]
        \midrule
        $(a,v)$
        & $31$
        & $\{1,2,3,4,5,7\}\mid\{6,8,9,10,11,12\}$
        & $(1.2867,1.5470)$
        & $0.072711$
        & $0.001520$ \\[0.2em]
        \midrule
        $(a,S)$
        & $255$
        & \begin{tabular}[c]{@{}l@{}}
              $\{1,\ldots,7\}\mid\{8,\ldots,12\}$\\
              $\{2,\ldots,7\}\mid\{1,8,\ldots,12\}$
          \end{tabular}
        & $(1.3057,1.5724)$
        & $0.073999$
        & $0.002808$ \\[0.3em]
        \midrule
        $(a,v,v^0)$
        & $2047$
        & \begin{tabular}[c]{@{}l@{}}
              $\{1,\ldots,7\}\mid\{8,\ldots,12\}$\\
              $\{2,\ldots,7\}\mid\{1,8,\ldots,12\}$
          \end{tabular}
        & $(1.3057,1.5724)$
        & $0.073999$
        & $0.002808$
        \\
        \bottomrule
    \end{tabular}
\end{table}

With $a$ alone, the three distinct expected claim rates $\{1,1.2,1.4\}$ admit $2^{3-1}-1=3$ two-class partitions. The two optimal classifications separate either the lowest claim-rate group from the other two groups or the highest claim-rate group from the other two. The $(a,v^0)$ and $(a,v)$ restrictions each admit $2^{6-1}-1=31$ two-class partitions. Under either restriction, insurers with $a^i=1$ face the lower premium rate, and those with $a^i=1.4$ face the higher premium rate, while insurers with $a^i=1.2$ are split by volatility, with $0.4$ assigned the lower premium rate and $0.6$ the higher premium rate. Relative to the $a$-only benchmark, allowing classification by $(a,v)$ yields a substantially larger gain in the optimized reduced premium objective than allowing classification by $(a,v^0)$.

The $(a,S)$ restriction admits $2^{9-1}-1=255$ two-class partitions, compared with $2047$ under unrestricted $(a,v,v^0)$ classification, yet attains the same optimized reduced premium objective and the same two optimal classifications. In the first optimal classification, insurers with $a^i=1$ face the lower premium rate and those with $a^i=1.4$ face the higher premium rate, while insurers with $a^i=1.2$ are divided according to total claim variance: those with $S^i\in\{0.32,0.52\}$ face the lower premium rate, and the insurer with $S^i=0.72$ faces the higher premium rate. The second optimal classification differs from the first only by assigning insurer~1 to the higher-rate class, which is possible because insurer~1 has a distinct $(a,S)$ profile. Numerical results show that insurer~1 chooses full retention ($\widehat q^1=1$) despite facing different premium rates, while insurers~2--12 face the same respective premium rates. Thus, the two optimal classifications induce the same equilibrium retention profile and are economically equivalent for the reinsurer.

Since the $(a,S)$ restriction already attains the unrestricted two-class optimum, we next examine whether the two characteristics can be compressed into a single scalar score without reducing the attainable value. We normalize the two characteristics to the common scale $[0,1]$ by setting $\widetilde a^i=(a^i-1)/0.4$ and $\widetilde S^i=(S^i-0.32)/0.4$, so that both take values in $\{0,0.5,1\}$ in the present population. For $w\in[0,1]$, define $s^i(w)=w\widetilde a^i+(1-w)\widetilde S^i$. For each $w$, we restrict the two classes to be generated by a single cutoff in the score $s^i(w)$ and optimize over the cutoff and the two class-specific premium rates.

\begin{figure}[htb]
    \centering
    \includegraphics[width=0.60\textwidth, height = 0.35\textheight]{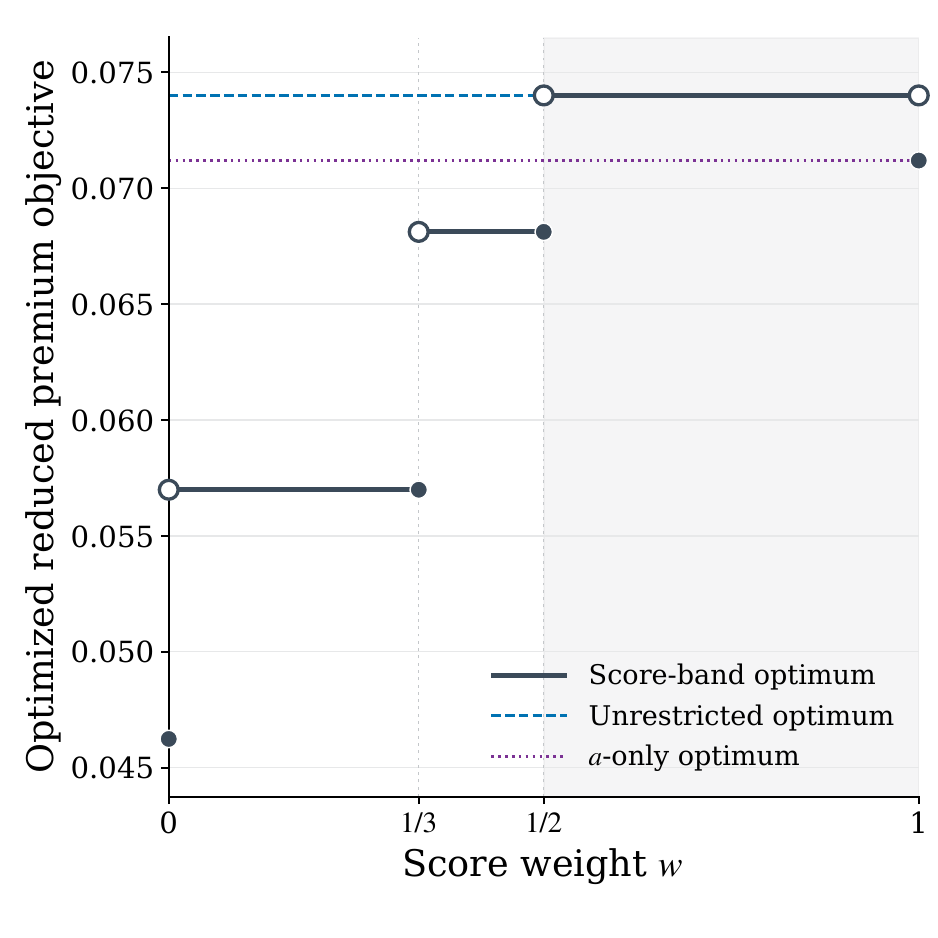}
    \caption{Score-based two-class classification in the twelve-insurer example. Let $S^i=(v^{i,0})^2+(v^i)^2$, $\widetilde a^i=(a^i-1)/0.4$, and $\widetilde S^i=(S^i-0.32)/0.4$, and define $s^i(w)=w\widetilde a^i+(1-w)\widetilde S^i$. For each $w$, the solid line gives the largest reduced premium objective attainable when the two classes are generated by a single cutoff in $s^i(w)$. The dashed and dotted lines give the unrestricted two-class optimum and the $a$-only optimum, respectively. The shaded interval indicates the weights for which the score-based restriction attains the unrestricted optimum.}
    \label{fig:n12_score_band}
\end{figure}

Figure~\ref{fig:n12_score_band} shows that the score-based restriction attains the unrestricted two-class optimum for every $1/2<w<1$. Thus, the optimum is attained over a range of score weights rather than only at a particular $w$. As long as the ordering of insurers by score remains unchanged, a single cutoff generates the same set of two-class partitions, so the optimized value is piecewise constant in $w$. At $w=1$, the score depends only on $a$, and the score-based optimum coincides with the $a$-only optimum. Hence, in this example, a single-cutoff rule based on one scalar score attains the same optimum as unrestricted two-class classification over all $2047$ partitions.

\section{Conclusion} 
\label{sec:conclusion}

We studied optimal reinsurance premium differentiation with endogenous classification under recurring class-capacity costs. Insurers' strategic risk-transfer responses and common claim shocks couple the reinsurer’s pricing decisions across classes. For fixed class capacity and classification rule $(K, g)$, we developed an exact global procedure for finite-player premium optimization, with arithmetic complexity polynomial in the population size. Under suitable compactness and uniformity conditions, we also justified the mean-field approximation when the reinsurer reoptimizes its pricing policy as the population grows.

The numerical examples show that optimal classifications need not be nested: increasing class capacity may require regrouping insurers rather than simply splitting an existing class. They also illustrate the potential of simple classification rules: in the twelve-insurer example, a single cutoff in a scalar score attains the unrestricted two-class optimum. These findings suggest that the value of additional pricing flexibility depends on how insurers are grouped, as well as on the number of classes available.

Several directions remain for future research. Extending the model to multiple competing reinsurers would allow us to examine how competition among reinsurers affects classification and pricing decisions and equilibrium risk transfers. Incorporating solvency or risk-based capital constraints would clarify how such requirements influence insurers' retention decisions and reinsurers' pricing policies. Another direction is to relax the complete-information assumption by allowing privately observed insurer characteristics. Finally, identifying conditions for uniqueness of optimal pricing policies and criteria for selecting among multiple optima remain open theoretical questions.

\appendix
\allowdisplaybreaks

\section{Proofs in Section~\ref{sec:finite_game}}

\subsection{Proof of Proposition~\ref{prop:follower_response}}
\label{app:2.1}

Fix $K\in\{1,\dots,\bar K\}$, $g\in\mathcal G_K$, and $\boldsymbol p\in[0,\infty)^K$. Under the constant-control formulation \eqref{def:constcontrol}, the relative terminal wealth $X_T^i-\theta^i\overline X_T^N$ is Gaussian. Hence maximizing \eqref{eq:Ji} is equivalent to maximizing $\mathbb{E}[X_{T}^{i}-\theta^{i}\overline{X}_{T}^{N}]-\frac{1}{2\gamma^{i}}\mathrm{Var}(X_{T}^{i}-\theta^{i}\overline{X}_{T}^{N})$. For a given control profile, write $V=\frac1N\sum_{j=1}^N q^jv^{j,0}$ and $\Sigma=\frac1N\sum_{j=1}^N\pi^j\sigma^{j,0}$. By \eqref{eq:dynamics_insurer}, after discarding terms independent of $(q^i,\pi^i)$ and dividing by $T$, the reduced objective becomes
\begin{equation}
\Big(1-\frac{\theta^{i}}{N}\Big)\big[(p^{k^{i}}-a^{i})q^{i}+\mu^{i}\pi^{i}\big]-\frac{1}{2\gamma^{i}}\Big[(q^{i}v^{i,0}-\theta^{i}V)^{2}+\Big(1-\frac{\theta^{i}}{N}\Big)^{2}(q^{i}v^{i})^{2}+(\pi^{i}\sigma^{i,0}-\theta^{i}\Sigma)^{2}+\Big(1-\frac{\theta^{i}}{N}\Big)^{2}(\pi^{i}\sigma^{i})^{2}\Big].
\end{equation}
For fixed controls of the other insurers, this objective is separable and strictly concave in $q^i$ and $\pi^i$, since $1-\theta^i/N>0$. Taking into account the dependence of $V$ on $q^i$ and of $\Sigma$ on $\pi^i$, the projected first-order condition for $q^i$ and the first-order condition for $\pi^i$ imply that a follower profile is a Nash equilibrium if and only if, for every $i=1,\dots,N$,
\begin{equation}
\label{eq:follower_optimality_appendix}
q^{i}=\Pi_{[0,1]}\big(I^{i}(\boldsymbol{p},V)\big),\qquad\pi^{i}=\frac{\mu^{i}+\frac{1}{\gamma^{i}}\theta^{i}\sigma^{i,0}\Sigma}{\frac{1}{\gamma^{i}}\big[(\sigma^{i,0})^{2}+(\sigma^{i})^{2}(1-\theta^{i}/N)\big]}.
\end{equation}

Aggregating the investment conditions in \eqref{eq:follower_optimality_appendix} yields a linear equation for $\Sigma$. Since
\begin{equation}
\frac{1}{N}\sum_{j=1}^{N}\frac{\theta^{j}(\sigma^{j,0})^{2}}{(\sigma^{j,0})^{2}+(\sigma^{j})^{2}(1-\theta^{j}/N)}<1,
\end{equation}
this equation has a unique solution, and the resulting equilibrium investment responses are given by \eqref{eq:pihat}.

Aggregating the retention conditions in \eqref{eq:follower_optimality_appendix} yields \eqref{eq:fixed_point_V}. Let $F^N(\boldsymbol p,V)$ denote its right-hand side. Since $\Pi_{[0,1]}$ is $1$-Lipschitz, we have
\begin{equation}
|F^{N}(\boldsymbol{p},V)-F^{N}(\boldsymbol{p},V')|\le\rho_{N}|V-V'|,\qquad\rho_{N}:=\frac{1}{N}\sum_{j=1}^{N}\frac{\theta^{j}(v^{j,0})^{2}}{(v^{j,0})^{2}+(v^{j})^{2}(1-\theta^{j}/N)}<1.
\end{equation}
Thus, $F^N(\boldsymbol p,\cdot)$ is a contraction on $\mathbb R$ with contraction coefficient $\rho_N$ independent of $\boldsymbol p$. By Banach's fixed-point theorem, \eqref{eq:fixed_point_V} admits a unique solution $\widehat V^N(\boldsymbol p)$, which determines the unique equilibrium retention responses through \eqref{eq:qhat_projection}.

\subsection{Proof of Proposition~\ref{prop:premium_response}}
\label{app:2.2}

Fix $K\in\{1,\dots,\bar K\}$ and $g\in\mathcal G_K$. We first prove continuity and coordinatewise monotonicity. Recall from \ref{app:2.1} that $F^N(\boldsymbol p,\cdot)$ is a contraction with coefficient $\rho_N<1$ independent of $\boldsymbol p$. By \eqref{eq:retention_incentive} and \eqref{eq:fixed_point_V}, $F^N$ is continuous and nondecreasing in each argument. Using the fixed-point equation \eqref{eq:fixed_point_V},
the triangle inequality, and the contraction property, we obtain
\begin{equation}
|\widehat{V}^{N}(\boldsymbol{p})-\widehat{V}^{N}(\boldsymbol{p}')|\le\rho_{N}|\widehat{V}^{N}(\boldsymbol{p})-\widehat{V}^{N}(\boldsymbol{p}')|+|F^{N}(\boldsymbol{p},\widehat{V}^{N}(\boldsymbol{p}'))-F^{N}(\boldsymbol{p}',\widehat{V}^{N}(\boldsymbol{p}'))|.
\end{equation}
Rearranging gives $|\widehat{V}^{N}(\boldsymbol{p})-\widehat{V}^{N}(\boldsymbol{p}')|\le\frac{1}{1-\rho_{N}}|F^{N}(\boldsymbol{p},\widehat{V}^{N}(\boldsymbol{p}'))-F^{N}(\boldsymbol{p}',\widehat{V}^{N}(\boldsymbol{p}'))|$. By continuity of $F^N$, it follows that $\boldsymbol p\mapsto\widehat V^N(\boldsymbol p)$ is continuous.

To prove monotonicity, let $\boldsymbol p\le\boldsymbol p'$. Then $\widehat{V}^{N}(\boldsymbol{p})=F^{N}(\boldsymbol{p},\widehat{V}^{N}(\boldsymbol{p}))\le F^{N}(\boldsymbol{p}',\widehat{V}^{N}(\boldsymbol{p}))$. Since $F^N(\boldsymbol p',\cdot)$ is nondecreasing, its fixed-point iterates starting from $\widehat V^N(\boldsymbol p)$ form a nondecreasing sequence and converge to $\widehat V^N(\boldsymbol p')$ by the contraction property. Hence $\widehat V^N(\boldsymbol p)\le\widehat V^N(\boldsymbol p')$. By \eqref{eq:retention_incentive} and \eqref{eq:qhat_projection}, each map $\boldsymbol p\mapsto\widehat q^i(\boldsymbol p)$ is therefore continuous and coordinatewise nondecreasing.

We next prove the classwise full-cession bound. Fix $k\in\mathcal K$ with $\mathcal I_k^N\neq\emptyset$ and $p^{k,\min}>0$, and suppose that $0\le p^k\le p^{k,\min}$, while the remaining premium rates are arbitrary. By \eqref{eq:pminmax}, for every $i\in\mathcal I_k^N$,
\begin{equation}
p^{k}-a^{i}+\frac{1}{\gamma^{i}}\theta^{i}v^{i,0}(\bar{V}^{N}-\bar{V}^{N,k})\le0.
\end{equation}
The term $\bar V^N-\bar V^{N,k}$ is the maximal common-insurance exposure that can be generated outside class $k$. Since the equilibrium contribution from insurers outside class $k$ cannot exceed this quantity,
\begin{equation}
\widehat{V}^{N}(\boldsymbol{p})=\frac{1}{N}\sum_{j\notin\mathcal{I}_{k}^{N}}\widehat{q}^{j}(\boldsymbol{p})v^{j,0}+\frac{1}{N}\sum_{j\in\mathcal{I}_{k}^{N}}\widehat{q}^{j}(\boldsymbol{p})v^{j,0}\le(\bar{V}^{N}-\bar{V}^{N,k})+\frac{1}{N}\sum_{j\in\mathcal{I}_{k}^{N}}\widehat{q}^{j}(\boldsymbol{p})v^{j,0}.
\end{equation}
Combining the two inequalities above, for every $i\in\mathcal I_k^N$ we obtain
\begin{equation}
I^{i}\big(\boldsymbol{p},\widehat{V}^{N}(\boldsymbol{p})\big)=\frac{(p^{k}-a^{i})+\frac{1}{\gamma^{i}}\theta^{i}v^{i,0}\widehat{V}^{N}(\boldsymbol{p})}{\frac{1}{\gamma^{i}}\big[(v^{i,0})^{2}+(v^{i})^{2}(1-\theta^{i}/N)\big]}\le\frac{\theta^{i}v^{i,0}}{(v^{i,0})^{2}+(v^{i})^{2}(1-\theta^{i}/N)}\times\frac{1}{N}\sum_{j\in\mathcal{I}_{k}^{N}}\widehat{q}^{j}(\boldsymbol{p})v^{j,0}.
\end{equation}
Since the upper bound is nonnegative and $\Pi_{[0,1]}$ is nondecreasing, \eqref{eq:qhat_projection} yields
\begin{equation}
\widehat{q}^{i}(\boldsymbol{p})\le\frac{\theta^{i}v^{i,0}}{(v^{i,0})^{2}+(v^{i})^{2}(1-\theta^{i}/N)}\times\frac{1}{N}\sum_{j\in\mathcal{I}_{k}^{N}}\widehat{q}^{j}(\boldsymbol{p})v^{j,0}.
\end{equation}
We now aggregate this bound over class $k$. Multiplying by $v^{i,0}/N$ and summing over $i\in\mathcal I_k^N$ gives
\begin{equation}
\frac{1}{N}\sum_{i\in\mathcal{I}_{k}^{N}}\widehat{q}^{i}(\boldsymbol{p})v^{i,0}\le\Big(\frac{1}{N}\sum_{i\in\mathcal{I}_{k}^{N}}\frac{\theta^{i}(v^{i,0})^{2}}{(v^{i,0})^{2}+(v^{i})^{2}(1-\theta^{i}/N)}\Big)\times\frac{1}{N}\sum_{j\in\mathcal{I}_{k}^{N}}\widehat{q}^{j}(\boldsymbol{p})v^{j,0}.
\end{equation}
The coefficient in parentheses is nonnegative and strictly smaller than one. Therefore, the nonnegative quantity $\frac{1}{N}\sum_{i\in\mathcal I_k^N}\widehat q^i(\boldsymbol p)v^{i,0}$ can satisfy the preceding inequality only if it is zero. Since $v^{i,0}>0$ and $\widehat q^i(\boldsymbol p)\ge0$, this implies $\widehat q^i(\boldsymbol p)=0$ for all $i\in\mathcal I_k^N$, proving \eqref{eq:classwise_full_cession_bound}.

We next prove the classwise full-retention bound. Fix $k\in\mathcal K$ with $\mathcal I_k^N\neq\emptyset$ and suppose that $p^k\ge p^{k,\max}$, while the remaining premium rates are arbitrary. By \eqref{eq:pminmax}, for every $i\in\mathcal I_k^N$,
\begin{equation}
p^{k}-a^{i}+\frac{1}{\gamma^{i}}\theta^{i}v^{i,0}\bar{V}^{N,k}\ge\frac{1}{\gamma^{i}}\big[(v^{i,0})^{2}+(v^{i})^{2}(1-\theta^{i}/N)\big].
\end{equation}
Since the contribution of insurers outside class $k$ to $\widehat V^N(\boldsymbol p)$ is nonnegative,
\begin{equation}
\widehat{V}^{N}(\boldsymbol{p})=\frac{1}{N}\sum_{j\notin\mathcal{I}_{k}^{N}}\widehat{q}^{j}(\boldsymbol{p})v^{j,0}+\frac{1}{N}\sum_{j\in\mathcal{I}_{k}^{N}}\widehat{q}^{j}(\boldsymbol{p})v^{j,0}\ge\frac{1}{N}\sum_{j\in\mathcal{I}_{k}^{N}}\widehat{q}^{j}(\boldsymbol{p})v^{j,0}=\bar{V}^{N,k}-\frac{1}{N}\sum_{j\in\mathcal{I}_{k}^{N}}\big(1-\widehat{q}^{j}(\boldsymbol{p})\big)v^{j,0}.
\end{equation}
Combining the two inequalities above, for every $i\in\mathcal I_k^N$ we obtain
\begin{equation}
I^{i}\big(\boldsymbol{p},\widehat{V}^{N}(\boldsymbol{p})\big)=\frac{(p^{k}-a^{i})+\frac{1}{\gamma^{i}}\theta^{i}v^{i,0}\widehat{V}^{N}(\boldsymbol{p})}{\frac{1}{\gamma^{i}}\big[(v^{i,0})^{2}+(v^{i})^{2}(1-\theta^{i}/N)\big]}\ge1-\frac{\theta^{i}v^{i,0}}{(v^{i,0})^{2}+(v^{i})^{2}(1-\theta^{i}/N)}\times\frac{1}{N}\sum_{j\in\mathcal{I}_{k}^{N}}\big(1-\widehat{q}^{j}(\boldsymbol{p})\big)v^{j,0}.    
\end{equation}
The last term subtracted from one is nonnegative. Using \eqref{eq:qhat_projection} and the identity $1-\Pi_{[0,1]}(x)=\Pi_{[0,1]}(1-x)$, we obtain
\begin{equation}
1-\widehat{q}^{i}(\boldsymbol{p})\le\frac{\theta^{i}v^{i,0}}{(v^{i,0})^{2}+(v^{i})^{2}(1-\theta^{i}/N)}\times\frac{1}{N}\sum_{j\in\mathcal{I}_{k}^{N}}\big(1-\widehat{q}^{j}(\boldsymbol{p})\big)v^{j,0}.
\end{equation}
Multiplying by $v^{i,0}/N$ and summing over
$i\in\mathcal I_k^N$ gives
\begin{equation}
\frac{1}{N}\sum_{i\in\mathcal{I}_{k}^{N}}\big(1-\widehat{q}^{i}(\boldsymbol{p})\big)v^{i,0}\le\Big(\frac{1}{N}\sum_{i\in\mathcal{I}_{k}^{N}}\frac{\theta^{i}(v^{i,0})^{2}}{(v^{i,0})^{2}+(v^{i})^{2}(1-\theta^{i}/N)}\Big)\times\frac{1}{N}\sum_{j\in\mathcal{I}_{k}^{N}}\big(1-\widehat{q}^{j}(\boldsymbol{p})\big)v^{j,0}.    
\end{equation}
The coefficient in parentheses is nonnegative and strictly smaller than one. Therefore, the nonnegative quantity $\frac{1}{N}\sum_{i\in\mathcal I_k^N}\big(1-\widehat q^i(\boldsymbol p)\big)v^{i,0}$ can satisfy the preceding inequality only if it is zero. Since $v^{i,0}>0$ and $1-\widehat q^i(\boldsymbol p)\ge0$, this implies $\widehat q^i(\boldsymbol p)=1$ for all $i\in\mathcal I_k^N$, proving \eqref{eq:classwise_full_retention_bound}.

It remains to show that $p^{k,\min}<p^{k,\max}$. Fix $k\in\mathcal K$ with $\mathcal I_k^N\neq\emptyset$ and choose $i_k\in\mathcal I_k^N$ such that $v^{i_k,0}=\max_{i\in\mathcal I_k^N}v^{i,0}$. Since $\bar V^{N,k}\le v^{i_k,0}$ and $\theta^{i_k}\le1$, $(v^{i_k,0})^2-\theta^{i_k}v^{i_k,0}\bar V^{N,k}\ge0$. Moreover, $(v^{i_k})^2(1-\theta^{i_k}/N)>0$ under the exclusion of the degenerate case $N=\theta^1=1$. Hence, by \eqref{eq:pminmax}, $p^{k,\max}>a^{i_k}>0$. Thus, if $p^{k,\min}=0$, then $p^{k,\min}<p^{k,\max}$ immediately.

If instead $p^{k,\min}>0$, the inequality follows directly from the coordinatewise monotonicity of $\boldsymbol p\mapsto\widehat q^i(\boldsymbol p)$ together with \eqref{eq:classwise_full_cession_bound} and \eqref{eq:classwise_full_retention_bound}. Indeed, if $p^{k,\min}\ge p^{k,\max}$, then, keeping all other premium coordinates fixed, monotonicity would imply
\begin{equation}
1=\widehat q^i(\ldots,p^{k,\max},\ldots)\le\widehat q^i(\ldots,p^{k,\min},\ldots)=0,\qquad i\in\mathcal I_k^N,
\end{equation}
a contradiction. Therefore, $p^{k,\min}<p^{k,\max}$.

\subsection{Proof of Proposition~\ref{prop:leader_equilibrium}}
\label{app:2.3}

By \eqref{eq:leader_reduced_objective}, the leader's investment and premium decisions separate. The investment component is a strictly concave quadratic function of $\pi^L$, whose unique maximizer is given by \eqref{eq:pistar_finite}.

Fix $K\in\{1,\dots,\bar K\}$ and $g\in\mathcal G_K$. By Proposition~\ref{prop:premium_response} and \eqref{eq:leader_premium_objective}, $\mathcal J_{K,g}^L$ is continuous. Since $\mathcal B_{K,g}^N$ defined in \eqref{eq:premium_box} is nonempty and compact, $\mathcal J_{K,g}^L$ attains its maximum on $\mathcal B_{K,g}^N$. We now show that this is also the global maximum over $[0,\infty)^K$.

If $\mathcal I_k^N=\emptyset$, the coordinate $p^k$ affects neither the follower equilibrium nor $\mathcal J_{K,g}^L$, and hence may be replaced by zero without changing the objective. It therefore remains to consider nonempty classes. Let $\boldsymbol p\in[0,\infty)^K$ and suppose that, for some $k\in\mathcal K$ with $\mathcal I_k^N\neq\emptyset$, either $p^k<p^{k,\min}$ or $p^k>p^{k,\max}$. Suppose first that $p^k<p^{k,\min}$. Since $p^k\ge0$, necessarily $p^{k,\min}>0$. Let $\boldsymbol p'$ be obtained from $\boldsymbol p$ by replacing $p^k$ with $p^{k,\min}$. Since $\boldsymbol p$ and $\boldsymbol p'$ differ only in their $k$th coordinates, $I^j(\boldsymbol p,V)=I^j(\boldsymbol p',V)$ for all $V$ and every $j\notin\mathcal I_k^N$. Moreover, by \eqref{eq:classwise_full_cession_bound}, $\widehat q^i(\boldsymbol p)=\widehat q^i(\boldsymbol p')=0$ for all $i\in\mathcal I_k^N$. Hence $\widehat V^N(\boldsymbol p)$ and $\widehat V^N(\boldsymbol p')$ satisfy the same reduced fixed-point equation obtained from \eqref{eq:fixed_point_V}, whose solution is unique by contraction. Therefore, $\widehat V^N(\boldsymbol p)=\widehat V^N(\boldsymbol p')$, and \eqref{eq:qhat_projection} gives $\widehat q^i(\boldsymbol p)=\widehat q^i(\boldsymbol p')$ for all $i=1,\dots,N$. Using these equalities in \eqref{eq:leader_premium_objective}, we obtain
\begin{equation}
\mathcal{J}_{K,g}^{L}(\boldsymbol{p}')-\mathcal{J}_{K,g}^{L}(\boldsymbol{p})=\frac{|\mathcal{I}_{k}^{N}|}{N}(p^{k,\min}-p^{k})>0.
\end{equation}

Suppose instead that $p^k>p^{k,\max}$. Let $\boldsymbol p''$ be obtained from $\boldsymbol p$ by replacing $p^k$ with $p^{k,\max}$. By \eqref{eq:classwise_full_retention_bound}, $\widehat q^i(\boldsymbol p)=\widehat q^i(\boldsymbol p'')=1$ for all $i\in\mathcal I_k^N$. As in the preceding case, the premium rates faced by insurers outside class $k$ are unchanged, while the class-$k$ contribution to \eqref{eq:fixed_point_V} equals $\bar V^{N,k}$ under both premium-rate vectors. Hence $\widehat V^N(\boldsymbol p)=\widehat V^N(\boldsymbol p'')$ and $\widehat q^i(\boldsymbol p)=\widehat q^i(\boldsymbol p'')$ for all $i=1,\dots,N$. Since class $k$ fully retains under both premium-rate vectors, \eqref{eq:leader_premium_objective} gives
\begin{equation}
\mathcal{J}_{K,g}^{L}(\boldsymbol{p}'')=\mathcal{J}_{K,g}^{L}(\boldsymbol{p}).
\end{equation}

Repeating this argument for every nonempty class whose premium coordinate lies outside its interval $[p^{k,\min},p^{k,\max}]$, and setting the coordinates corresponding to empty classes equal to zero, yields $\widetilde{\boldsymbol p}\in\mathcal B_{K,g}^N$ such that $\mathcal J_{K,g}^L(\widetilde{\boldsymbol p})\ge\mathcal J_{K,g}^L(\boldsymbol p)$. Since $\boldsymbol p\in[0,\infty)^K$ was arbitrary, every premium-rate vector is weakly dominated in the leader's objective by some premium-rate vector in $\mathcal B_{K,g}^N$. Thus,
\begin{equation}
\max_{\boldsymbol{p}\in[0,\infty)^{K}}\mathcal{J}_{K,g}^{L}(\boldsymbol{p})=\max_{\boldsymbol{p}\in\mathcal{B}_{K,g}^{N}}\mathcal{J}_{K,g}^{L}(\boldsymbol{p}).
\end{equation}

It remains to establish attainment of the outer optimization over $K$ and $g$. For fixed $N$ and $K$, a rule $g\in\mathcal G_K$ affects the finite-player game only through the induced label vector $\big(g(\zeta^{1}),\dots,g(\zeta^{N})\big)\in\mathcal{K}^{N}$, hence $\mathcal G_K$ induces at most $K^N$ distinct label vectors on the given insurer population. Any two rules inducing the same label vector generate the same class sets, follower equilibrium response, premium-rate bounds, and reduced premium objective. Since the fixed-$(K,g)$ premium problem attains its maximum for every induced label vector, and $K$ ranges over the finite set $\{1,\dots,\bar K\}$, the outer maximization in \eqref{eq:classification_argmax} also attains its maximum. Thus, there exists at least one pair $(K^*,g^*)$ satisfying \eqref{eq:classification_argmax}.

For any such $(K^*,g^*)$, let $\boldsymbol p^*$ be any maximizer in \eqref{eq:pstar_argmax}. Proposition~\ref{prop:follower_response} gives the unique follower response $(\widehat q^i(\boldsymbol p^*),\widehat\pi^i)_{i=1}^N$ under $(K^*,g^*)$. Together with $\pi^{L,*}$, this yields the constant Stackelberg--Nash equilibrium stated in Proposition~\ref{prop:leader_equilibrium}.

\subsection{Proof of Proposition~\ref{prop:retention_regions}}
\label{app:2.4}

We work under the convention of Section~\ref{subsec:finite_algorithm}, after deleting any premium coordinates corresponding to empty classes. Fix a follower retention configuration $(\mathcal C,\mathcal P,\mathcal R)$ and let $\boldsymbol p\in\mathcal D_{\mathcal C,\mathcal P,\mathcal R}^{N}$. By \eqref{eq:retention_region},
\begin{equation}
\label{eq:branch_values_appendix}
\Pi_{[0,1]}\big(I^{i}(\boldsymbol{p},V_{\mathcal{C},\mathcal{P},\mathcal{R}}^{N}(\boldsymbol{p}))\big)=\begin{cases}
0, & i\in\mathcal{C},\\
I^{i}(\boldsymbol{p},V_{\mathcal{C},\mathcal{P},\mathcal{R}}^{N}(\boldsymbol{p})), & i\in\mathcal{P},\\
1, & i\in\mathcal{R}.
\end{cases}
\end{equation}
Substituting \eqref{eq:branch_values_appendix} into \eqref{eq:fixed_point_V} and using \eqref{eq:V_configuration} shows that $V_{\mathcal C,\mathcal P,\mathcal R}^{N}(\boldsymbol p)$ solves \eqref{eq:fixed_point_V}. By uniqueness of the solution to \eqref{eq:fixed_point_V}, $\widehat V^N(\boldsymbol p)=V_{\mathcal C,\mathcal P,\mathcal R}^{N}(\boldsymbol p)$, and \eqref{eq:qhat_projection} together with \eqref{eq:branch_values_appendix} gives \eqref{eq:configuration_equilibrium}. Since $V_{\mathcal C,\mathcal P,\mathcal R}^{N}$ and $I^i$ are affine in $\boldsymbol p$, \eqref{eq:configuration_equilibrium} shows that each $\widehat q^i$ is affine on $\mathcal D_{\mathcal C,\mathcal P,\mathcal R}^{N}$, and \eqref{eq:leader_premium_objective} shows that $\mathcal J^L$ is a polynomial of degree at most two there.

It remains to prove \eqref{eq:retention_region_cover}. Fix $\boldsymbol p\in\mathcal B^N$ and let $(\mathcal C,\mathcal P,\mathcal R)$ be the follower retention configuration determined by $(\boldsymbol p,\widehat V^N(\boldsymbol p))$. Equation~\eqref{eq:qhat_projection} gives $\widehat q^i(\boldsymbol p)=0$ for $i\in\mathcal C$, $\widehat q^i(\boldsymbol p)=I^i(\boldsymbol p,\widehat V^N(\boldsymbol p))$ for $i\in\mathcal P$, and $\widehat q^i(\boldsymbol p)=1$ for $i\in\mathcal R$. Substituting these values into \eqref{eq:fixed_point_V} gives \eqref{eq:V_configuration_fixed_point}, whose  solution is $V_{\mathcal C,\mathcal P,\mathcal R}^{N}(\boldsymbol p)$ by \eqref{eq:V_configuration}. Hence $\widehat V^N(\boldsymbol p)=V_{\mathcal C,\mathcal P,\mathcal R}^{N}(\boldsymbol p)$. By the definition of the follower retention configuration, the inequalities in \eqref{eq:retention_region} therefore hold, so $\boldsymbol p\in\mathcal D_{\mathcal C,\mathcal P,\mathcal R}^{N}$. Since $\boldsymbol p\in\mathcal B^N$ was arbitrary, \eqref{eq:retention_region_cover} holds.

\subsection{Proof of Proposition~\ref{prop:finite_computation}}
\label{app:2.5}

As in Section~\ref{subsec:finite_algorithm}, delete any premium coordinates corresponding to empty classes. The resulting premium dimension is at most $K$. We first verify that the retention regions retained in Step~1 cover $\mathcal B^N$. Fix $\boldsymbol p\in\mathcal B^N$. The equilibrium point $(\boldsymbol p,\widehat V^N(\boldsymbol p))$ lies in the closure of some full-dimensional cell of the switching-hyperplane arrangement. Let $(\mathcal C,\mathcal P,\mathcal R)$ be the configuration determined by that cell. By continuity, the branch inequalities defining the cell hold weakly at $(\boldsymbol p,\widehat V^N(\boldsymbol p))$. The fixed-point equation \eqref{eq:fixed_point_V} therefore takes the form \eqref{eq:V_configuration_fixed_point}, whose solution is $V_{\mathcal C,\mathcal P,\mathcal R}^N(\boldsymbol p)$ by \eqref{eq:V_configuration}. Hence $\widehat V^N(\boldsymbol p)=V_{\mathcal C,\mathcal P,\mathcal R}^N(\boldsymbol p)$, and the same weak inequalities imply $\boldsymbol p\in\mathcal D_{\mathcal C,\mathcal P,\mathcal R}^N$. Since this region contains $\boldsymbol p$, it is nonempty and hence retained in Step~1. Since $\boldsymbol p$ was arbitrary, the retained regions cover $\mathcal B^N$.

The correctness of Step~2 follows from the standard optimality properties of constant, affine, and concave quadratic functions on a polytope. In the only recursive case, every maximizer lies on the relative boundary of $F$, which is the union of its facets, so the recursive search is exhaustive and terminates as the dimension decreases. The returned maximizing set is therefore a finite union of polytopes. Together with the covering property from Step~1, Step~3 returns exactly $\arg\max_{\boldsymbol p\in\mathcal B^N}\mathcal J^L(\boldsymbol p)$.

It remains to verify the arithmetic complexity for fixed $K$. By \cite{EdelsbrunnerORourkeSeidel1986,EdelsbrunnerSeidelSharir1993}, the arrangement of the $2N$ switching hyperplanes in dimension at most $K+1$ can be constructed in $O_K(N^{K+1})$ arithmetic operations, where the subscript $K$ indicates that the implied constant may depend on $K$. The arrangement has $O_K(N^{K+1})$ full-dimensional cells and hence generates at most that many distinct follower retention configurations. For each generated configuration, constructing $V_{\mathcal C,\mathcal P,\mathcal R}^N$ and $\mathcal D_{\mathcal C,\mathcal P,\mathcal R}^N$ requires $O(N)$ arithmetic operations, and nonemptiness can be decided in $O_K(N)$ arithmetic operations by \cite{Megiddo1984}. Thus, Step~1 requires $O_K(N^{K+2})$ arithmetic operations.

Fix a nonempty retention region $\mathcal D_{\mathcal C,\mathcal P,\mathcal R}^N$, described by at most $2N+2K$ linear inequalities. The coefficients of the regional quadratic objective are computed in $O(N)$ arithmetic operations at the start of Step~2. Every face $F$ visited by the recursion is obtained by imposing equality in at most $K$ of the original inequalities, and every facet of $F$ is obtained by imposing one further such equality. Thus, all facets can be identified by examining at most $2N+2K=O_K(N)$ candidate intersections and retaining those that are nonempty and have dimension $\dim F-1$.

Feasibility and dimension of each candidate intersection can be determined using $O_K(1)$ linear programs. For a nonempty candidate polytope $P$, obtain a feasible point $\boldsymbol p_0$ and initialize $L=\{0\}$. Minimize and maximize $\boldsymbol u^\top\boldsymbol p$ over $P$ for each basis vector $\boldsymbol u$ of $L^\perp$. If all corresponding minima and maxima coincide, the affine hull of $P$ is $\boldsymbol p_0+L$; otherwise, an extremizer $\boldsymbol p_1$ gives a difference $\boldsymbol p_1-\boldsymbol p_0\notin L$ to enlarge $L$. At most $K$ enlargements, each requiring at most $2K$ linear programs, determine the affine hull and hence the dimension of $P$. Since each linear program has at most $K$ variables and $O_K(N)$ constraints, it costs $O_K(N)$ arithmetic operations by \cite{Megiddo1984}. Thus, each facet candidate can be tested in $O_K(N)$ operations. The affine hull of $F$ is obtained similarly. On this affine hull, Steps~2(a)--2(c) require only fixed-dimensional linear algebra and at most one additional linear program, so their total cost is $O_K(N)$ per recursive call.

Each application of Step~2(d) generates $O_K(N)$ recursive calls and decreases the dimension by one. Since the recursion depth is at most $K$ and Step~2(a) applies to every zero-dimensional face, Step~2(d) is applied in at most $O_K(N^{K-1})$ calls, while at most $O_K(N^K)$ calls terminate in Steps~2(a)--2(c). Identifying all facets in Step~2(d) costs $O_K(N^2)$ operations per call, excluding subsequent recursive calls, whereas a terminating call costs $O_K(N)$. Thus, the total cost of Step~2 for one retention region is bounded by
\begin{equation}
O_K(N^{K-1})\,O_K(N^2)+O_K(N^K)\,O_K(N)=O_K(N^{K+1}).
\end{equation}
This bound includes repeated visits to the same face. Each terminating call returns a maximizing polytope represented by the original inequalities and at most $K$ independent additional linear equalities. Since there are at most $O_K(N^K)$ such calls, maintaining their maximizing sets as lists of polytopes also fits within the bound for Step~2, without requiring a separate polyhedral union computation.

Step~3 compares the maximal values of at most $O_K(N^{K+1})$ retained regions, requiring $O_K(N^{K+1})$ arithmetic operations, and combines the maximizing sets attaining the largest value as a list of polytopes. Combining the costs of Steps~1--3, the total arithmetic complexity is
\begin{equation}
O_K(N^{K+2})+O_K(N^{K+1})\,O_K(N^{K+1})+O_K(N^{K+1})=O_K(N^{2K+2}).
\end{equation}

\section{Proofs in Section~\ref{sec:smfg}}

\subsection{Proof of Proposition~\ref{prop:CMFER}}
\label{app:3.1}

Fix $K\in\{1,\dots,\bar K\}$, $g\in\mathcal G_K$, and $\boldsymbol p\in[0,\infty)^K$. As shown in Section~\ref{subsec:smfg_followers}, under the consistency condition \eqref{eq:MF_consistency_condition}, the candidate population average has the affine form $\overline X_T=C+VW_T^0+\Sigma B_T^0$. Conditional on $\zeta$, the relative terminal wealth $X_T^\zeta-\theta\overline X_T$ is Gaussian, hence typewise maximization of \eqref{eq:J_insurer_MF} is equivalent to maximizing $\mathbb{E}[X_{T}^{\zeta}-\theta\overline{X}_{T}\mid\zeta]-\frac{1}{2\gamma}\mathrm{Var}(X_{T}^{\zeta}-\theta\overline{X}_{T}\mid\zeta)$. By \eqref{eq:dynamics_insurer_MF}, after discarding terms independent of $(q^\zeta,\pi^\zeta)$ and dividing by $T$, the reduced objective becomes
\begin{equation}
(p^{\kappa}-a)q^{\zeta}+\mu\pi^{\zeta}-\frac{1}{2\gamma}\big[(q^{\zeta}v^{0}-\theta V)^{2}+(q^{\zeta}v)^{2}+(\pi^{\zeta}\sigma^{0}-\theta\Sigma)^{2}+(\pi^{\zeta}\sigma)^{2}\big].
\end{equation}
For fixed $V$ and $\Sigma$, this objective is separable and strictly concave in $q^\zeta$ and $\pi^\zeta$. Hence the projected first-order condition for $q^\zeta$ and the first-order condition for $\pi^\zeta$ are necessary and sufficient for typewise optimality and yield, for almost every type $\zeta$,
\begin{equation}
\label{eq:follower_optimality_MF_appendix}
q^{\zeta}=\Pi_{[0,1]}\big(I^{\zeta}(\boldsymbol{p},V)\big),\qquad\pi^{\zeta}=\frac{\mu+\frac{1}{\gamma}\theta\sigma^{0}\Sigma}{\frac{1}{\gamma}\big((\sigma^{0})^{2}+\sigma^{2}\big)}.
\end{equation}
At equilibrium, the consistency condition \eqref{eq:MF_consistency_condition} requires $V=\mathbb E[q^\zeta v^0]$ and $\Sigma=\mathbb E[\pi^\zeta\sigma^0]$.

Aggregating the investment condition in \eqref{eq:follower_optimality_MF_appendix} yields a linear equation for $\Sigma$. Since $\mathbb{E}[\theta(\sigma^{0})^{2}/((\sigma^{0})^{2}+\sigma^{2})]<1$, this equation has a unique solution, and the resulting equilibrium investment response is given by \eqref{eq:pihat_MF}.

Aggregating the retention condition in \eqref{eq:follower_optimality_MF_appendix} yields \eqref{eq:fixed_point_V_MF}. Let $F(\boldsymbol p,V)$ denote its right-hand side. Since $\Pi_{[0,1]}$ is $1$-Lipschitz, we have
\begin{equation}
|F(\boldsymbol{p},V)-F(\boldsymbol{p},V')|\le\rho|V-V'|,\qquad\rho:=\mathbb{E}\big[\theta(v^{0})^{2}\big/\big((v^{0})^{2}+v^{2}\big)\big]<1.
\end{equation}
Thus, $F(\boldsymbol p,\cdot)$ is a contraction on $\mathbb R$ with contraction coefficient $\rho$ independent of $g$ and $\boldsymbol p$. By Banach's fixed-point theorem, \eqref{eq:fixed_point_V_MF} admits a unique solution $\widehat V(\boldsymbol p)$, which determines the unique equilibrium retention response through \eqref{eq:qhat_MF}.

Since $g$ is Borel measurable and $\mathcal Z$ is compact, the resulting controls are $\sigma(\zeta)$-measurable, with $\widehat q^\zeta(\boldsymbol p)\in[0,1]$ and $\widehat\pi^\zeta$ bounded. Hence $(\widehat q^\zeta(\boldsymbol p),\widehat\pi^\zeta)\in\mathcal A^{\mathrm{MF}}$. Taking $\overline X_T$ to be the conditional expectation in \eqref{eq:MF_consistency_condition} under these controls gives a population average with exposures $\widehat V(\boldsymbol p)$ and $\widehat\Sigma$. Since its constant term does not affect typewise optimality, the resulting controls constitute the unique constant follower mean field equilibrium response, up to almost-sure equality.

\subsection{Proof of Proposition~\ref{prop:premium_response_CMFER}}
\label{app:3.2}

Fix $K\in\{1,\dots,\bar K\}$ and $g\in\mathcal G_K$. We first prove continuity and coordinatewise monotonicity. Recall from \ref{app:3.1} that $F(\boldsymbol p,\cdot)$ is a contraction with coefficient $\rho<1$ independent of $\boldsymbol p$. By \eqref{eq:retention_incentive_MF} and \eqref{eq:fixed_point_V_MF}, $F$ is nondecreasing in each argument and is continuous by the dominated convergence theorem, since the integrand in \eqref{eq:fixed_point_V_MF} is bounded by $v^0$. Using the fixed-point equation \eqref{eq:fixed_point_V_MF}, the triangle inequality, and the contraction property, we obtain
\begin{equation}
|\widehat{V}(\boldsymbol{p})-\widehat{V}(\boldsymbol{p}')|\le\rho|\widehat{V}(\boldsymbol{p})-\widehat{V}(\boldsymbol{p}')|+|F(\boldsymbol{p},\widehat{V}(\boldsymbol{p}'))-F(\boldsymbol{p}',\widehat{V}(\boldsymbol{p}'))|.
\end{equation}
Rearranging gives $|\widehat{V}(\boldsymbol{p})-\widehat{V}(\boldsymbol{p}')|\le\frac{1}{1-\rho}|F(\boldsymbol{p},\widehat{V}(\boldsymbol{p}'))-F(\boldsymbol{p}',\widehat{V}(\boldsymbol{p}'))|$. By continuity of $F$, it follows that $\boldsymbol p\mapsto\widehat V(\boldsymbol p)$ is continuous.

To prove monotonicity, let $\boldsymbol p\le\boldsymbol p'$. Then
\begin{equation}
\widehat{V}(\boldsymbol{p})=F(\boldsymbol{p},\widehat{V}(\boldsymbol{p}))\le F(\boldsymbol{p}',\widehat{V}(\boldsymbol{p})).
\end{equation}
Since $F(\boldsymbol p',\cdot)$ is nondecreasing, its fixed-point iterates starting from $\widehat V(\boldsymbol p)$ form a nondecreasing sequence and converge to $\widehat V(\boldsymbol p')$ by the contraction property. Hence $\widehat V(\boldsymbol p)\le\widehat V(\boldsymbol p')$. By \eqref{eq:retention_incentive_MF} and \eqref{eq:qhat_MF}, for almost every type $\zeta$, the map $\boldsymbol p\mapsto\widehat q^\zeta(\boldsymbol p)$ is therefore continuous and coordinatewise nondecreasing.

We next prove the classwise full-cession bound. Fix $k\in\mathcal K$ with $\mathbb P(\kappa=k)>0$ and $p^{k,\mathrm{MF},\min}>0$, and suppose that $0\le p^k\le p^{k,\mathrm{MF},\min}$, while the remaining premium rates are arbitrary. By \eqref{eq:pminmax_MF},
\begin{equation}
p^{k}-a+\frac{1}{\gamma}\theta v^{0}(\bar{V}-\bar{V}^{k})\le0\qquad\text{for a.e. }\zeta\text{ with }\kappa=k.
\end{equation}
The contribution to $\widehat V(\boldsymbol p)$ from types outside class $k$ cannot exceed $\bar V-\bar V^k$, and therefore $\widehat V(\boldsymbol p)\le\bar V-\bar V^k+\mathbb E[\widehat q^\zeta(\boldsymbol p)v^0\mathbf 1_{\{\kappa=k\}}]$. Combining these inequalities gives, for almost every type with $\kappa=k$,
\begin{equation}
I^{\zeta}\big(\boldsymbol{p},\widehat{V}(\boldsymbol{p})\big)\le\frac{\theta v^{0}}{(v^{0})^{2}+v^{2}}\mathbb{E}\big[\widehat{q}^{\zeta}(\boldsymbol{p})v^{0}\mathbf{1}_{\{\kappa=k\}}\big].
\end{equation}
The right-hand side is nonnegative. Using \eqref{eq:qhat_MF}, multiplying by $v^0\mathbf 1_{\{\kappa=k\}}$, and taking expectations yields
\begin{equation}
\mathbb{E}\big[\widehat{q}^{\zeta}(\boldsymbol{p})v^{0}\mathbf{1}_{\{\kappa=k\}}\big]\le\mathbb{E}\Big[\frac{\theta(v^{0})^{2}}{(v^{0})^{2}+v^{2}}\mathbf{1}_{\{\kappa=k\}}\Big]\mathbb{E}\big[\widehat{q}^{\zeta}(\boldsymbol{p})v^{0}\mathbf{1}_{\{\kappa=k\}}\big].
\end{equation}
The coefficient on the right-hand side is nonnegative and strictly smaller than one. Hence $\mathbb E[\widehat q^\zeta(\boldsymbol p)v^0\mathbf 1_{\{\kappa=k\}}]=0$. Since $v^0>0$ and $\widehat q^\zeta(\boldsymbol p)\ge0$ almost surely, this implies $\widehat q^\zeta(\boldsymbol p)=0$ for almost every type with $\kappa=k$, proving \eqref{eq:classwise_full_cession_bound_MF}.

We next prove the classwise full-retention bound. Fix $k\in\mathcal K$ with $\mathbb P(\kappa=k)>0$ and suppose that $p^k\ge p^{k,\mathrm{MF},\max}$, while the remaining premium rates are arbitrary. By \eqref{eq:pminmax_MF},
\begin{equation}
p^{k}-a+\frac{1}{\gamma}\theta v^{0}\bar{V}^{k}\ge\frac{1}{\gamma}\big((v^{0})^{2}+v^{2}\big)\qquad\text{for a.e. }\zeta\text{ with }\kappa=k.
\end{equation}
The contribution of class $k$ to $\widehat V(\boldsymbol p)$ is $\bar V^k-\mathbb E[(1-\widehat q^\zeta(\boldsymbol p))v^0\mathbf 1_{\{\kappa=k\}}]$, while the contribution of the remaining classes is nonnegative. Hence, for almost every type with $\kappa=k$,
\begin{equation}
I^{\zeta}\big(\boldsymbol{p},\widehat{V}(\boldsymbol{p})\big)\ge1-\frac{\theta v^{0}}{(v^{0})^{2}+v^{2}}\mathbb{E}\big[(1-\widehat{q}^{\zeta}(\boldsymbol{p}))v^{0}\mathbf{1}_{\{\kappa=k\}}\big].
\end{equation}
Using \eqref{eq:qhat_MF} and $1-\Pi_{[0,1]}(x)=\Pi_{[0,1]}(1-x)$, multiplying by $v^0\mathbf 1_{\{\kappa=k\}}$, and taking expectations gives
\begin{equation}
\mathbb{E}\big[(1-\widehat{q}^{\zeta}(\boldsymbol{p}))v^{0}\mathbf{1}_{\{\kappa=k\}}\big]\le\mathbb{E}\Big[\frac{\theta(v^{0})^{2}}{(v^{0})^{2}+v^{2}}\mathbf{1}_{\{\kappa=k\}}\Big]\mathbb{E}\big[(1-\widehat{q}^{\zeta}(\boldsymbol{p}))v^{0}\mathbf{1}_{\{\kappa=k\}}\big].
\end{equation}
Again, the coefficient on the right-hand side is strictly smaller than one. Therefore, $\mathbb E[(1-\widehat q^\zeta(\boldsymbol p))v^0\mathbf 1_{\{\kappa=k\}}]=0$. Since $v^0>0$ and $1-\widehat q^\zeta(\boldsymbol p)\ge0$ almost surely, this implies $\widehat q^\zeta(\boldsymbol p)=1$ for almost every type with $\kappa=k$, proving \eqref{eq:classwise_full_retention_bound_MF}.

It remains to show that $p^{k,\mathrm{MF},\min}<p^{k,\mathrm{MF},\max}$. First, we show $p^{k,\mathrm{MF},\max}>0$. Since $\bar V^k=\mathbb P(\kappa=k)\mathbb E[v^0\mid\kappa=k]\le \mathbb E[v^0\mid\kappa=k]$, we must have $\mathbb P(v^0\ge\bar V^k\mid\kappa=k)>0$; otherwise $v^0<\bar V^k$ almost surely conditional on $\kappa=k$, which would imply $\mathbb E[v^0\mid\kappa=k]<\bar V^k$. For such types, $(v^0)^2+v^2-\theta v^0\bar V^k\ge v^0(v^0-\bar V^k)+v^2>0$. Hence $p^{k,\mathrm{MF},\max}>0$ by \eqref{eq:pminmax_MF}.

Thus, if $p^{k,\mathrm{MF},\min}=0$, then $p^{k,\mathrm{MF},\min}<p^{k,\mathrm{MF},\max}$ immediately. Suppose instead that $p^{k,\mathrm{MF},\min}>0$ and, to the contrary, $p^{k,\mathrm{MF},\min}\ge p^{k,\mathrm{MF},\max}$. Fix the remaining premium coordinates. By \eqref{eq:classwise_full_retention_bound_MF}, the class-$k$ retention response equals one almost surely at $p^k=p^{k,\mathrm{MF},\max}$, whereas by \eqref{eq:classwise_full_cession_bound_MF} it equals zero almost surely at $p^k=p^{k,\mathrm{MF},\min}$. This contradicts the coordinatewise monotonicity proved above. Therefore, $p^{k,\mathrm{MF},\min}<p^{k,\mathrm{MF},\max}$.

The following lemma records the common compact premium box and the joint continuity property used below.

\setcounter{theorem}{0}
\renewcommand{\thetheorem}{B}
\begin{lemma}
\label{lem:joint_continuity_mf}
Fix $K\in\{1,\dots,\bar K\}$, and define $\bar{p}:=\max_{\zeta\in\mathcal{Z}}\{a+((v^{0})^{2}+v^{2})/\gamma\}<\infty$ and $\overline{\mathcal{B}}_{K}:=[0,\bar{p}]^{K}$. Then, for every $g\in\mathcal G_K$, $\mathcal{B}_{K,g}^{\mathrm{MF}}\subseteq\overline{\mathcal{B}}_{K}\subseteq[0,\infty)^{K}$. Moreover, the reduced premium objective in \eqref{eq:leader_premium_objective_MF}, viewed as the map $(g,\boldsymbol{p})\mapsto\mathcal{J}_{K,g}^{L,\mathrm{MF}}(\boldsymbol{p})$, is jointly continuous on $\mathcal G_K\times\overline{\mathcal B}_K$, where $\mathcal G_K$ is equipped with the pseudometric $d_K$.
\end{lemma}

\begin{proof}
Since $\mathcal Z$ is compact and $\zeta\mapsto a+((v^{0})^{2}+v^{2})/\gamma$ is continuous, $\bar p<\infty$. For every $g\in\mathcal G_K$ and every class with positive population share, \eqref{eq:pminmax_MF} gives $p^{k,\mathrm{MF},\max}\le\bar p$. For a zero-population-share class, both premium-rate bounds are zero by convention. Hence, $\mathcal B_{K,g}^{\mathrm{MF}}\subseteq\overline{\mathcal B}_K\subseteq[0,\infty)^K$.

For the joint continuity assertion, write $\widehat V_g(\boldsymbol p)$ and $\widehat q_g^\zeta(\boldsymbol p)$ to make the dependence on $g$ explicit. Let $g_n\to g$ under $d_K$ and $\boldsymbol p_n\to\boldsymbol p$ in $\overline{\mathcal B}_K$, and write $p_n^k$ and $p^k$ for the $k$th coordinates of $\boldsymbol p_n$ and $\boldsymbol p$, respectively. Thus, the premium rates faced by type $\zeta$ under $(g_n,\boldsymbol p_n)$ and $(g,\boldsymbol p)$ are $p_n^{g_n(\zeta)}$ and $p^{g(\zeta)}$, respectively. Since all premium coordinates lie in $[0,\bar p]$,
\begin{equation}
\label{eq:premium_rate_joint_continuity_MF_appendix}
\mathbb{E}\big[\big|p_{n}^{g_{n}(\zeta)}-p^{g(\zeta)}\big|\big]\le\max_{1\le k\le K}|p_{n}^{k}-p^{k}|+\bar{p}\,d_{K}(g_{n},g)\longrightarrow0.
\end{equation}

For $g\in\mathcal G_K$ and $\boldsymbol p\in\overline{\mathcal B}_K$, let $F_{g,\boldsymbol p}$ denote the right-hand side of \eqref{eq:fixed_point_V_MF} as a function of $V$. By the $1$-Lipschitz property of $\Pi_{[0,1]}$ and compactness of $\mathcal Z$, there exists a constant $C<\infty$, independent of $n$ and $V$, such that, for every $V\in[0,\bar V]$,
\begin{equation}
\big|F_{g_{n},\boldsymbol{p}_{n}}(V)-F_{g,\boldsymbol{p}}(V)\big|\le\mathbb{E}\Big[\frac{\gamma v^{0}}{(v^{0})^{2}+v^{2}}\big|p_{n}^{g_{n}(\zeta)}-p^{g(\zeta)}\big|\Big]\le C\,\mathbb{E}\big[\big|p_{n}^{g_{n}(\zeta)}-p^{g(\zeta)}\big|\big].
\end{equation}
Therefore, $\sup_{V\in[0,\bar{V}]}\big|F_{g_{n},\boldsymbol{p}_{n}}(V)-F_{g,\boldsymbol{p}}(V)\big|\longrightarrow0$.

By \ref{app:3.1}, the maps $F_{g,\boldsymbol p}$ are contractions on $[0,\bar V]$ with the common contraction coefficient $\rho<1$. Using the fixed-point relations,
\begin{align}
\big|\widehat{V}_{g_{n}}(\boldsymbol{p}_{n})-\widehat{V}_{g}(\boldsymbol{p})\big|&\le\big|F_{g_{n},\boldsymbol{p}_{n}}\big(\widehat{V}_{g_{n}}(\boldsymbol{p}_{n})\big)-F_{g_{n},\boldsymbol{p}_{n}}\big(\widehat{V}_{g}(\boldsymbol{p})\big)\big|+\big|F_{g_{n},\boldsymbol{p}_{n}}\big(\widehat{V}_{g}(\boldsymbol{p})\big)-F_{g,\boldsymbol{p}}\big(\widehat{V}_{g}(\boldsymbol{p})\big)\big|
\\
&\le\rho\big|\widehat{V}_{g_{n}}(\boldsymbol{p}_{n})-\widehat{V}_{g}(\boldsymbol{p})\big|+\sup_{V\in[0,\bar{V}]}\big|F_{g_{n},\boldsymbol{p}_{n}}(V)-F_{g,\boldsymbol{p}}(V)\big|.
\end{align}
Hence, $\big|\widehat V_{g_n}(\boldsymbol p_n)-\widehat V_g(\boldsymbol p)\big|\le\frac{1}{1-\rho}\sup_{V\in[0,\bar V]}\big|F_{g_n,\boldsymbol p_n}(V)-F_{g,\boldsymbol p}(V)\big|\to0$.

By \eqref{eq:qhat_MF}, the $1$-Lipschitz property of $\Pi_{[0,1]}$, and compactness of $\mathcal Z$, there exists a constant $C'<\infty$ such that
\begin{equation}
\label{eq:qhat_joint_continuity_MF_appendix}
\mathbb{E}\big[\big|\widehat{q}_{g_{n}}^{\zeta}(\boldsymbol{p}_{n})-\widehat{q}_{g}^{\zeta}(\boldsymbol{p})\big|\big]\le C'\big(\mathbb{E}\big[\big|p_{n}^{g_{n}(\zeta)}-p^{g(\zeta)}\big|\big]+\big|\widehat{V}_{g_{n}}(\boldsymbol{p}_{n})-\widehat{V}_{g}(\boldsymbol{p})\big|\big)\longrightarrow0.
\end{equation}

Since $\mathcal Z$ and $\overline{\mathcal B}_K$ are compact, the quantities appearing in \eqref{eq:leader_premium_objective_MF} are uniformly bounded. Hence \eqref{eq:premium_rate_joint_continuity_MF_appendix} and \eqref{eq:qhat_joint_continuity_MF_appendix} imply that $\mathcal J_{K,g_n}^{L,\mathrm{MF}}(\boldsymbol p_n)\to\mathcal J_{K,g}^{L,\mathrm{MF}}(\boldsymbol p)$, which proves the claimed joint continuity.
\end{proof}

\subsection{Proof of Proposition~\ref{prop:CSMFE_existence}}
\label{app:3.3}

By \eqref{eq:leader_reduced_objective_MF}, the leader's investment and premium decisions separate. The investment component is a strictly concave quadratic function of $\pi^L$, whose unique maximizer is given by \eqref{eq:pistar_mf}.

Fix $K\in\{1,\dots,\bar K\}$ and $g\in\mathcal G_K$. By  Lemma~\ref{lem:joint_continuity_mf}, $\mathcal J_{K,g}^{L,\mathrm{MF}}$ is continuous on $\mathcal B_{K,g}^{\mathrm{MF}}$.  Since $\mathcal B_{K,g}^{\mathrm{MF}}$ is compact,  $\mathcal J_{K,g}^{L,\mathrm{MF}}$ attains its maximum on $\mathcal B_{K,g}^{\mathrm{MF}}$. We next show that this maximum agrees with the global maximum over $[0,\infty)^K$.

If $\mathbb P(\kappa=k)=0$, the coordinate $p^k$ affects neither the follower equilibrium nor $\mathcal J_{K,g}^{L,\mathrm{MF}}$, and hence may be replaced by zero without changing the objective. It therefore remains to consider classes with positive population share. Let $\boldsymbol p\in[0,\infty)^K$ and suppose that, for some $k\in\mathcal K$ with $\mathbb P(\kappa=k)>0$, either $p^k<p^{k,\mathrm{MF},\min}$ or $p^k>p^{k,\mathrm{MF},\max}$. Suppose first that $p^k<p^{k,\mathrm{MF},\min}$. Since $p^k\ge0$, necessarily $p^{k,\mathrm{MF},\min}>0$. Let $\boldsymbol p'$ be obtained from $\boldsymbol p$ by replacing $p^k$ with $p^{k,\mathrm{MF},\min}$. By \eqref{eq:classwise_full_cession_bound_MF}, $\widehat q^\zeta(\boldsymbol p)=\widehat q^\zeta(\boldsymbol p')=0$ for almost every type with $\kappa=k$. For types with $\kappa\ne k$, the premium rate is unchanged, so $I^\zeta(\boldsymbol p,V)=I^\zeta(\boldsymbol p',V)$ for every $V$. Hence $\widehat V(\boldsymbol p)$ and $\widehat V(\boldsymbol p')$ satisfy the same reduced fixed-point equation obtained from \eqref{eq:fixed_point_V_MF} after removing the zero contribution of class $k$, whose solution is unique by contraction. Therefore, $\widehat V(\boldsymbol p)=\widehat V(\boldsymbol p')$, and \eqref{eq:qhat_MF} gives $\widehat q^\zeta(\boldsymbol p)=\widehat q^\zeta(\boldsymbol p')$ for almost every type. Using these equalities in \eqref{eq:leader_premium_objective_MF}, we obtain
\begin{equation}
\mathcal{J}_{K,g}^{L,\mathrm{MF}}(\boldsymbol{p}')-\mathcal{J}_{K,g}^{L,\mathrm{MF}}(\boldsymbol{p})=\mathbb{P}(\kappa=k)\big(p^{k,\mathrm{MF},\min}-p^{k}\big)>0.
\end{equation}

Suppose instead that $p^k>p^{k,\mathrm{MF},\max}$. Let $\boldsymbol p''$ be obtained from $\boldsymbol p$ by replacing $p^k$ with $p^{k,\mathrm{MF},\max}$. By \eqref{eq:classwise_full_retention_bound_MF}, $\widehat q^\zeta(\boldsymbol p)=\widehat q^\zeta(\boldsymbol p'')=1$ for almost every type with $\kappa=k$. The premium rates faced by types outside class $k$ are unchanged, while the class-$k$ contribution to \eqref{eq:fixed_point_V_MF} equals $\bar V^k$ under both premium-rate vectors. Hence, by uniqueness of the corresponding reduced fixed point, $\widehat V(\boldsymbol p)=\widehat V(\boldsymbol p'')$, and therefore $\widehat q^\zeta(\boldsymbol p)=\widehat q^\zeta(\boldsymbol p'')$ for almost every type. Since class $k$ fully retains under both premium-rate vectors, \eqref{eq:leader_premium_objective_MF} gives
\begin{equation}
\mathcal{J}_{K,g}^{L,\mathrm{MF}}(\boldsymbol{p}'')=\mathcal{J}_{K,g}^{L,\mathrm{MF}}(\boldsymbol{p}).
\end{equation}

Repeating this argument for every positive-population-share class whose premium coordinate lies outside its interval $[p^{k,\mathrm{MF},\min},p^{k,\mathrm{MF},\max}]$, and setting the coordinates corresponding to zero-population-share classes equal to zero, yields $\widetilde{\boldsymbol p}\in\mathcal B_{K,g}^{\mathrm{MF}}$ such that $\mathcal{J}_{K,g}^{L,\mathrm{MF}}(\widetilde{\boldsymbol{p}})\ge\mathcal{J}_{K,g}^{L,\mathrm{MF}}(\boldsymbol{p})$. Since $\boldsymbol p\in[0,\infty)^K$ was arbitrary,
\begin{equation}
\max_{\boldsymbol{p}\in[0,\infty)^{K}}\mathcal{J}_{K,g}^{L,\mathrm{MF}}(\boldsymbol{p})=\max_{\boldsymbol{p}\in\mathcal{B}_{K,g}^{\mathrm{MF}}}\mathcal{J}_{K,g}^{L,\mathrm{MF}}(\boldsymbol{p}).
\end{equation}

Keeping $K$ fixed, it remains to establish attainment of the outer optimization over classification rules. By Lemma~\ref{lem:joint_continuity_mf}, for every $g\in\mathcal G_K$, $\mathcal B_{K,g}^{\mathrm{MF}}\subseteq\overline{\mathcal B}_K\subseteq[0,\infty)^K$. Together with the domain reduction proved above, this gives
\begin{equation}
\max_{\boldsymbol{p}\in\mathcal{B}_{K,g}^{\mathrm{MF}}}\mathcal{J}_{K,g}^{L,\mathrm{MF}}(\boldsymbol{p})=\max_{\boldsymbol{p}\in\overline{\mathcal{B}}_{K}}\mathcal{J}_{K,g}^{L,\mathrm{MF}}(\boldsymbol{p})=\max_{\boldsymbol{p}\in[0,\infty)^{K}}\mathcal{J}_{K,g}^{L,\mathrm{MF}}(\boldsymbol{p}).
\end{equation}
Moreover, by Lemma~\ref{lem:joint_continuity_mf}, the map $(g,\boldsymbol p)\mapsto\mathcal J_{K,g}^{L,\mathrm{MF}}(\boldsymbol p)$ is jointly continuous on $\mathcal G_K\times\overline{\mathcal B}_K$. Since $\mathcal G_K$ is compact under the pseudometric $d_K$ by assumption and $\overline{\mathcal B}_K$ is compact, $\mathcal J_{K,g}^{L,\mathrm{MF}}(\boldsymbol p)$ attains its maximum over $g\in\mathcal G_K$ and $\boldsymbol p\in\overline{\mathcal B}_K$. Let $(g_K^*,\boldsymbol p_K^*)$ be a maximizing pair. For this classification rule, the domain reduction above shows that there exists $\widetilde{\boldsymbol p}_K^*\in\mathcal B_{K,g_K^*}^{\mathrm{MF}}$ such that $\mathcal J_{K,g_K^*}^{L,\mathrm{MF}}(\widetilde{\boldsymbol p}_K^*)=\mathcal J_{K,g_K^*}^{L,\mathrm{MF}}(\boldsymbol p_K^*)$. Hence $(g_K^*,\widetilde{\boldsymbol p}_K^*)$ solves the classification and premium problem for this fixed value of $K$.

Finally, $K$ ranges over the finite set $\{1,\dots,\bar K\}$. Comparing the attained fixed-$K$ values, including the class-capacity cost $c(K)$, therefore yields at least one pair $(K^{\mathrm{MF},*},g^{\mathrm{MF},*})$ satisfying \eqref{eq:classification_argmax_MF}. For any such pair, the fixed-$(K,g)$ result proved above yields at least one premium-rate vector $\boldsymbol p^{\mathrm{MF},*}\in\mathcal B_{K^{\mathrm{MF},*},g^{\mathrm{MF},*}}^{\mathrm{MF}}$ satisfying \eqref{eq:pstar_argmax_MF}. Proposition~\ref{prop:CMFER} gives the unique follower mean field equilibrium response $(\widehat q^\zeta(\boldsymbol p^{\mathrm{MF},*}),\widehat\pi^\zeta)$ under $(K^{\mathrm{MF},*},g^{\mathrm{MF},*})$. Together with $\pi^{L,\mathrm{MF},*}$, this yields the constant Stackelberg mean field equilibrium stated in Proposition~\ref{prop:CSMFE_existence}.

\section{Proofs in Section~\ref{sec:convergence}}

The following lemma records the uniform regularity and contraction estimates used repeatedly below. 

\setcounter{theorem}{0}
\renewcommand{\thetheorem}{C}
\begin{lemma}
\label{lem:retention_uniform_regularities}
Fix $K\in\{1,\dots,\bar K\}$. The functions $I^N$, $N\ge2$, and $I$ are uniformly bounded and uniformly Lipschitz on $\mathcal Y_K\times\overline{\mathcal B}_K\times[0,\bar v^0]$. Moreover, $F_g^N(\boldsymbol p,\cdot)$ and $F_g(\boldsymbol p,\cdot)$ are contractions on $[0,\bar v^0]$ with the common contraction coefficient $\bar{\rho}:=(\bar{v}^{0})^{2}/\big((\bar{v}^{0})^{2}+(\underline{v})^{2}/2\big)<1$, where $\bar v^0:=\max_{z\in\mathcal Z}v_z^0$ and $\underline{v}:=\min_{z\in\mathcal{Z}}v_{z}$.
\end{lemma}

\begin{proof}
By \eqref{eq:type_retention_incentive} and the standing assumptions on the type parameters, the numerators and denominators of $I^N$ and $I$ are uniformly bounded and uniformly Lipschitz on $\mathcal Y_K\times\overline{\mathcal B}_K\times[0,\bar v^0]$, uniformly over $N\ge2$, and their denominators are uniformly bounded away from zero. It follows that $I^N$, $N\ge2$, and $I$ are uniformly bounded and uniformly Lipschitz on $\mathcal Y_K\times\overline{\mathcal B}_K\times[0,\bar v^0]$.

Next, since $0\le\Pi_{[0,1]}\le1$ and $v_z^0\le\bar v^0$, both $F_g^N(\boldsymbol p,\cdot)$ and $F_g(\boldsymbol p,\cdot)$ map $[0,\bar v^0]$ into itself. Since $\theta_z\in[0,1]$ and $N\ge2$, we have $1-\theta_z/N\ge1/2$. Thus, by the $1$-Lipschitz property of $\Pi_{[0,1]}$, for $V,V'\in[0,\bar v^0]$,
\begin{equation}
\big|F_{g}^{N}(\boldsymbol{p},V)-F_{g}^{N}(\boldsymbol{p},V')\big|\le\int_{\mathcal{Y}_{K}}\frac{\theta_{z}(v_{z}^{0})^{2}}{(v_{z}^{0})^{2}+(v_{z})^{2}(1-\theta_{z}/N)}\,\nu_{g}^{N}(dz,dk)\,|V-V'|\le\bar{\rho}|V-V'|.
\end{equation}
The same bound holds for $F_g(\boldsymbol p,\cdot)$. Thus, both maps are contractions on $[0,\bar v^0]$ with the common contraction coefficient $\bar\rho<1$.
\end{proof}

\subsection{Verification of Uniform Classification Convergence}
\label{app:uniform_classification_convergence}

We verify \eqref{eq:uniform_classification_convergence} for the score-band and decision-tree classifications in Remark~\ref{rem:uniform_classification_convergence}. Fix $K\in\{1,\dots,\bar K\}$. Suppose that \eqref{eq:uniform_classification_convergence} fails. Then there exist $\varepsilon>0$, a subsequence $N_j\to\infty$, and $g_j\in\mathcal G_K$ such that $d_{\mathrm{BL}}(\nu_{g_j}^{N_j},\nu_{g_j})\ge\varepsilon$ for every $j$.

For score-band classifications, compactness of the cutoff parameter set allows us to pass to a further subsequence along which all cutoffs converge. For bounded-depth decision trees, there are only finitely many tree structures, splitting-variable assignments, and leaf-label assignments. By finiteness and compactness of the threshold sets, we may pass to a further subsequence along which these discrete choices are fixed and all split thresholds converge. In either case, let $g$ denote the classification determined by the limiting cutoffs or thresholds.

The atomlessness assumptions ensure that the limiting classification boundaries have zero $\mathfrak m$-measure. By continuity of the score and splitting variables, for every $z$ outside these boundaries and every sequence $z_j\to z$, we have $g_j(z_j)=g(z)$ for all sufficiently large $j$. Thus, the extended continuous mapping theorem, applied to the maps $z\mapsto(z,g_j(z))$, yields $\nu_{g_j}^{N_j}\Rightarrow\nu_g$ and $\nu_{g_j}\Rightarrow\nu_g$, where the first convergence uses $\mathfrak m^{N_j}\Rightarrow\mathfrak m$. Since $d_{\mathrm{BL}}$ metrizes weak convergence, it follows that $d_{\mathrm{BL}}(\nu_{g_j}^{N_j},\nu_{g_j})\to0$, a contradiction. This proves \eqref{eq:uniform_classification_convergence}.

\subsection{Proof of Proposition~\ref{prop:qhat_uniform_convergence}}
\label{app:4.1}

Fix $K\in\{1,\dots,\bar K\}$. We first show that the fixed-point maps in \eqref{eq:type_fixed_point_maps} converge uniformly. By \eqref{eq:type_retention_incentive}, $I^N$ and $I$ have the same numerator, while their denominators differ by $\theta_z(v_z)^2/(N\gamma_z)$, which converges uniformly to zero on $\mathcal Z$. Their common numerator is uniformly bounded on $\mathcal Y_K\times\overline{\mathcal B}_K\times[0,\bar v^0]$, and their denominators are uniformly bounded away from zero. Hence,
\begin{equation}
\label{eq:I_uniform_convergence_appendix}
\sup_{\substack{(z,k)\in\mathcal{Y}_{K}\\
(\boldsymbol{p},V)\in\overline{\mathcal{B}}_{K}\times[0,\bar{v}^{0}]
}
}\big|I^{N}(z,k;\boldsymbol{p},V)-I(z,k;\boldsymbol{p},V)\big|\longrightarrow0.
\end{equation}
For $g\in\mathcal G_K$, $\boldsymbol p\in\overline{\mathcal B}_K$, and $V\in[0,\bar v^0]$, the definitions in \eqref{eq:type_fixed_point_maps} give
\begin{align}
\big|F_{g}^{N}(\boldsymbol{p},V)-F_{g}(\boldsymbol{p},V)\big|&\le\int_{\mathcal{Y}_{K}}v_{z}^{0}\big|\Pi_{[0,1]}\big(I^{N}(z,k;\boldsymbol{p},V)\big)-\Pi_{[0,1]}\big(I(z,k;\boldsymbol{p},V)\big)\big|\,\nu_{g}^{N}(dz,dk)
\\
&+\Big|\int_{\mathcal{Y}_{K}}v_{z}^{0}\Pi_{[0,1]}\big(I(z,k;\boldsymbol{p},V)\big)\nu_{g}^{N}(dz,dk)-\int_{\mathcal{Y}_{K}}v_{z}^{0}\Pi_{[0,1]}\big(I(z,k;\boldsymbol{p},V)\big)\nu_{g}(dz,dk)\Big|.
\end{align}
By the $1$-Lipschitz property of $\Pi_{[0,1]}$, the first term on the right-hand side is bounded by $\bar v^0$ times the supremum in \eqref{eq:I_uniform_convergence_appendix}. For the second term, Lemma~\ref{lem:retention_uniform_regularities} and the $1$-Lipschitz property of $\Pi_{[0,1]}$ imply that, as $(\boldsymbol p,V)$ ranges over $\overline{\mathcal B}_K\times[0,\bar v^0]$, the functions $(z,k)\mapsto v_z^0\Pi_{[0,1]}\big(I(z,k;\boldsymbol p,V)\big)$ are uniformly bounded and uniformly Lipschitz on $\mathcal Y_K$. Thus, there exists $C<\infty$, independent of $g$, $\boldsymbol p$, and $V$, such that
\begin{equation}
\Big|\int_{\mathcal{Y}_{K}}v_{z}^{0}\Pi_{[0,1]}\big(I(z,k;\boldsymbol{p},V)\big)\,\nu_{g}^{N}(dz,dk)-\int_{\mathcal{Y}_{K}}v_{z}^{0}\Pi_{[0,1]}\big(I(z,k;\boldsymbol{p},V)\big)\,\nu_{g}(dz,dk)\Big|\le C\,d_{\mathrm{BL}}(\nu_{g}^{N},\nu_{g}).
\end{equation}
Therefore, \eqref{eq:uniform_classification_convergence} and \eqref{eq:I_uniform_convergence_appendix} imply
\begin{equation}
\label{eq:fixed_point_map_uniform_convergence_appendix}
\sup_{\substack{g\in\mathcal{G}_{K}\\
(\boldsymbol{p},V)\in\overline{\mathcal{B}}_{K}\times[0,\bar{v}^{0}]
}
}\big|F_{g}^{N}(\boldsymbol{p},V)-F_{g}(\boldsymbol{p},V)\big|\longrightarrow0.
\end{equation}

We next prove the uniform convergence of $\widehat V_g^N$ to $\widehat V_g$ over $g\in\mathcal G_K$ and $\boldsymbol p\in\overline{\mathcal B}_K$. By Lemma~\ref{lem:retention_uniform_regularities}, $F_g^N(\boldsymbol p,\cdot)$ and $F_g(\boldsymbol p,\cdot)$ have the common contraction coefficient $\bar\rho<1$. Using the fixed-point identities $\widehat V_g^N(\boldsymbol p)=F_g^N(\boldsymbol p,\widehat V_g^N(\boldsymbol p))$ and $\widehat V_g(\boldsymbol p)=F_g(\boldsymbol p,\widehat V_g(\boldsymbol p))$, we obtain
\begin{align}
\big|\widehat{V}_{g}^{N}(\boldsymbol{p})-\widehat{V}_{g}(\boldsymbol{p})\big|&\le\big|F_{g}^{N}\big(\boldsymbol{p},\widehat{V}_{g}^{N}(\boldsymbol{p})\big)-F_{g}^{N}\big(\boldsymbol{p},\widehat{V}_{g}(\boldsymbol{p})\big)\big|+\big|F_{g}^{N}\big(\boldsymbol{p},\widehat{V}_{g}(\boldsymbol{p})\big)-F_{g}\big(\boldsymbol{p},\widehat{V}_{g}(\boldsymbol{p})\big)\big|
\\
&\le\bar{\rho}\big|\widehat{V}_{g}^{N}(\boldsymbol{p})-\widehat{V}_{g}(\boldsymbol{p})\big|+\sup_{V\in[0,\bar{v}^{0}]}\big|F_{g}^{N}(\boldsymbol{p},V)-F_{g}(\boldsymbol{p},V)\big|.
\end{align}
Taking the supremum over $g\in\mathcal G_K$ and $\boldsymbol p\in\overline{\mathcal B}_K$ and using \eqref{eq:fixed_point_map_uniform_convergence_appendix} gives
\begin{equation}
\label{eq:V_uniform_convergence_appendix}
\sup_{\substack{g\in\mathcal{G}_{K}\\
\boldsymbol{p}\in\overline{\mathcal{B}}_{K}
}
}\big|\widehat{V}_{g}^{N}(\boldsymbol{p})-\widehat{V}_{g}(\boldsymbol{p})\big|\le\frac{1}{1-\bar{\rho}}\sup_{\substack{g\in\mathcal{G}_{K}\\
(\boldsymbol{p},V)\in\overline{\mathcal{B}}_{K}\times[0,\bar{v}^{0}]
}
}\big|F_{g}^{N}(\boldsymbol{p},V)-F_{g}(\boldsymbol{p},V)\big|\longrightarrow0.
\end{equation}

Finally, by \eqref{eq:qhat_type_form} and the $1$-Lipschitz property of $\Pi_{[0,1]}$,
\begin{equation}
\big|\widehat{q}_{g}^{N}(z,k;\boldsymbol{p})-\widehat{q}_{g}(z,k;\boldsymbol{p})\big|\le\big|I^{N}\big(z,k;\boldsymbol{p},\widehat{V}_{g}^{N}(\boldsymbol{p})\big)-I\big(z,k;\boldsymbol{p},\widehat{V}_{g}^{N}(\boldsymbol{p})\big)\big|+\big|I\big(z,k;\boldsymbol{p},\widehat{V}_{g}^{N}(\boldsymbol{p})\big)-I\big(z,k;\boldsymbol{p},\widehat{V}_{g}(\boldsymbol{p})\big)\big|.
\end{equation}
By Lemma~\ref{lem:retention_uniform_regularities}, there exists $C<\infty$ such that
\begin{equation}
\sup_{\substack{g\in\mathcal{G}_{K}\\
(z,k)\in\mathcal{Y}_{K},\ \boldsymbol{p}\in\overline{\mathcal{B}}_{K}
}
}\hspace{-0.4cm}\big|\widehat{q}_{g}^{N}(z,k;\boldsymbol{p})-\widehat{q}_{g}(z,k;\boldsymbol{p})\big|\le\hspace{-0.3cm}\sup_{\substack{(z,k)\in\mathcal{Y}_{K}\\
(\boldsymbol{p},V)\in\overline{\mathcal{B}}_{K}\times[0,\bar{v}^{0}]
}
}\hspace{-0.4cm}\big|I^{N}(z,k;\boldsymbol{p},V)-I(z,k;\boldsymbol{p},V)\big|\,+C\sup_{\substack{g\in\mathcal{G}_{K}\\
\boldsymbol{p}\in\overline{\mathcal{B}}_{K}
}
}\big|\widehat{V}_{g}^{N}(\boldsymbol{p})-\widehat{V}_{g}(\boldsymbol{p})\big|.
\end{equation}
The right-hand side converges to zero by \eqref{eq:I_uniform_convergence_appendix} and \eqref{eq:V_uniform_convergence_appendix}. This proves \eqref{eq:retention_uniform_convergence}.

\subsection{Proof of Proposition~\ref{prop:pihat_uniform_convergence}}
\label{app:4.2}

The classification rule $g$, the class capacity $K$, and the premium-rate vector $\boldsymbol p$ do not enter either $\widehat\Sigma^N$ or the investment response in \eqref{eq:pihat_type_form}--\eqref{eq:Sigmahat_type_form}. By \eqref{eq:uniform_classification_convergence}, $\mathfrak m^N\Rightarrow\mathfrak m$. Moreover, the numerator and denominator integrands defining $\widehat\Sigma^N$ converge uniformly on $\mathcal Z$ to their mean-field counterparts, while the relevant denominators remain uniformly bounded away from zero. Hence $\widehat\Sigma^N\to\widehat\Sigma$, and the uniform convergence of $\widehat\pi^N$ to $\widehat\pi$ follows directly from \eqref{eq:pihat_type_form}.

\subsection{Proof of Proposition~\ref{prop:profile_distribution_convergence}}
\label{app:4.3}

Fix $K\in\{1,\dots,\bar K\}$ and suppose that $d_K(g_N,g)\to0$ and $\boldsymbol p^N\to\boldsymbol p$. We first show that the induced type-class distributions converge. By the triangle inequality,
\begin{equation}
d_{\mathrm{BL}}(\nu_{g_N}^N,\nu_g)\le d_{\mathrm{BL}}(\nu_{g_N}^N,\nu_{g_N})+d_{\mathrm{BL}}(\nu_{g_N},\nu_g).    
\end{equation}
The first term on the right-hand side converges to zero by \eqref{eq:uniform_classification_convergence}. For the second, couple $(\zeta,g_N(\zeta))$ and $(\zeta,g(\zeta))$ through the same random type $\zeta$. By the product metric on $\mathcal Y_K$,
\begin{equation}
d_{\mathrm{BL}}(\nu_{g_{N}},\nu_{g})\le\mathbb{E}\big[\|\zeta-\zeta\|+\mathbf{1}_{\{g_{N}(\zeta)\neq g(\zeta)\}}\big]=\mathbb{P}(g_{N}(\zeta)\neq g(\zeta))=d_{K}(g_{N},g)\longrightarrow0.
\end{equation}
Thus, $\nu_{g_N}^N\Rightarrow\nu_g$.

We next establish the convergence of the retention responses along $(g_N,\boldsymbol p^N)$. By the triangle inequality,
\begin{equation}
\sup_{(z,k)\in\mathcal{Y}_{K}}\hspace{-0.15cm}\big|\widehat{q}_{g_{N}}^{N}(z,k;\boldsymbol{p}^{N})-\widehat{q}_{g}(z,k;\boldsymbol{p})\big|\le\hspace{-0.15cm}\sup_{(z,k)\in\mathcal{Y}_{K}}\hspace{-0.15cm}\big|\widehat{q}_{g_{N}}^{N}(z,k;\boldsymbol{p}^{N})-\widehat{q}_{g_{N}}(z,k;\boldsymbol{p}^{N})\big|\,+\hspace{-0.10cm}\sup_{(z,k)\in\mathcal{Y}_{K}}\hspace{-0.15cm}\big|\widehat{q}_{g_{N}}(z,k;\boldsymbol{p}^{N})-\widehat{q}_{g}(z,k;\boldsymbol{p})\big|.
\end{equation}
The first term on the right-hand side converges to zero by Proposition~\ref{prop:qhat_uniform_convergence}. To treat the second, we first compare the corresponding mean-field fixed-point maps. Adding and subtracting $F_{g_N}(\boldsymbol p,V)$ and using Lemma~\ref{lem:retention_uniform_regularities} and the definition of $d_{\mathrm{BL}}$, there exists $C<\infty$ such that, for every $V\in[0,\bar v^0]$,
\begin{align}
\big|F_{g_{N}}(\boldsymbol{p}^{N},V)-F_{g}(\boldsymbol{p},V)\big|&\le\big|F_{g_{N}}(\boldsymbol{p}^{N},V)-F_{g_{N}}(\boldsymbol{p},V)\big|+\big|F_{g_{N}}(\boldsymbol{p},V)-F_{g}(\boldsymbol{p},V)\big|
\\
&\le C\big(\|\boldsymbol{p}^{N}-\boldsymbol{p}\|+d_{\mathrm{BL}}(\nu_{g_{N}},\nu_{g})\big).
\end{align}
Hence, $\sup_{V\in[0,\bar v^0]}\big|F_{g_N}(\boldsymbol p^N,V)-F_g(\boldsymbol p,V)\big|\longrightarrow0$. Since the two maps have the common contraction coefficient $\bar\rho<1$, the fixed-point comparison used to obtain \eqref{eq:V_uniform_convergence_appendix} yields $\big|\widehat V_{g_N}(\boldsymbol p^N)-\widehat V_g(\boldsymbol p)\big|\to0$. Finally, by \eqref{eq:qhat_type_form}, the $1$-Lipschitz property of $\Pi_{[0,1]}$, and Lemma~\ref{lem:retention_uniform_regularities},
\begin{align}
\big|\widehat{q}_{g_{N}}(z,k;\boldsymbol{p}^{N})-\widehat{q}_{g}(z,k;\boldsymbol{p})\big|&\le\big|I\big(z,k;\boldsymbol{p}^{N},\widehat{V}_{g_{N}}(\boldsymbol{p}^{N})\big)-I\big(z,k;\boldsymbol{p},\widehat{V}_{g}(\boldsymbol{p})\big)\big|
\\
&\le C\big(\|\boldsymbol{p}^{N}-\boldsymbol{p}\|+\big|\widehat{V}_{g_{N}}(\boldsymbol{p}^{N})-\widehat{V}_{g}(\boldsymbol{p})\big|\big).
\end{align}
Taking the supremum over $(z,k)\in\mathcal Y_K$ therefore gives $\sup_{(z,k)\in\mathcal{Y}_{K}}\big|\widehat{q}_{g_{N}}(z,k;\boldsymbol{p}^{N})-\widehat{q}_{g}(z,k;\boldsymbol{p})\big|\to0$. Combining this with the convergence of the first term in the initial decomposition gives
\begin{equation}
\label{eq:varying_q_finite_MF_convergence_appendix}
\sup_{(z,k)\in\mathcal{Y}_{K}}\big|\widehat{q}_{g_{N}}^{N}(z,k;\boldsymbol{p}^{N})-\widehat{q}_{g}(z,k;\boldsymbol{p})\big|\longrightarrow0.
\end{equation}
Moreover, Proposition~\ref{prop:pihat_uniform_convergence} gives $\sup_{z\in\mathcal Z}|\widehat\pi^N(z)-\widehat\pi(z)|\to0$.

Now let $\varphi\in C_b(\mathcal Y_K\times[0,1]\times\mathbb R)$ be an arbitrary bounded continuous test function. Since $\widehat\pi$ is continuous on the compact set $\mathcal Z$ and $\widehat\pi^N\to\widehat\pi$ uniformly, there exists $M>0$ such that, for all sufficiently large $N$, $|\widehat\pi^N(z)|\le M$ and $|\widehat\pi(z)|\le M$ for every $z\in\mathcal Z$. Hence, $\varphi$ is uniformly continuous on the compact set $\mathcal Y_K\times[0,1]\times[-M,M]$. By \eqref{eq:varying_q_finite_MF_convergence_appendix} and Proposition~\ref{prop:pihat_uniform_convergence},
\begin{equation}
\sup_{(z,k)\in\mathcal{Y}_{K}}\Big|\varphi\big(z,k,\widehat{q}_{g_{N}}^{N}(z,k;\boldsymbol{p}^{N}),\widehat{\pi}^{N}(z)\big)-\varphi\big(z,k,\widehat{q}_{g}(z,k;\boldsymbol{p}),\widehat{\pi}(z)\big)\Big|\longrightarrow0.
\end{equation}
Using \eqref{eq:induced_classification_measures}, the difference between the integrals of $\varphi$ under the two measures in \eqref{eq:profile_distribution_convergence} is bounded by
\begin{align}
&\int_{\mathcal{Y}_{K}}\Big|\varphi\big(z,k,\widehat{q}_{g_{N}}^{N}(z,k;\boldsymbol{p}^{N}),\widehat{\pi}^{N}(z)\big)-\varphi\big(z,k,\widehat{q}_{g}(z,k;\boldsymbol{p}),\widehat{\pi}(z)\big)\Big|\,\nu_{g_{N}}^{N}(dz,dk)
\\
&\quad+\Big|\int_{\mathcal{Y}_{K}}\varphi\big(z,k,\widehat{q}_{g}(z,k;\boldsymbol{p}),\widehat{\pi}(z)\big)\,\nu_{g_{N}}^{N}(dz,dk)-\int_{\mathcal{Y}_{K}}\varphi\big(z,k,\widehat{q}_{g}(z,k;\boldsymbol{p}),\widehat{\pi}(z)\big)\,\nu_{g}(dz,dk)\Big|.
\end{align}
The first term converges to zero by the preceding uniform convergence. The second converges to zero by the weak convergence $\nu_{g_N}^N\Rightarrow\nu_g$ established above, since $(z,k)\mapsto\varphi\big(z,k,\widehat q_g(z,k;\boldsymbol p),\widehat\pi(z)\big)$ is continuous on $\mathcal Y_K$ by \eqref{eq:qhat_type_form}, \eqref{eq:pihat_type_form}, and Lemma~\ref{lem:retention_uniform_regularities}. Since $\varphi$ was arbitrary, this proves \eqref{eq:profile_distribution_convergence}.

\subsection{Proof of Proposition~\ref{prop:J_uniform_convergence}}
\label{app:4.4}

Fix $K\in\{1,\dots,\bar K\}$. Since $|p^k-a_z|\le\bar p+\bar a$ for $\boldsymbol p\in\overline{\mathcal B}_K$, where $\bar a:=\max_{z\in\mathcal Z}a_z$, 
\begin{align}
&\sup_{\substack{g\in\mathcal{G}_{K}\\
\boldsymbol{p}\in\overline{\mathcal{B}}_{K}
}
}\Big|\int_{\mathcal{Y}_{K}}\big(1-\widehat{q}_{g}^{N}(z,k;\boldsymbol{p})\big)(p^{k}-a_{z})\,\nu_{g}^{N}(dz,dk)-\int_{\mathcal{Y}_{K}}\big(1-\widehat{q}_{g}(z,k;\boldsymbol{p})\big)(p^{k}-a_{z})\,\nu_{g}(dz,dk)\Big|
\\
&\le(\bar{p}+\bar a)\hspace{-0.30cm}\sup_{\substack{g\in\mathcal{G}_{K}\\
(z,k)\in\mathcal{Y}_{K},\ \boldsymbol{p}\in\overline{\mathcal{B}}_{K}
}
}\hspace{-0.30cm}\big|\widehat{q}_{g}^{N}(z,k;\boldsymbol{p})-\widehat{q}_{g}(z,k;\boldsymbol{p})\big|+\sup_{\substack{g\in\mathcal{G}_{K}\\
\boldsymbol{p}\in\overline{\mathcal{B}}_{K}
}
}\Big|\int_{\mathcal{Y}_{K}}\big(1-\widehat{q}_{g}(z,k;\boldsymbol{p})\big)(p^{k}-a_{z})\,\big(\nu_{g}^{N}-\nu_{g}\big)(dz,dk)\Big|.
\end{align}
The first term tends to zero by \eqref{eq:retention_uniform_convergence}. For the second, Lemma~\ref{lem:retention_uniform_regularities}, \eqref{eq:qhat_type_form}, and $\widehat V_g(\boldsymbol p)\in[0,\bar v^0]$ imply that the functions $(z,k)\mapsto\big(1-\widehat q_g(z,k;\boldsymbol p)\big)(p^k-a_z)$ are uniformly bounded and uniformly Lipschitz on $\mathcal Y_K$, uniformly over $g\in\mathcal G_K$ and $\boldsymbol p\in\overline{\mathcal B}_K$. Hence, by the definition of $d_{\mathrm{BL}}$, there exists $C<\infty$ such that the second term is bounded by $C\sup_{g\in\mathcal G_K}d_{\mathrm{BL}}(\nu_g^N,\nu_g)$, which tends to zero by \eqref{eq:uniform_classification_convergence}.

Similarly,
\begin{align}
&\sup_{\substack{g\in\mathcal{G}_{K}\\
\boldsymbol{p}\in\overline{\mathcal{B}}_{K}
}
}\Big|\int_{\mathcal{Y}_{K}}\big(1-\widehat{q}_{g}^{N}(z,k;\boldsymbol{p})\big)v_{z}^{0}\,\nu_{g}^{N}(dz,dk)-\int_{\mathcal{Y}_{K}}\big(1-\widehat{q}_{g}(z,k;\boldsymbol{p})\big)v_{z}^{0}\,\nu_{g}(dz,dk)\Big|
\\
&\le\bar{v}^{0}\hspace{-0.15cm}\sup_{\substack{g\in\mathcal{G}_{K}\\
(z,k)\in\mathcal{Y}_{K},\ \boldsymbol{p}\in\overline{\mathcal{B}}_{K}
}
}\big|\widehat{q}_{g}^{N}(z,k;\boldsymbol{p})-\widehat{q}_{g}(z,k;\boldsymbol{p})\big|+\sup_{\substack{g\in\mathcal{G}_{K}\\
\boldsymbol{p}\in\overline{\mathcal{B}}_{K}
}
}\Big|\int_{\mathcal{Y}_{K}}\big(1-\widehat{q}_{g}(z,k;\boldsymbol{p})\big)v_{z}^{0}\,\big(\nu_{g}^{N}-\nu_{g}\big)(dz,dk)\Big|\longrightarrow0,
\end{align}
where the first term tends to zero by \eqref{eq:retention_uniform_convergence}, while the second tends to zero by the same bounded-Lipschitz argument and \eqref{eq:uniform_classification_convergence}. Since $0\le1-\widehat q_g^N,1-\widehat q_g\le1$ and $0\le v_z^0\le\bar v^0$, both integrals on the left-hand side lie in $[0,\bar v^0]$. Hence, the identity $|x^2-y^2|=|x-y||x+y|$ implies
\begin{equation}
\sup_{\substack{g\in\mathcal{G}_{K}\\
\boldsymbol{p}\in\overline{\mathcal{B}}_{K}
}
}\Big|\Big(\int_{\mathcal{Y}_{K}}\big(1-\widehat{q}_{g}^{N}(z,k;\boldsymbol{p})\big)v_{z}^{0}\,\nu_{g}^{N}(dz,dk)\Big)^{2}-\Big(\int_{\mathcal{Y}_{K}}\big(1-\widehat{q}_{g}(z,k;\boldsymbol{p})\big)v_{z}^{0}\,\nu_{g}(dz,dk)\Big)^{2}\Big|\longrightarrow0.
\end{equation}

Finally, since $0\le1-\widehat q_g^N\le1$,
\begin{equation}
0\le\sup_{\substack{g\in\mathcal{G}_{K}\\
\boldsymbol{p}\in\overline{\mathcal{B}}_{K}
}
}\frac{1}{N}\int_{\mathcal{Y}_{K}}\big(1-\widehat{q}_{g}^{N}(z,k;\boldsymbol{p})\big)^{2}(v_{z})^{2}\,\nu_{g}^{N}(dz,dk)\le\frac{1}{N}\max_{z\in\mathcal{Z}}(v_{z})^{2}\longrightarrow0.
\end{equation}
Combining these three convergences with \eqref{eq:leader_premium_objective_typeform} and \eqref{eq:leader_premium_objective_MF_typeform} proves \eqref{eq:J_uniform_convergence}.

\subsection{Proof of Proposition~\ref{prop:optimal_choice_convergence}}
\label{app:4.5}

Let $(N_k)_{k\ge1}$ be an arbitrary subsequence. Since $K^{N_k,*}$ takes values in the finite set $\{1,\dots,\bar K\}$, there exist a further subsequence $(N_{k_j})_{j\ge1}$ and some $K^\infty\in\{1,\dots,\bar K\}$ such that $K^{N_{k_j},*}=K^\infty$ for all $j$. By the compactness of $\mathcal G_{K^\infty}$ under $d_{K^\infty}$ and of $\overline{\mathcal B}_{K^\infty}$, after passing to further subsequences if necessary, still denoted by $(N_{k_j})_{j\ge1}$, there exist $g^\infty\in\mathcal G_{K^\infty}$ and $\boldsymbol p^\infty\in\overline{\mathcal B}_{K^\infty}$ such that $d_{K^{\infty}}(g^{N_{k_j},*},g^{\infty})\to0$ and $\boldsymbol{p}^{N_{k_j},*}\to\boldsymbol{p}^{\infty}$. This proves \eqref{eq:optimal_choice_subsequence_convergence}.

Let $K\in\{1,\dots,\bar K\}$, $g\in\mathcal G_K$, and $\boldsymbol p\in\overline{\mathcal B}_K$ be arbitrary. By the optimality of $(K^{N_{k_j},*},g^{N_{k_j},*},\boldsymbol p^{N_{k_j},*})$, $\Phi^{N_{k_j}}(K^\infty,g^{N_{k_j},*},\boldsymbol p^{N_{k_j},*})\ge\Phi^{N_{k_j}}(K,g,\boldsymbol p)$. By \eqref{eq:classification_premium_uniform_convergence}, $\Phi^{N_{k_j}}(K,g,\boldsymbol p)\to\Phi^{\mathrm{MF}}(K,g,\boldsymbol p)$. Moreover,
\begin{align}
&\big|\Phi^{N_{k_{j}}}(K^{\infty},g^{N_{k_{j}},*},\boldsymbol{p}^{N_{k_{j}},*})-\Phi^{\mathrm{MF}}(K^{\infty},g^{\infty},\boldsymbol{p}^{\infty})\big|
\\
&\le\sup_{\substack{g\in\mathcal{G}_{K^{\infty}}\\
\boldsymbol{p}\in\overline{\mathcal{B}}_{K^{\infty}}
}
}\big|\Phi^{N_{k_{j}}}(K^{\infty},g,\boldsymbol{p})-\Phi^{\mathrm{MF}}(K^{\infty},g,\boldsymbol{p})\big|+\big|\Phi^{\mathrm{MF}}(K^{\infty},g^{N_{k_{j}},*},\boldsymbol{p}^{N_{k_{j}},*})-\Phi^{\mathrm{MF}}(K^{\infty},g^{\infty},\boldsymbol{p}^{\infty})\big|,
\end{align}
where the first term on the right-hand side tends to zero by \eqref{eq:classification_premium_uniform_convergence}, while the second tends to zero because, for fixed $K^\infty$, $\Phi^{\mathrm{MF}}(K^\infty,\cdot,\cdot)$ inherits the joint continuity in $(g,\boldsymbol p)$ of the mean-field reduced premium objective established in  Lemma~\ref{lem:joint_continuity_mf}. Combining these two convergences with the preceding optimality inequality gives $\Phi^{\mathrm{MF}}(K^\infty,g^\infty,\boldsymbol p^\infty)\ge\Phi^{\mathrm{MF}}(K,g,\boldsymbol p)$. Since $(K,g,\boldsymbol p)$ was arbitrary, \eqref{eq:optimal_choice_limit_optimality} follows. Since $(N_k)_{k\ge1}$ was arbitrary, the result follows.

\subsection{Proof of Theorem~\ref{thm:empirical_profile_convergence}}
\label{app:4.6}

Let $(N_k)_{k\ge1}$ be an arbitrary subsequence. By Proposition~\ref{prop:optimal_choice_convergence}, after passing to a further subsequence $(N_{k_j})_{j\ge1}$ there exist $K^\infty\in\{1,\dots,\bar K\}$, $g^\infty\in\mathcal G_{K^\infty}$, and $\boldsymbol p^\infty\in\overline{\mathcal B}_{K^\infty}$ satisfying \eqref{eq:optimal_choice_subsequence_convergence}--\eqref{eq:optimal_choice_limit_optimality}. Applying Proposition~\ref{prop:profile_distribution_convergence} along this further subsequence with $g_{N_{k_j}}=g^{N_{k_j},*}$, $g=g^\infty$, $\boldsymbol p^{N_{k_j}}=\boldsymbol p^{N_{k_j},*}$, and $\boldsymbol p=\boldsymbol p^\infty$ gives \eqref{eq:subsequential_equilibrium_convergence}.

By Proposition~\ref{prop:CMFER}, the follower mean field equilibrium response on the right-hand side of \eqref{eq:subsequential_equilibrium_convergence} is the unique follower equilibrium response associated with $(K^\infty,g^\infty,\boldsymbol p^\infty)$. Since \eqref{eq:optimal_choice_limit_optimality} shows that $(K^\infty,g^\infty,\boldsymbol p^\infty)$ is an optimal mean-field pricing policy, together with the optimal leader investment in \eqref{eq:pistar_mf}, this yields a constant Stackelberg mean field equilibrium. Since $(N_k)_{k\ge1}$ was arbitrary, the result follows.

\bibliographystyle{plain}
\bibliography{refs}

\end{document}